\documentclass[aps,prb,twocolumn,superscriptaddress,amsmath,floatfix,11pt,reprint]{revtex4-2}
\usepackage[utf8]{inputenc}
\usepackage[T1]{fontenc}

\usepackage{xurl}
\usepackage[table]{xcolor}
\usepackage{microtype}

\usepackage{soul}
\usepackage{graphicx}  %
\usepackage{tikz}
\newcommand{\TaRhLatticePlot}{%
\begin{tikzpicture}
\node[inner sep=0,anchor=south west] (plot) at (0,0)
  {\includegraphics[width=\linewidth]{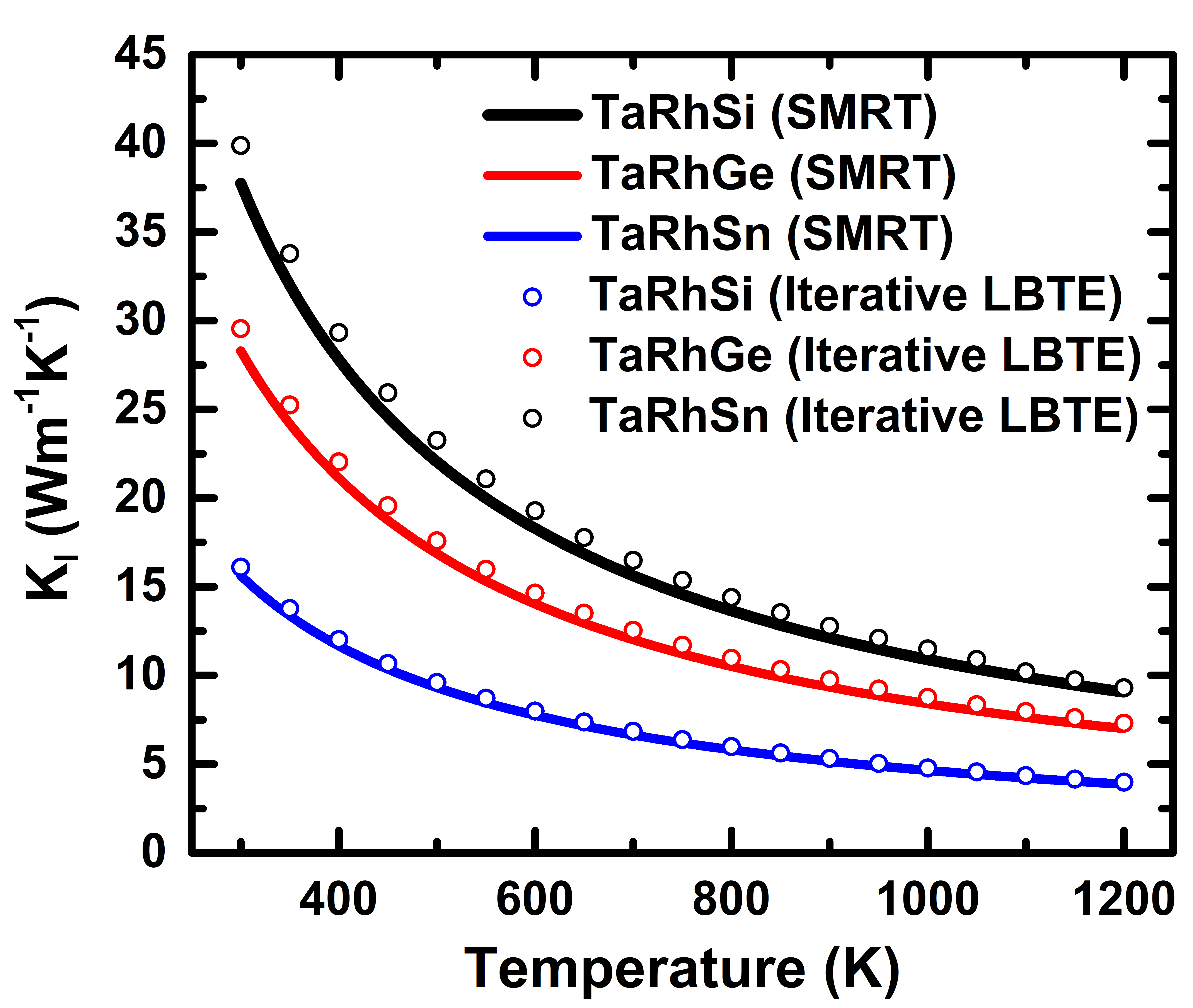}};
\begin{scope}[x={(plot.south east)},y={(plot.north west)}]
\fill[white] (.39,.55) rectangle (.976,.94);
\foreach \y/\shade/\compound in {.858/black/TaRhSi,.763/red/TaRhGe,.668/blue/TaRhSn} {
  \draw[\shade,thick] (.49,\y) -- (.55,\y);
  \draw[\shade,thick,fill=white] (.63,\y) circle[radius=1.6pt];
  \node[anchor=west,inner sep=1pt,font=\scriptsize] at (.69,\y) {\compound};
}
\node[font=\scriptsize] at (.52,.911) {SMRT};
\node[font=\scriptsize] at (.63,.911) {LBTE};
\end{scope}
\end{tikzpicture}}
\newcommand{\TaRhComparisonPlot}{%
\begin{tikzpicture}
\node[inner sep=0,anchor=south west] (plot) at (0,0)
  {\includegraphics[width=\linewidth]{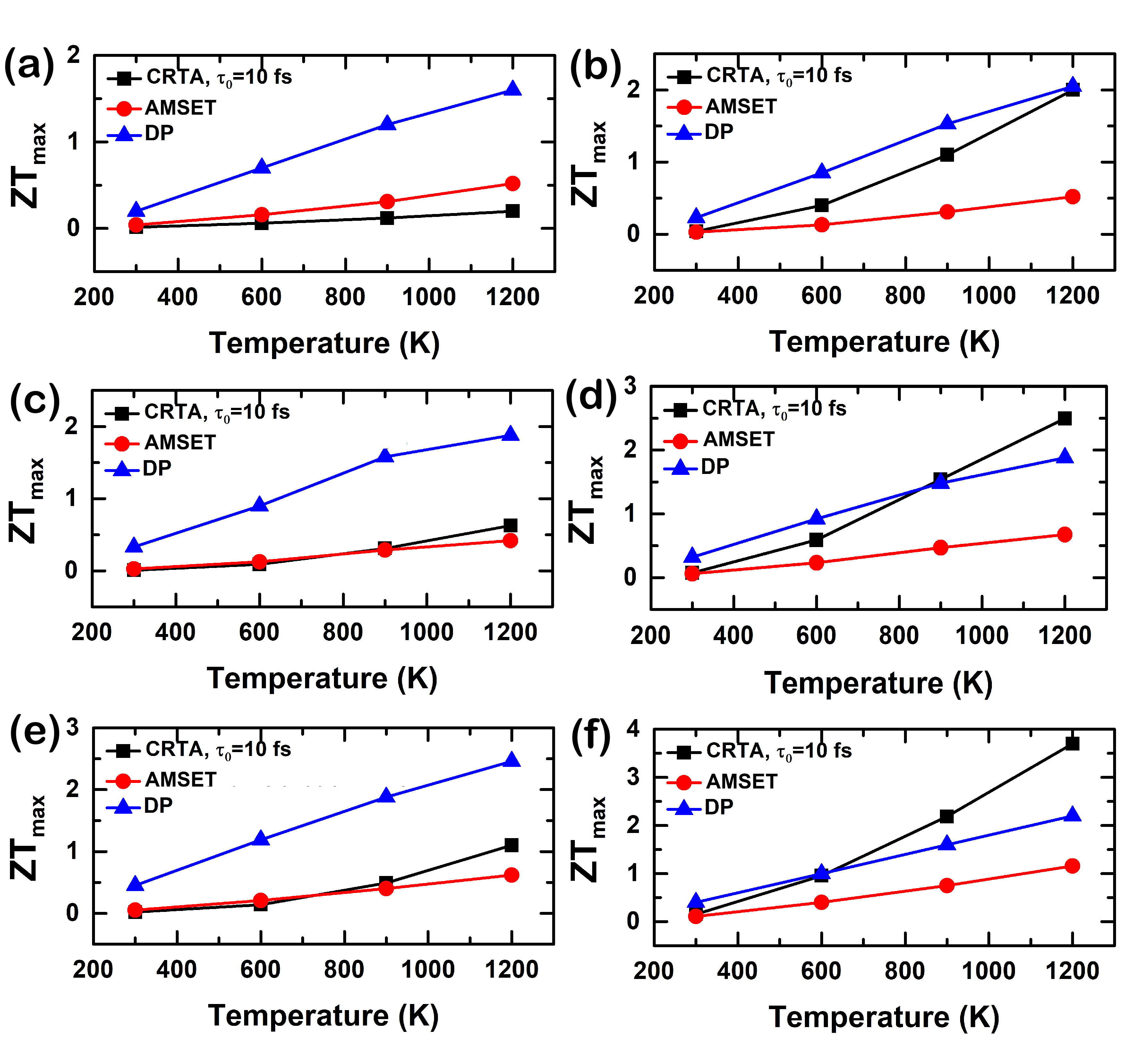}};
\end{tikzpicture}}
\usepackage{dcolumn}   %
\usepackage{physics}
\usepackage{bm}        %
\usepackage{amssymb}   %
\usepackage{framed}
\usepackage{amsmath}
\usepackage{multirow}
\usepackage{xr} %
\usepackage{hhline}

\definecolor{bluegreen}{rgb}{0,0.2,0.8}
\usepackage{subfigure,amsmath,verbatim,moreverb}
\usepackage{tabularx}
\usepackage{adjustbox}
\usepackage{lipsum}
\usepackage{longtable}
\usepackage{booktabs}
\usepackage{adjustbox}
\usepackage[hidelinks]{hyperref}

\usepackage{graphicx}
\usepackage{booktabs}
\usepackage{siunitx}
\usepackage{bbding}
\usepackage{amssymb}%
\usepackage{pifont}

\usepackage{ulem}  %
\definecolor{lightcyan}{rgb}{0.88,1,1}

\usepackage{etoolbox}%
\AtBeginEnvironment{align}{\setcounter{subeqn}{0}}%
\newcounter{subeqn} %

\begin{document}
\title{%
Heavy-Element-Induced Band Convergence and Lattice Softening for Enhanced Thermoelectric Performance in Polar TaRhX (X = Si, Ge, Sn) Half-Heusler Alloys}

\author{Suman Mahakal}
\email{Corresponding author: smn.mhkl9851@gmail.com}
\affiliation{Department of Metallurgical Engineering and Materials Science, Indian Institute of Technology Bombay, Mumbai 400076, India}

\author{Abhipsa Mohanty}
\affiliation{Institute of Physics, Faculty of Physics, Astronomy and Informatics, Nicolaus Copernicus University in Toru\'n, ul. Grudzi\k{a}dzka 5, 87-100 Toru\'n, Poland}

\author{Subrata Jana}
\email{Corresponding author: subrata.niser@gmail.com}
\affiliation{Institute of Physics, Faculty of Physics, Astronomy and Informatics, Nicolaus Copernicus University in Toru\'n, ul. Grudzi\k{a}dzka 5, 87-100 Toru\'n, Poland}

\author{Prasanjit Samal}
\affiliation{School of Physical Sciences, National Institute of Science Education and Research,
An OCC of Homi Bhabha National Institute, Jatni 752050, India}

\date{\today}

\begin{abstract}

\begingroup A comprehensive first-principles investigation of the structural, electronic, phononic, and thermoelectric (TE) properties of cubic polar TaRhX ($X = \mathrm{Si}, \mathrm{Ge}, \mathrm{Sn}$) half-Heusler compounds highlights the potential of heavy-element substitution to enhance TE performance through valence-band convergence and lattice thermal conductivity suppression. The compounds exhibit indirect band gaps of 0.88, 1.08, and 1.07 eV, respectively. Heavy-element substitution promotes the convergence of competing valence-band maxima through changes in Ta--Rh--X orbital hybridization, while lattice softening reduces the lattice thermal conductivity through decreased phonon group velocities and enhanced anharmonicity. Consequently, p-type TaRhSn achieves the highest predicted TE performance, with a peak $ZT \approx 1.2$ at 1200 K and a hole concentration of $2 \times 10^{21}\,\mathrm{cm}^{-3}$. Thermodynamic stability is supported by favorable formation energies and convex hull analysis, while mechanical, dynamical, and thermal stability are confirmed by elastic stability criteria, the absence of imaginary phonon branches, and \textit{ab initio} molecular dynamics simulations. Non-analytical correction-induced LO--TO splitting further confirms the polar nature of these compounds, emphasizing the role of polar optical phonon scattering in carrier transport. Comparisons of the constant relaxation time approximation, deformation potential theory, and full-band relaxation-time calculations highlight the importance of accurately describing carrier-scattering mechanisms for reliable TE predictions. These findings identify TaRhSn as a promising candidate for high-temperature TE applications.
\par\endgroup
\end{abstract}

\maketitle

\section{Introduction}

\begingroup Thermoelectric (TE) materials convert heat and electricity through the Seebeck and Peltier effects.~\cite{he2017advances,DavideBeretta2019} Their performance is determined by the dimensionless figure of merit
\par\endgroup
\begin{equation}
ZT = \frac{S^{2}\sigma T}{\kappa_e + \kappa_l},
\end{equation}
\begingroup where $S$ is the Seebeck coefficient, $\sigma$ the electrical conductivity, $T$ the absolute temperature, and $\kappa_e$ and $\kappa_l$ are the electronic and lattice thermal conductivities, respectively. High ZT requires a large power factor ($S^{2}\sigma$) together with a low thermal conductivity ($\kappa=\kappa_{e}+\kappa_{l}$). However, the key electronic transport parameters, $S$, $\sigma$, and $\kappa_{e}$, are strongly coupled through the carrier concentration and electronic band structure \cite{snyder2008complex, shi2016recent}. As a result, simultaneous enhancement of $S$ and $\sigma$ while suppressing $\kappa_{e}$ remains a persistent challenge in TE research. Phonon-engineering strategies can reduce $\kappa_l$, with the effect on charge transport depending on the material and microstructure\cite{liao2015significant, allen1999diffusons, pan2018melt, cai2018enhanced, zhu2017effects}. Consequently, materials possessing intrinsically low $\kappa_{l}$ have emerged as promising candidates for high-performance TE applications. Notable examples include SnSe \cite{peng2016broad}, Ag$_9$GaSe$_6$ \cite{lin2025simultaneously}, Cu$_3$SbSe$_3$ \cite{wei2015cu}, and Cu$_2$Se \cite{liu2012copper}, whose exceptional high ZT originates from strong lattice anharmonicity and the resulting suppression of phonon-mediated heat transport.
\par\endgroup

$S^{2}\sigma$ remains a primary challenge in TE research because the S and $\sigma$ are intricately coupled through the electronic structure\cite{snyder2008complex, shi2016recent}. The electronic transport performance is governed by the weighted mobility \cite{snyder2020weighted}, $\mu(m_d^*/m_e)^{3/2}$, where $m_d^*$ and $\mu$ denote the density-of-states effective mass and carrier mobility, respectively. While a large $m_d^*$ favors a high S, high $\mu$ is required to maintain large $\sigma$. Consequently, band engineering has emerged as an effective route to enhance TE performance by increasing the band degeneracy ($N_v$)\cite{xin2018valleytronics, liu2019design}. In particular, the convergence of multiple band valleys can enhance the $m_d^*$ without significantly compromising carrier mobility $\mu$, leading to an enhancement in $S^2\sigma$.\cite{pei2011convergence,hussain2020realizing,li2020synergistic}

The importance of valley degeneracy has been demonstrated in several high-performance HH TE materials\cite{zhu2019discovery}. For example, p-type NbFeSb and TaFeSb possess a fourfold $L$-valley degeneracy ($N_v^{L}=4$) with an additional twofold orbital degeneracy, whereas ZrCoBi exhibits converged $\Gamma$ and $L$ valleys with a total degeneracy of $N_v^{\Gamma}+N_v^{L}=10$, contributing to their high $ZT$ values.\cite{zhu2018discovery} Likewise, Fe doping in TiCoSb improves the TE performance through favorable band engineering.~\cite{wu2007thermoelectric} In contrast, the widely studied n-type ZrNiSn compound has a comparatively lower conduction-band degeneracy ($N_v^{X}=3$), and its TE performance has been improved primarily through the reduction of $\kappa_l$ rather than band convergence.\cite{sakurada2005effect}
\begingroup The effectiveness of band convergence as a general strategy for enhancing ZT is also validated in numerous other TE systems. For instance,  Na-doped PbTe$_{1-x}$Se$_x$ exhibits $\Sigma$-$L$ valence-band convergence, resulting in a peak $ZT$ of approximately 1.8 at 850 K.~\cite{pei2011convergence}. Similar band convergence is achieved in SnTe tuning doping concentration, yielding enhanced TE properties \cite{tan2015codoping}.

Recent half-Heusler studies have demonstrated composition and composite optimization in $p$-type TaFeSb and identified SOC-sensitive scattering and transport in NbFe-based systems.~\cite{TaFeSb2025EE,NbFeSOC2025ACS} High-throughput screening has also identified half-Heusler candidates with low lattice thermal conductivity.~\cite{carrete2014finding}
\par\endgroup

\begingroup Recent first-principles studies have identified several Ta-based HH compounds as promising TE materials. The CsTa$X$ ($X$ = C, Si, Ge) family has attracted interest for both TE and spintronic applications. In addition, TaRuSb, TaRuBi, TaRhSn, and TaRhPb exhibit favorable transport properties. However, their transport properties have typically been evaluated within the rigid-band and constant relaxation-time approximation (CRTA) framework \cite{hoat2019electronic,saleem2024dft}. Beyond the well-established role of heavy-element substitution in suppressing $\kappa_l$\cite{mukherjee2018high}, recent studies have suggested that chemical substitution can also provide an effective route for engineering the electronic structure of TE materials \cite{mukherjee2018high}. The incorporation of heavier elements modifies the local bonding environment, orbital hybridization, and crystal-field splitting, thereby altering the relative positions and dispersion of the electronic band extrema \cite{mukherjee2018high}. Consequently, systematic chemical substitution may promote band (or valley) convergence near the Fermi level, increase the $N_v$ and $m_d^*$, and thereby enhance the $S$ while maintaining reasonably high $\mu$ \cite{hong2018strong,shanmugasundaram2025band,li2020synergistic}. Simultaneously, the increased atomic mass, lattice softening, and enhanced anharmonicity associated with heavier elements reduce phonon group velocities and strengthen phonon--phonon scattering, leading to lower $\kappa_l$ \cite{mahakal2025comprehensive, mahakal2025high}. Such simultaneous manipulation of electronic and phononic transport offers a promising strategy for overcoming the intrinsic trade-off between electrical and thermal transport that limits TE performance which has been reported in several classes of TE materials. In this context the TaRh$X$ ($X$ = Si, Ge, Sn) HH series remains largely unexplored. These compounds form an isoelectronic half-Heusler family in which only the group-IV element changes systematically from Si to Ge to Sn, while the crystal structure and valence electron count remain unchanged. This makes the series an appropriate model system for investigating the evolution of the electronic structure, lattice dynamics, and thermoelectric transport properties with chemical substitution. A previous first-principles study on the related Group-IV HH series VRh$X$ ($X$ = Si, Ge, Sn) identified these compounds as promising TE materials and reported favorable formation energies relative to the constituent elements \cite{Mulwa2026} . Since V and Ta belong to the same group of the periodic table and possess similar chemical characteristics, it is scientifically well motivated to investigate the analogous TaRh$X$ series and examine its TE properties. Moreover, previous studies generally employ simplified treatments of carrier scattering, while the $\kappa_l$ is commonly estimated using the Slack model~\cite{SLACK1973321}, which can significantly deviate from values obtained from full anharmonic phonon calculations \cite{hoat2019electronic}. Here we build on previous TaRhSn predictions by comparing all three TaRh$X$ compositions using a common protocol for band-edge analysis, anharmonic phonon transport, and carrier relaxation models.
\par\endgroup

\begingroup Motivated by these gaps, we present a comprehensive first-principles investigation of the structural, electronic, mechanical, lattice-dynamical, and TE properties of the TaRh$X$ ($X$ = Si, Ge, Sn) HH compounds. The central objective of this work is to establish whether systematic heavy-element substitution can  simultaneously tune the electronic band structure through band convergence and the phonon spectrum through lattice softening, thereby enhancing the overall TE performance. To accurately describe lattice heat transport, the $\kappa_l$ is calculated by solving the phonon Boltzmann transport equation using second- and third-order interatomic force constants instead of empirical models. Furthermore, we perform a systematic comparison of three different approaches for evaluating the carrier relaxation time, namely the constant relaxation-time approximation (CRTA), deformation-potential (DP) theory \cite{bardeen1950deformation}, and state-dependent relaxation-time calculations with AMSET. Since the carrier relaxation time directly governs the $\sigma$, $\kappa_e$, $S^2\sigma$, and ultimately the ZT, its accurate description is essential for quantitative predictions. While CRTA assumes a constant relaxation time independent of energy, temperature, and band index, DP theory considers only acoustic-phonon scattering within the effective-mass approximation. AMSET uses energy-, momentum-, and band-dependent analytical scattering models parameterized with first-principles inputs. The CRTA has been shown to yield significant discrepancies in the predicted TE properties compared with first-principles scattering calculations based on AMSET.\cite{ganose2021efficient} For example, \citeauthor{10.1039/d3tc01003a} demonstrated that explicitly accounting for carrier scattering mechanisms in Sr$_2$Sb$_2$O$_7$ produces more reliable transport properties, whereas the CRTA substantially overestimates the $\sigma$, $S^2\sigma$, and $ZT$.\cite{10.1039/d3tc01003a} Similarly, \citeauthor{doi:10.1021/acs.chemmater.1c02164} showed that the CRTA introduces significant errors in the predicted carrier mobility of BaBi$_2$O$_6$ relative to AMSET calculations.\cite{doi:10.1021/acs.chemmater.1c02164} Despite these studies, a systematic comparison of the CRTA, DP, and AMSET approaches under a common protocol is useful, particularly for polar HH materials in which polar optical phonon (POP) scattering is expected to be the dominant carrier-scattering mechanism. In this work, we systematically compare these three methodologies to quantify the sensitivity of the predicted Ta-based half-Heusler transport properties to the choice of carrier model.
\par\endgroup

The remainder of this paper is organized as follows. Section~\ref{method} outlines the computational methodology. Section~\ref{results} presents and discusses the results. Section~\ref{conclusions} summarizes the main conclusions.

\section{Computational Methods}
\label{method}

This section outlines the computational methods used to evaluate the properties investigated in this work. The approaches employed to calculate the electronic structure, $\tau$, and TE transport properties are described in the following subsections. Details regarding the calculations of other properties (i.e; mechanical properties, phonon dynamics, dielectric constant (SI Table~S1) and ab initio molecular dynamics ) are provided in the Supplemental Information (SI) file (Section S1-S4).

\subsection{{Electronic Structure Calculations}}

\begingroup The calculation of electronic structure from first-principles density functional theory (DFT) was performed using the projector augmented-wave (PAW) method, as implemented within the framework of the Vienna Ab initio Simulation Package (VASP)\cite{kresse1996efficient}. Exchange-correlation effects were treated using the Generalized Gradient Approximation (GGA) in the Perdew--Burke--Ernzerhof (PBE) functional \cite{perdew1996generalized}. A plane-wave cutoff energy of 600 eV and a $16\times16\times16$ $\Gamma$-centered $k$ mesh were employed during structural optimization. The convergence criterion for the total energy was set to $10^{-6}$ eV. All crystal structures were fully relaxed until the Hellmann--Feynman forces on each atom were less than $0.001~\mathrm{eV/\mathring{A}}$. For the non-self-consistent calculations, a dense $\Gamma$-centered $24 \times 24 \times 24$ k-point mesh was adopted. The elastic calculations use the independently specified $24\times24\times24$ mesh for strained conventional cells (SI Section~S1). We note that spin-orbit coupling (SOC) was not included in the present study, as a previous report on TaRhSn \cite{Hoat2019} demonstrated that SOC has a relatively minor influence on its electronic structure and transport properties.
\par\endgroup
\begingroup For the AMSET and BoltzTraP2 transport calculations, the DFT electronic structure was interpolated onto a denser (63 $\times$ 63 $\times$ 63) k-point mesh. The dense interpolated grid is required to accurately sample the electronic states near the band edges and to ensure convergence of the Brillouin-zone integrations involved in the calculation of carrier scattering rates, relaxation times, mobilities, and transport coefficients. The convergence of the transport properties with respect to the $k$-point mesh was carefully verified, and the corresponding convergence tests are provided in the SI (Fig.~S1).
\par\endgroup

\subsection{Boltzmann Transport Theory: Calculation of the Thermoelectric Properties}

\begin{figure*}
    \centering
    \includegraphics[width=\linewidth]{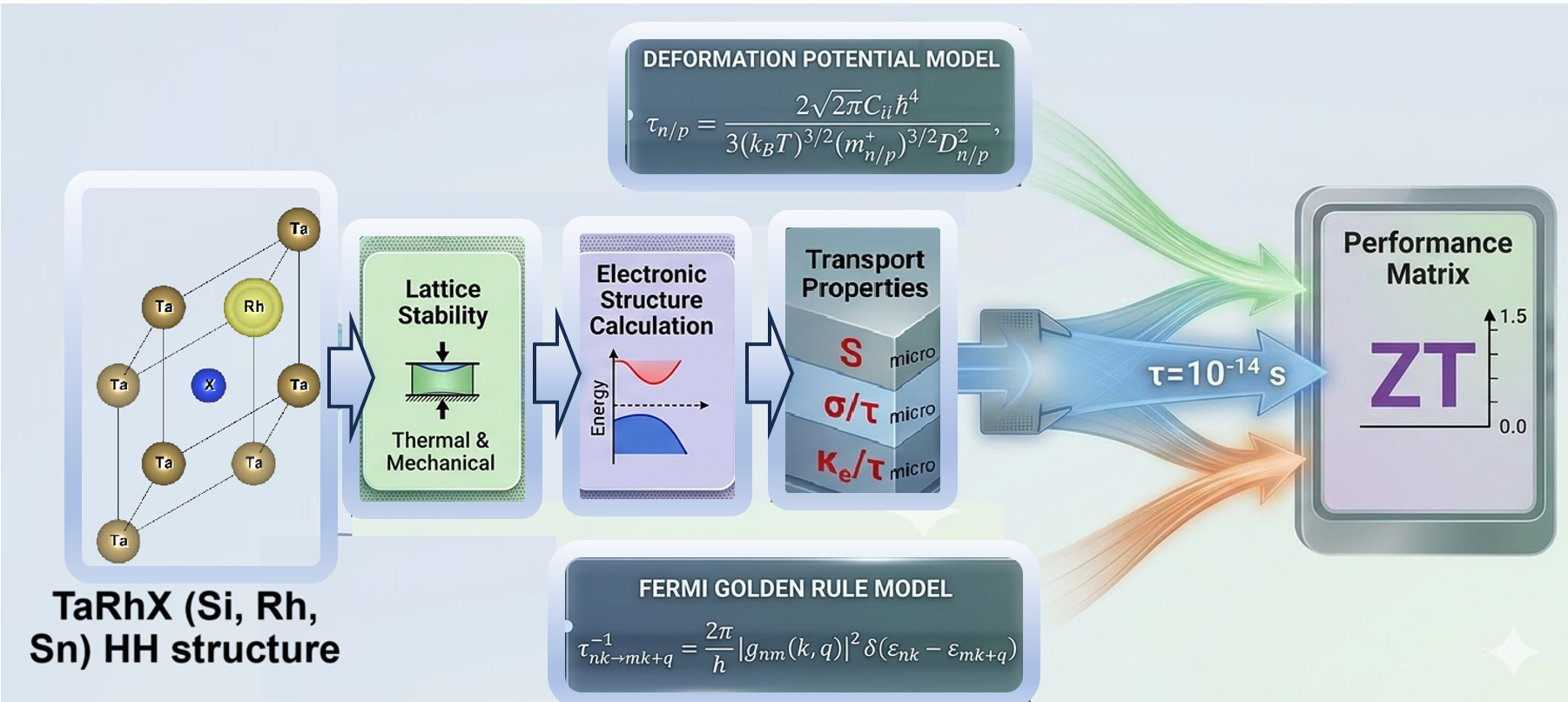}
\caption{ Schematic workflow for evaluating the TE performance of TaRh$X$. Structural modeling and stability analyses precede electronic structure and lattice-transport calculations. Boltzmann transport yields $S$, $\sigma$, and $\kappa_e$ using a constant relaxation time, deformation-potential theory, or the state-dependent AMSET model.}
    \label{fig:placeholder}
\end{figure*}

\begingroup We evaluated the electronic transport coefficients within semiclassical Boltzmann theory using AMSET and BoltzTraP2.~\cite{ganose2021efficient,madsen2018boltztrap2} The transport moments sample both valence and conduction states at the same chemical potential for each temperature and net doping. Under a constant scalar $\tau$, $\sigma/\tau$, $\kappa_e/\tau$, and $S$ may be obtained from the band-derived moments. With state-dependent scattering, the state-specific $\tau$ enters the transport distribution.
\par\endgroup
\begin{equation}
\sigma_{\alpha\beta}(T,\mu)=\frac{1}{\Omega}\int \sigma_{\alpha\beta}(\epsilon)\left[-\frac{\delta f_0(T,\epsilon,\mu)}{\delta\epsilon}\right] d\epsilon
\end{equation}
\begin{eqnarray}
S_{\alpha\beta}(T,\mu)=\frac{1}{e T \Omega \sigma_{\alpha\beta}(T,\mu)}\int \sigma_{\alpha\beta}(\epsilon)(\epsilon-\mu)\nonumber\\
\left[-\frac{\delta f_0(T,\epsilon,\mu)}{\delta\epsilon}\right] d\epsilon~,
\label{hv}
\end{eqnarray}
where $\Omega$ and $f_0$ are the unit cell volume and the Fermi-Dirac distribution function, respectively. The transport distribution function may be estimated using the following equation,~\cite{BEKHTISIAD2018870}
\begin{equation}
\sigma_{\alpha\beta}(\epsilon)=\frac{e^2}{\textbf{K}}\sum_{i,\textbf{k}}\tau_{i,\textbf{k}}\nu_{\alpha}(i,\textbf{k})\nu_{\beta}(i,\textbf{k}) \frac{\delta(\epsilon-\epsilon_{i,\textbf{k}})}{d \epsilon}
\label{TDF}
\end{equation}
In Eq. \ref{TDF}, the number of \(k\) points is represented by {\textbf{K}}. \textbf{k} and \textit{i} are the wave vector and band index. Group velocity of carriers $v$(\textit{i}, \textbf{k}) was computed from electronic dispersion relations~\cite{BEKHTISIAD2018870},
\begin{equation}
\nu_{\alpha}(i, \textbf{k})=\frac{1}{\hbar} \frac{\delta\epsilon(i,\textbf{ k})}{\delta \textbf{k}_\alpha}~,
\label{X1}
\end{equation}
where $\hbar$ is the reduced Planck's constant.

\subsection{Electrical Relaxation Time Calculations}
\label{sec:tau}
\begingroup To evaluate the influence of $\tau$ on TE transport properties, three approaches were employed: (i) CRTA (ii) DP theory, and (iii) state-dependent AMSET calculations based on explicit carrier scattering mechanisms.
\par\endgroup

(i) Within the CRTA, a constant relaxation time of $\tau = 10^{-14}$ s was assumed, a commonly adopted approximation in TE transport \cite{artini2023roadmap, goyal2021effect, ryu2016computational, parker2010high,chen2016understanding}. Notably, this choice is not fundamental but rather a conventional order-of-magnitude estimate. The widely used CRTA smoothens the richness of the underlying band-structure complexities by assuming a uniform scattering time for all carriers. Moreover, it lumps diverse scattering mechanisms into a single arbitrary parameter, thereby limiting the predictive capability of transport calculations \cite{10.1063/1.5116793}.

\begingroup (ii) An alternative approach employs model matrix elements based on isotropic band approximations and intrinsic material parameters. The DP scattering model proposed by Bardeen and Shockley \cite{bardeen1950deformation} treats carrier scattering by long-wavelength acoustic phonons. It depends only on a longitudinal elastic constant and the band-edge deformation potential \cite{bardeen1950deformation}. However, this approach does not account for transverse phonon contributions and anisotropic deformation effects. Despite its widespread use in estimating acoustic phonon scattering, this approach has limited accuracy when applied to complex systems and polar materials. Within this framework, the electronic bands near the extrema are assumed to be parabolic, and the carrier relaxation time is expressed as\cite{bardeen1950deformation}
\par\endgroup

\begin{equation}
\tau^{DP}_{n/p} =
\frac{2\sqrt{2\pi}\, C_{ii}\, \hbar^4}
{3 (k_B T)^{3/2} (m^*_{n/p})^{3/2} D_{n/p}^2},
\label{eq:tau_dpt}
\end{equation}

\begingroup Here, $C_{ii}=C_{11}=C_{22}=C_{33}$ represents the longitudinal elastic stiffness along a cubic principal axis. This quantity is adopted in the scalar DP model to approximate the elastic contribution to carrier scattering. The DOS effective masses $m^*_{n/p}$ are fixed band-edge fit parameters that include the degeneracy used in the DP model (SI Table~S2). $D_{n/p}$ is the corresponding band-edge deformation potential obtained from the linear response to strain.~\cite{chang2025effects,jiang2022first,xi2012first}
\par\endgroup

\begin{table*}[t]
\caption{ Optimized conventional-cell lattice parameters and volumes, ground-state total energies, and elemental-reference formation energies of TaRh$X$. Parentheses denote the reported TaRhSn values cited in the table.}
\label{tab:structure_summary}
\begin{ruledtabular}
\begin{tabular}{lcccc}
{Compound} & {$a_{\mathrm{conv}}$ (\AA)} & {Volume (\AA$^3$)} & {Ground-state energy (eV/atom)} & {$E_{\mathrm f}$ (eV/atom)} \\
\hline
TaRhSi & 5.884 & 203.71 & -8.82 & -0.72 \\
TaRhGe & 5.959 & 211.60 & -8.42 & -0.63 \\
TaRhSn & 6.17 (6.14\cite{hoat2019electronic}) & 234.88(231.475\cite{hoat2019electronic})  & -8.09 & -0.53\\
\end{tabular}
\end{ruledtabular}
\end{table*}

\begin{table}[htbp]
\caption{Calculated elastic constants $C_{11}$, $C_{12}$, and $C_{44}$ (in GPa) for TaRh$X$ ($X$ = Si, Ge, Sn).}
\centering
\begin{tabular}{lccc}
\hline\hline
Compound & $C_{11}$ (GPa) & $C_{12}$ (GPa) & $C_{44}$ (GPa) \\
\hline
{TaRhSi} & {279} & {165} & {131} \\
{TaRhGe} & {260} & {156} & {120} \\
{TaRhSn} & {260} & {130} & {104} \\
\hline\hline
\end{tabular}
\label{tab:elastic_constants}
\end{table}

\begin{figure*}
    \centering
   \includegraphics[width=\linewidth]{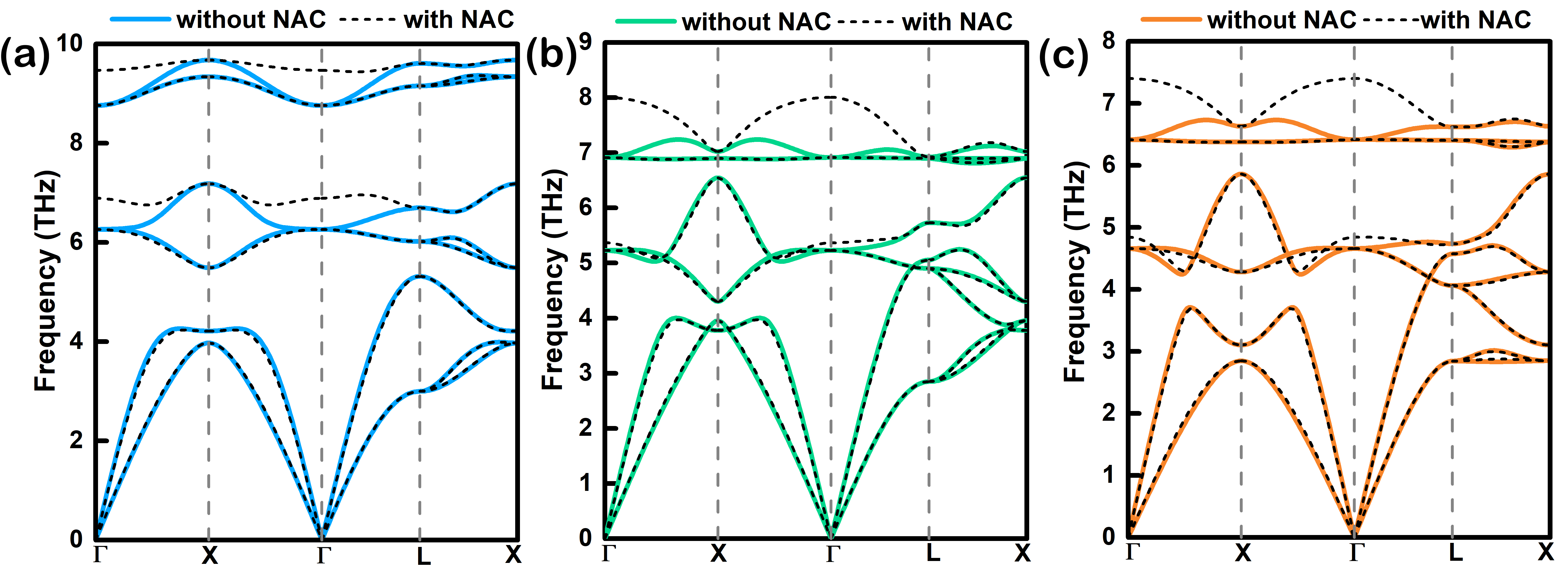}
\caption{ Phonon dispersion relations of (a) TaRhSi, (b) TaRhGe, and (c) TaRhSn along $\Gamma$--X--$\Gamma$--L--X. Solid curves omit the non-analytical correction (NAC), and dashed curves include it. The correction produces the longitudinal optical--transverse optical (LO--TO) splitting near $\Gamma$. No imaginary branches are visible along the sampled path.}
    \label{fig:phonon_band}
\end{figure*}

\begingroup (iii) The AMSET code calculates state-dependent carrier scattering rates within the Born approximation.~\cite{ganose2021efficient} EPW and PERTURBO explicitly evaluate mode-resolved electron--phonon matrix elements using DFPT and Wannier interpolation.~\cite{ponce2016epw,zhou2021perturbo} AMSET uses analytical matrix elements parameterized with first-principles quantities. For an elastic transition between electronic states $|nk\rangle$ and $|mk+q\rangle$, the Fermi golden rule gives
\begin{equation}
\tau^{-1}_{nk\rightarrow mk+q} =
\frac{2\pi}{\hbar} \left| g_{nm}(k,q) \right|^2
\delta(\varepsilon_{nk}-\varepsilon_{mk+q}),
\end{equation}
where $\varepsilon_{nk}$ is the electronic band energy and $g_{nm}(k,q)$ is the model scattering matrix element. The total rate is obtained by Brillouin-zone integration. We considered acoustic deformation potential (ADP), polar optical phonon (POP), and ionized impurity (IMP) scattering.~\cite{lundstrom2002fundamentals,fistul2012heavily} ADP and IMP use momentum relaxation rates. For inelastic POP, the energy-conservation condition includes the phonon energy with the appropriate sign for absorption and emission. SI Section~S5 gives the expressions. Brillouin-zone integrations used the modified tetrahedron scheme.

The model evaluates allowed transitions on the interpolated electronic $k$ mesh for the implemented mechanisms. A dedicated intervalley model and nonpolar optical phonon (NPOP) scattering are outside this implementation. Both can influence carrier transport.~\cite{witkoske2017thermoelectric,askarpour2023first,thesberg2017lorenz,rudderham2020analysis,kumarasinghe2019band} ElecTra is an example of a full-band transport framework with explicit NPOP scattering.~\cite{GRAZIOSI2023108670}
\par\endgroup

\subsection{Lattice thermal conductivity calculation}
\label{sec: thermal_con}

\begingroup We calculated $\kappa_l$ with phono3py using single-mode relaxation time (SMRT) and iterative solutions of the linearized phonon Boltzmann equation.~\cite{PhysRevB.91.094306,togo2023first,togo2023implementation} Finite-displacement calculations used a $2\times2\times2$ primitive-cell supercell (24 atoms) and a $6\times6\times6$ electronic $k$ mesh. The reported $\kappa_l$ describes phonon heat transport and includes no Fr\"ohlich carrier--phonon contribution. Convergence with respect to the force-constant supercell, interaction range, and phonon integration mesh is a limitation of the reported series. In SMRT,
\par\endgroup
\begin{equation}
\kappa_l^{\mathrm{SMRT}}
=
\frac{1}{N V_0}
\sum_{\lambda}
C_{\lambda}\,
\mathbf{v}_{\lambda}
\otimes
\mathbf{v}_{\lambda}\,
\tau_{\lambda}^{\mathrm{SMRT}},
\label{Eq:kappa_SMRT}
\end{equation}
where $N$ is the number of sampled $\mathbf{q}$ points, $V_0$ is the unit-cell volume, $C_{\lambda}$ is the mode heat capacity, $\mathbf{v}_{\lambda}$ is the phonon group velocity, and $\tau_{\lambda}^{\mathrm{SMRT}}$ is the phonon lifetime for mode $\lambda$.
To account for the collective nature of phonon transport arising from momentum-conserving normal scattering processes, the LBTE was also solved iteratively. In this approach, the $\kappa_l$ is expressed as \cite{li2014shengbte,ziman2001electrons}
\begin{equation}
\kappa_l^{\mathrm{iter}}
=
\frac{1}{N V_0}
\sum_{\lambda}
C_{\lambda}\,
\mathbf{v}_{\lambda}
\otimes
\mathbf{F}_{\lambda},
\label{Eq:kappa_iter}
\end{equation}
where $\mathbf{F}_{\lambda}$ is the nonequilibrium mean free displacement obtained from the self-consistent iterative solution of the LBTE. Unlike the SMRT approximation, the iterative method explicitly accounts for the coupling between different phonon modes and generally provides a more accurate description of $\kappa_l$.

\section{Results and Discussion}
\label{results}

\begin{figure}[htbp]
    \centering
    \includegraphics[width=\linewidth,height=0.6\textheight]{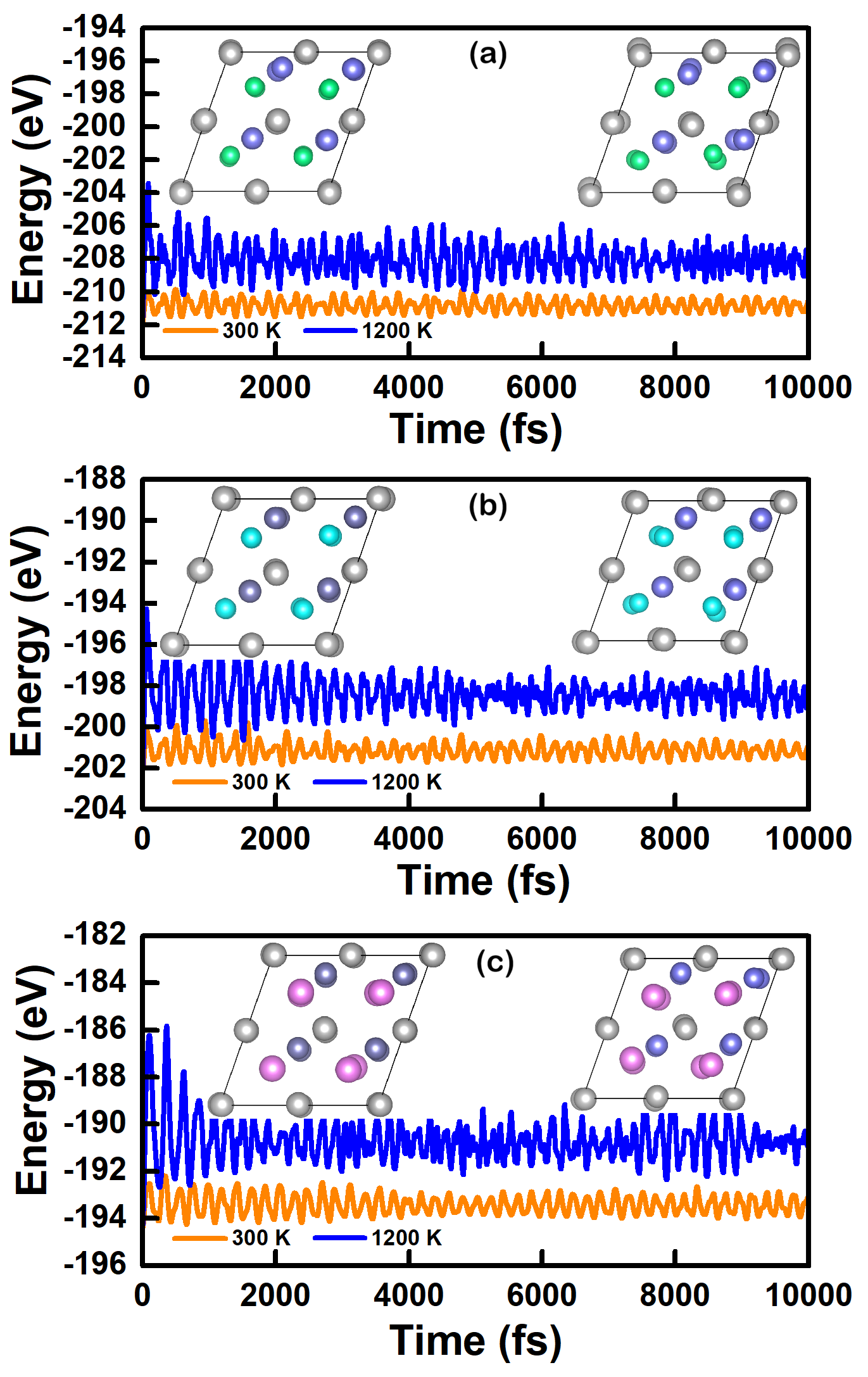}
\caption{ AIMD total-energy trajectories for (a) TaRhSi, (b) TaRhGe, and (c) TaRhSn at 300 and 1200~K. Insets show the final configurations at 300~K (left) and 1200~K (right).}
    \label{fig:AIMD}
\end{figure}
\subsection{Crystal structure and stability}

\begin{figure*}
    \centering
    \includegraphics[width=\linewidth]{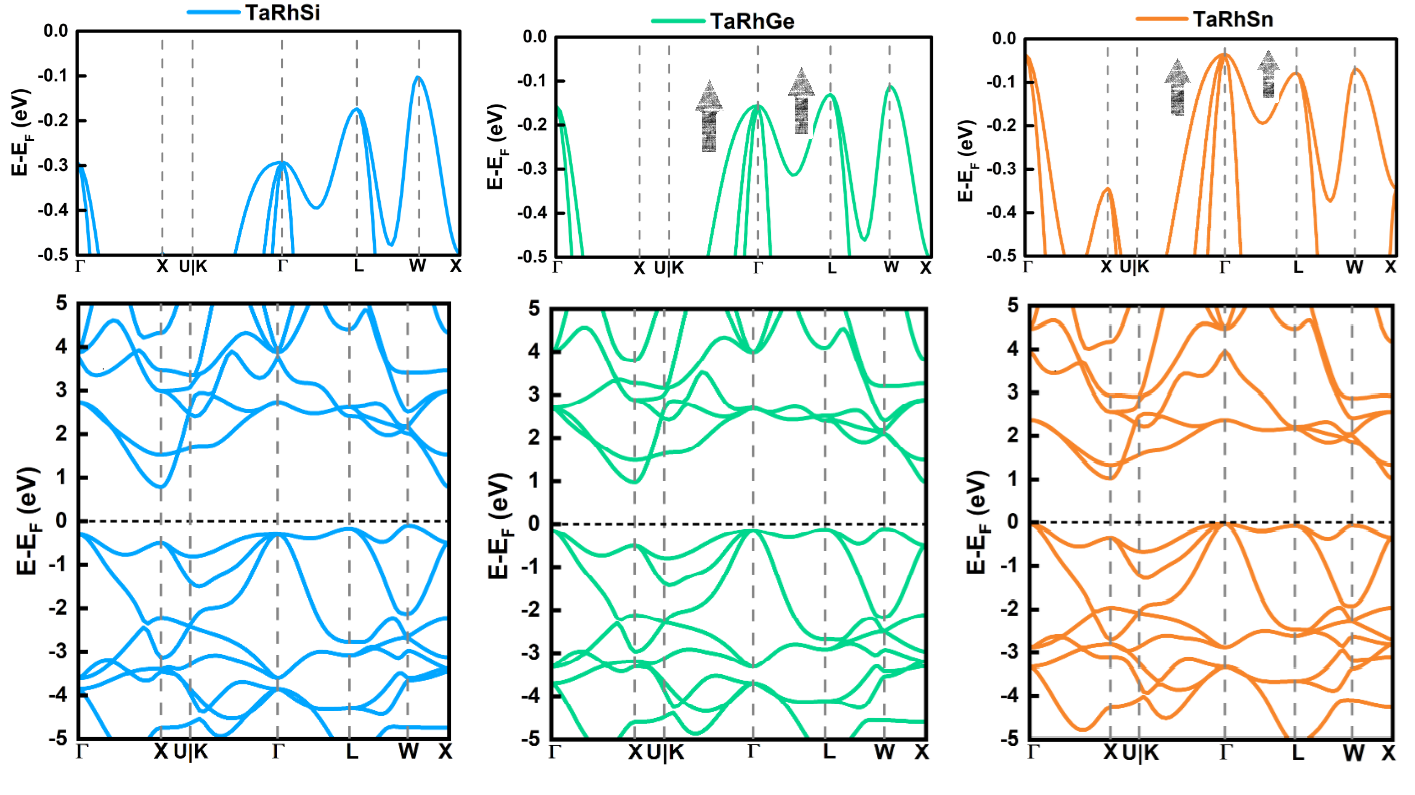}
\caption{ PBE band structures of TaRh$X$ without explicit SOC. The upper panels enlarge the valence-band edge. The FCC path is $\Gamma$--X--U and K--$\Gamma$--L--W--X. The break between U and K is marked U$|$K.}
    \label{fig:band_structure}
\end{figure*}
\begingroup We investigated the cubic $\beta$ half-Heusler ordering in space group $F\bar{4}3m$ (No.~216). With $X$ at the origin, the representative Wyckoff sites are $X$ at 4a $(0,0,0)$, Ta at 4b $(\tfrac12,\tfrac12,\tfrac12)$, and Rh at 4c $(\tfrac14,\tfrac14,\tfrac14)$, with 4d vacant (SI Table~S3). This convention matches the site labels in the charge-density difference section of the SI. The TaRhSn conventional lattice parameter of 6.17~\AA{} compares with 6.14~\AA{} from prior calculations.~\cite{hoat2019electronic} The conventional-cell volume increases from TaRhSi to TaRhSn (Table~\ref{tab:structure_summary}).

For the balanced reaction $\mathrm{Ta(bulk)+Rh(bulk)+X(bulk)\rightarrow TaRhX}$, the formation energy per atom is
\begin{equation}
E_{\mathrm f}=\frac{E(\mathrm{TaRh}X)/N_{\rm f.u.}-\mu_{\rm Ta}^{0}-\mu_{\rm Rh}^{0}-\mu_X^{0}}{3},
\label{tau}
\end{equation}
where $N_{\rm f.u.}$ is the number of formula units in the calculated cell and $\mu_i^0$ is the energy per atom of the corresponding bulk element. The negative values in Table~\ref{tab:structure_summary} establish the energy gain relative to the elemental references. The ternary phase diagrams presented in Sec.~S6 of the Supplemental Material (Figs.~S2--S4) show that all three equiatomic compounds lie on the convex hull ($E_{\mathrm{hull}}=0$) for the corresponding phase sets. This indicates that the compounds are thermodynamically stable against decomposition into the considered competing binary phases.

The elastic constants meet $C_{11}-C_{12}>0$, $C_{11}+2C_{12}>0$, and $C_{44}>0$ (Table~\ref{tab:elastic_constants}; SI Figs.~S5--S7). The sampled harmonic dispersion paths show no imaginary branches (Fig.~\ref{fig:phonon_band}; phonon DOS in SI Fig.~S8). The non-analytical correction includes the direction-dependent macroscopic electric field near $\Gamma$. It stiffens the longitudinal polar vibrations and yields LO--TO splitting. SI Section~S7 gives the correction, Born charge tensors, and approximate zone-center frequencies (SI Tables~S4 and~S5).

The 300, 900, and 1200~K AIMD runs used a 24-atom cell, $\Gamma$-point sampling, and 10\,000 steps of 1~fs. Figure~\ref{fig:AIMD} displays the 300 and 1200~K trajectories and final snapshots, and SI Fig.~S9 shows the 900~K trajectories. The total-energy trajectories fluctuate without an evident systematic drift after the initial transient, and the final 300 and 1200~K configurations retain the cubic framework. The harmonic spectra contain three acoustic and six optical branches per primitive cell. Two transverse acoustic branches and one longitudinal acoustic branch disperse approximately linearly near $\Gamma$. The finite cell and 10~ps duration limit the inference to short-time structural persistence.
\par\endgroup

\subsection{Electronic Structure and Convergence of Valence Band}
\label{sec:electronic}

\begingroup The PBE band structures in Fig.~\ref{fig:band_structure} place the conduction-band minimum at X for all three compounds. The valence-band maximum is at W in TaRhSi and TaRhGe and at $\Gamma$ in TaRhSn. The corresponding indirect gaps are 0.88, 1.08, and 1.07~eV (Table~\ref{tab:Electronic gap}). The mBJ exchange potential gives 1.05, 1.21, and 1.17~eV with the same gap assignments. This is a semilocal sensitivity check.

In TaRhSi the L and $\Gamma$ valence edges lie 70 and 190~meV below the W maximum. The separations decrease to 20 and 45~meV in TaRhGe. In TaRhSn, W and L lie approximately 30 and 37~meV below $\Gamma$ (SI Table~S6). Both offsets are larger than $k_{\rm B}T=25.9$~meV at 300~K. At 1200~K ($k_{\rm B}T\approx103$~meV), the three plotted edges of each compound lie within about $2k_{\rm B}T$ of its respective maximum. Their transport weights also depend on the chemical potential, curvature, velocity, and scattering rate.The fitted DP hole effective masses for TaRhSi, TaRhGe, and TaRhSn are 0.89, 1.33, and 1.80~$m_0$, respectively. A small energy offset between the W and L valence-band maxima can enhance the density-of-states (DOS) effective mass, as illustrated by TaRhGe. TaRhSn exhibits the largest DOS effective mass ($\sim 1.80~m_0$), owing to the small energy separation between the relevant valence bands, which allows multiple bands to contribute to the DOS, particularly at 300~K. The FCC high-symmetry path and the symmetry multiplicities of the sampled k-points are provided in Sec.~S8 of the SI (Fig.~S10).
\par\endgroup

\begingroup To understand the microscopic origin of this band evolution, the orbital-projected band structures are presented in Figure S11 of SI (see also SI Fig.~S12). In TaRhSi and TaRhGe, the valence-band maximum located at the W point is primarily composed of hybridized Ta-$d$ and X-$p$ states and lies above the $\Gamma$-derived state. In TaRhGe, the separation between these two points becomes smaller. Upon replacing Si with heavier Sn, while the W-point valence band continues to exhibit significant Ta-$d$ and Sn-$p$ hybridization, the $\Gamma$-centered valence band shifts upward in energy, dominated by Ta-$d$ character with a noticeable Rh-$p$ contribution with comparatively small Sn-$p$ contribution (Figure S11 (c) of SI). The energy separation further decreases; the $\Gamma$-derived Ta-$d$/Rh-$p$ state overtakes the W-derived Ta-$d$/Sn-$p$ state and becomes the valence-band maximum. The changes involve both the W and $\Gamma$ edges and their distinct orbital characters. The orbital projections and the charge redistribution described below are consistent with a substitution-induced change in the local bonding environment.
\par\endgroup

For the conduction band, substituting Si with heavier Ge and Sn reduces the dispersion near the CBM. This reduced dispersion arises from the larger atomic size and weaker orbital overlap of heavier atoms, leading to an increased electron effective mass.

\subsection{Charge-density distribution and bonding characteristics}

\begin{figure}
    \centering
    \includegraphics[width=1\linewidth]{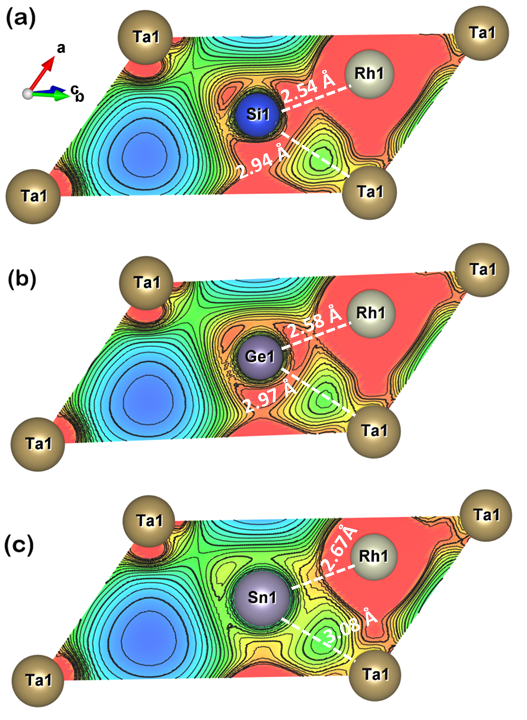}
    \caption{ Valence charge-density contour maps of (a) TaRhSi, (b) TaRhGe, and (c) TaRhSn plotted on a crystallographic plane containing the nearest-neighbor Ta--Rh--$X$ bonding network in the $(0\bar{1}1)$ plane. The contour plots were generated using identical contour intervals and color scales (blue: 0.06 e/\AA$^{3}$; red: 0 e/\AA$^{3}$) to enable direct comparison of the charge distribution. A progressive evolution from a relatively localized charge distribution in TaRhSi to a more spatially extended distribution in TaRhSn is observed.
}
    \label{fig:CHARGE_DENSITY}
\end{figure}

\begingroup To further elucidate the bonding characteristics observed in the electronic-structure evolution in the TaRh$X$ family, the valence charge-density distributions were examined on the crystallographic plane $(0\bar{1}1)$ containing the nearest-neighbor Ta--Rh--$X$ bonding network, as shown in Fig.\ref{fig:CHARGE_DENSITY}. Identical contour intervals and color scales were employed for all compounds, with the blue and red regions corresponding to charge densities of 0.06 and 0 e/\AA$^3$, respectively, enabling a direct comparison of the spatial distribution of valence electrons.
\par\endgroup

\begingroup Figure ~\ref{fig:CHARGE_DENSITY} shows the valence charge-density contours of TaRhSi, TaRhGe, and TaRhSn. A systematic evolution of the charge distribution is observed upon moving from Si to Ge and Sn. In TaRhSi, the valence charge density is relatively localized around the Si atom and confined to a smaller spatial region. Upon replacing Si with Ge and subsequently Sn, the electron density becomes progressively more extended and diffuse around the $X$-atom. This behavior reflects the increasing radial extent of the $X$-$p$ orbitals from Si ($3p$) to Ge ($4p$) and Sn ($5p$) together with the accompanying increase in the lattice parameter and Rh--$X$ bond length across the series. This progression describes the spatial extent of the total valence density. The difference-density and Bader analyses below provide separate evidence about charge redistribution.
\par\endgroup
\begingroup These observations are fully consistent with the orbital-projected band structures discussed in the previous section. In TaRhSi and TaRhGe, the participation of Si-$p$ and Ge-$p$ orbitals near the valence-band edge is consistent with the charge-density contours, which indicate appreciable electronic density localized around the corresponding $X$ atoms. The valence-density contours and orbital projections motivate a comparison of charge redistribution in real space.

The difference-density maps in SI Section~S9 (Fig.~S13) show redistribution relative to neutral atoms on a symmetry-equivalent $(\bar{1}10)$ section. Their red and blue colors denote accumulation and depletion, respectively. The maps show charge accumulation between Rh and its neighbors. The midpoint values are 0.149--0.168~$e$/\AA$^3$ for Rh--Ta and 0.051--0.065~$e$/\AA$^3$ for Rh--$X$. Bader integration shows net electron loss at Ta and net gain at Rh (SI Table~S7). The gain over the Rh basin coexists with local depletion near the Rh site in the difference-density maps. The $X$ site is effectively neutral for Si at the tested grid resolution, gains charge for Ge, and loses charge for Sn. These results support a substitution-dependent local charge redistribution.
\par\endgroup

\begin{figure*}
    \centering
    \includegraphics[width=\linewidth]{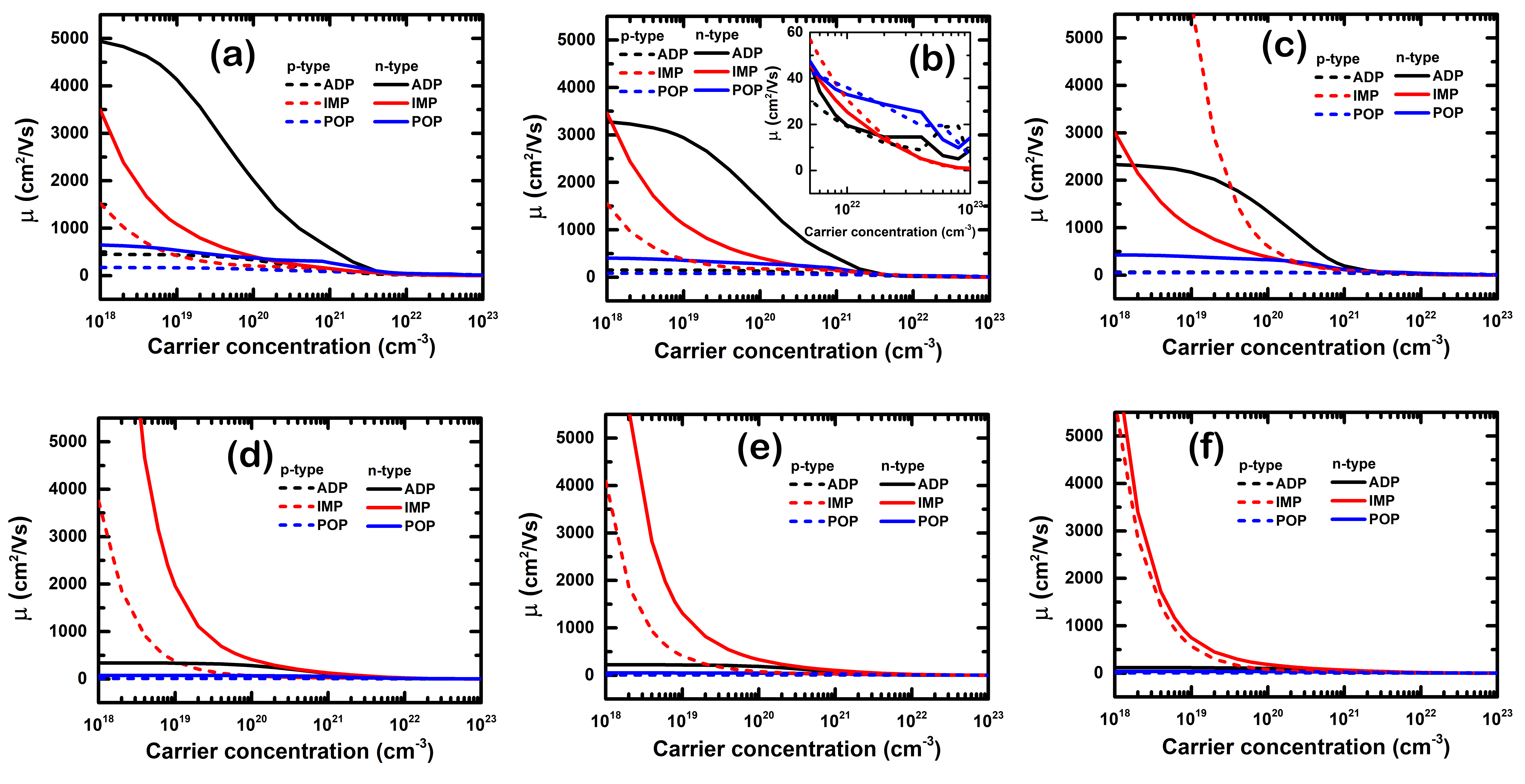}

    \caption{Carrier mobility ($\mu$) as a function of carrier concentration for TaRhSi, TaRhGe, and TaRhSn considering different scattering mechanisms. (a-c) corresponds to $T = 300$ K, while (d-f) represents $T = 1200$ K for  TaRhSi, TaRhGe, and TaRhSn, respectively. Solid lines define $n$-type carriers and dashed lines represent $p$-type carriers. The contributions from acoustic deformation potential (ADP), ionized impurity scattering (IMP), and polar optical phonon scattering (POP) are represented by black, red, and blue lines, respectively.}
    \label{fig:mobility}
\end{figure*}

\subsection{Carrier Mobility and Scattering Rate}
\label{subsec:mobility}
\begingroup Figure~\ref{fig:mobility} shows the calculated mobility $\mu$ versus carrier concentration for $n$- and $p$-type doping at 300 and 1200~K, resolved into ADP, IMP, and POP contributions. The smallest mechanism-limited mobility indicates the strongest limitation within that calculation. POP is important over much of the displayed concentration range, consistent with the polar optical phonon input to AMSET. At high carrier concentrations IMP becomes more competitive in the inset of Fig.~\ref{fig:mobility}(b). Both impurity density and screening influence this trend. Increasing the temperature from 300 to 1200~K lowers the phonon-limited mobilities as phonon populations increase. Differences between electron and hole mobilities also reflect the electronic dispersions and effective masses near the band edges.
\par\endgroup

The mobility of  $n$-type charged carriers decreases along the series TaRhSi to TaRhGe and then to TaRhSn. The behavior in $n$-type mobility can be understood from the electronic band structures (Fig. \ref{fig:band_structure}). Within the semiclassical transport framework, the mobility is given by $\mu = e\tau/m^{*}$, where $\tau$ is the relaxation time and $m^{*}$ is the carrier effective mass. As the $X$ atom is substituted from Si to Ge and Sn in TaRh$X$,  an increase in the electron effective mass is observed (as discussed in preceding section).  Consequently, the $n$-type mobility decreases along the series TaRhSi to TaRhGe and TaRhSn.

The reduction in $\mu$ is particularly pronounced for ADP scattering because the acoustic phonon-limited mobility follows $\mu_{\mathrm{ADP}} \propto C/(m^{*5/2}E_{1}^{2}T)$ within DP theory \cite{bardeen1950deformation}.  The increase in electron effective mass therefore substantially reduces  ADP-limited mobility across the TaRh$X$ series. In contrast, mobilities limited by IMP and POP scattering show a weaker dependence on the effective mass and are largely governed by dielectric screening, impurity concentration, and optical phonon coupling.
\begin{table*}[t]
\centering
\caption{ Indirect PBE and mBJ gaps and signed PBE valence-band offsets. The convention is $\Delta E_{W-j}=E_v(W)-E_v(j)$, where $E_v(j)$ is the highest valence-state energy at $j$.}
\begin{tabular}{lccccc}
\hline
Compound & VBM--CBM & PBE gap (eV) & mBJ gap (eV) & $\Delta E_{W-L}$ (eV) & $\Delta E_{W-\Gamma}$ (eV) \\
\hline
TaRhSi & W--X & 0.88 & 1.05 & $+0.070$ & $+0.190$ \\
TaRhGe & W--X & 1.08 & 1.21 & $+0.020$ & $+0.045$ \\
TaRhSn & $\Gamma$--X & 1.07 & 1.17 & $+0.007$ & $-0.030$ \\
\hline
\end{tabular}
\label{tab:Electronic gap}
\end{table*}

\begin{figure}[htbp] \centering \includegraphics[width=0.9\linewidth,height=0.5\textheight]{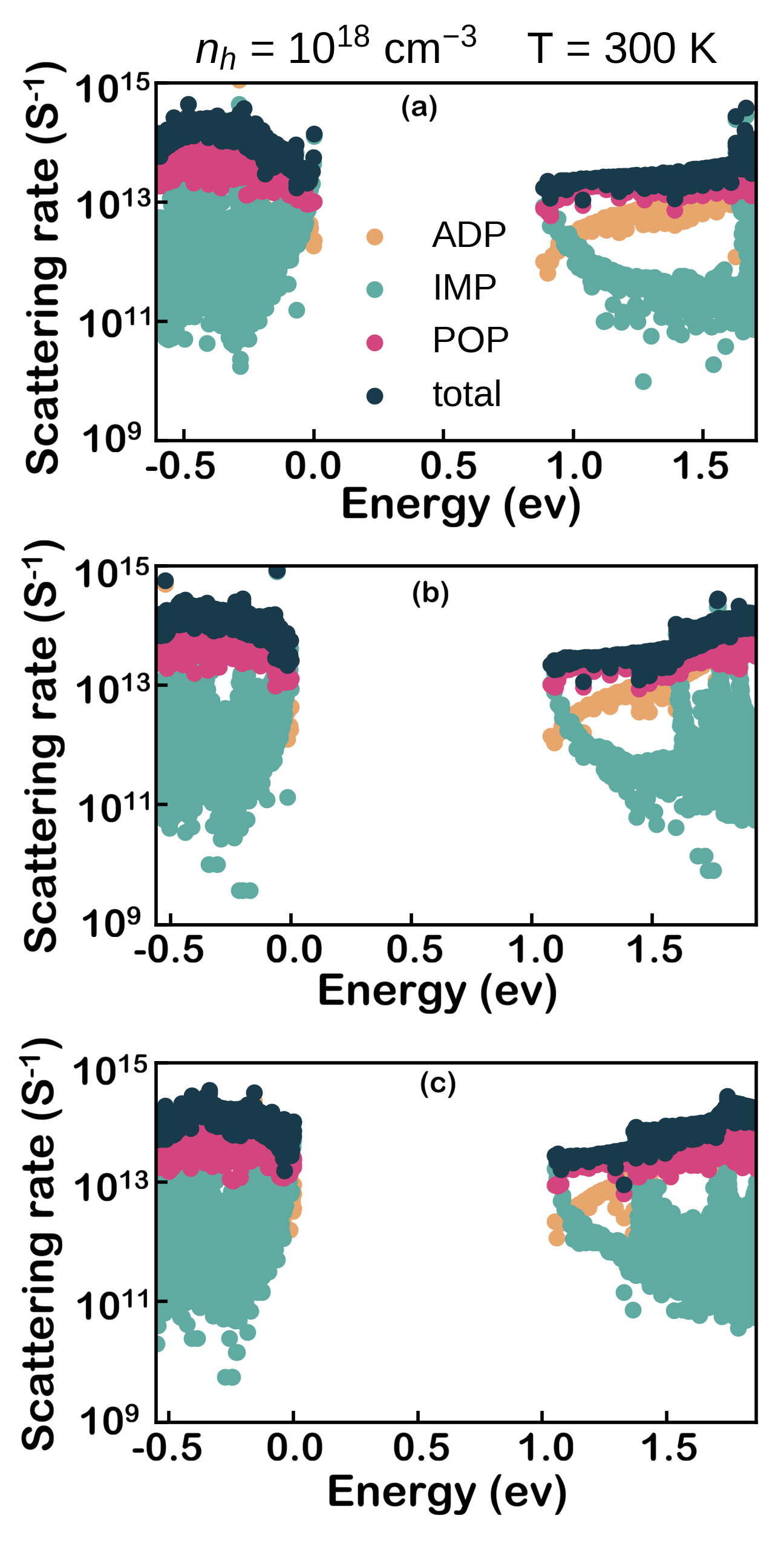} \caption{Energy-dependent carrier scattering rates at $T=300$ K and carrier concentration $n_h = 10^{18}$ cm$^{-3}$ for (a) TaRhSi, (b) TaRhGe, and (c) TaRhSn. The total scattering rate results from the combined contributions of acoustic deformation potential (ADP), ionized impurity (IMP), and polar optical phonon (POP) scattering mechanisms.} \label{fig:phonon_rate} \end{figure}

\begingroup Interestingly, the IMP-limited mobility for $p$-type carriers exhibits a pronounced enhancement near the band convergence region (Fig. \ref{fig:mobility}(c)). One possible contribution is stronger screening when additional valleys raise the density of states at the Fermi level \cite{ashcroft1976solid}. Within Thomas-Fermi theory, the screening wave vector satisfies $q_s^2 \propto g(E_F)$; therefore, the larger density of states associated with band convergence strengthens the screening of the ionized impurity potential \cite{kittel2018introduction}. Since the ionized impurity scattering rate decreases with increasing screening strength, $\tau_{\mathrm{IMP}}^{-1} \propto |V(q)|^2 \propto (q^2 + q_s^2)^{-2}$, impurity scattering is suppressed and the corresponding relaxation time $\tau_{\mathrm{IMP}}$ increases \cite{brooks1951scattering, conwell1950theory, lundstrom2002fundamentals}. According to the relation $\mu_{\mathrm{IMP}} = e\tau_{\mathrm{IMP}}/m^*$ ~\cite{lundstrom2002fundamentals}, the longer relaxation time directly leads to an enhancement of the impurity-limited mobility.
\par\endgroup

\begingroup The energy-dependent carrier scattering rates for TaRhSi, TaRhGe, and TaRhSn at $T=300$ K and carrier concentration $n_h=10^{18}$ cm$^{-3}$ are shown in Fig. \ref{fig:phonon_rate}. The total scattering rate arises from the combined contributions of ADP, IMP, and POP mechanisms. For TaRhSi and TaRhGe, POP scattering dominates over most of the energy range, indicating that long-range polar optical phonon interactions play the primary role in limiting carrier transport. In contrast, TaRhSn exhibits overall larger scattering rates with noticeable POP contributions, which is consistent with stronger phonon-assisted carrier scattering in TaRhSn, which may contribute to the reduced carrier mobility in this compound. The interplay of these scattering mechanisms ultimately determines the total relaxation rate and governs the charge transport properties of the TaRh$X$ ($X=$ TaRhSi, TaRhGe, TaRhSn) HH compounds. At $n_h=2\times10^{21}$~cm$^{-3}$ and 300~K, the energy-resolved rates for all three compounds in SI Section~S11 (Fig.~S14) show appreciable ADP and POP contributions. ADP is often larger at more negative energies, while POP remains appreciable toward the valence-band edge. IMP is generally smaller over much of the plotted range, with overlap between mechanisms. The mechanism-resolved mobility curves in Fig.~\ref{fig:mobility} also cover this concentration range. The 300~K comparison is at the carrier density near the predicted TaRhSn optimum.
\par\endgroup
\subsection{Lattice thermal conductivity and phonon behavior}
\label{thermal_con}
The $\kappa_l$ is a fundamental parameter dictating TE performance, with a low $\kappa_l$ required for promising ZT. Slack model is widely used to estimate $\kappa_l$ in diverse materials,\cite{PhysRevLett.101.035901,skoug2010structural,nielsen2013lone} offering rapid evaluation and qualitative insight into thermal transport.\cite{qin2016resonant,lee2014resonant,xiao2016origin} However, it often exhibits significant deviations from experimental values,\cite{jia2017lattice,carrete2014finding,miller2017capturing,petretto2018high,plata2017efficient,seko2015prediction,toher2014high,van2016high} limiting its reliability for high-throughput screening.

\begingroup We evaluated $\kappa_l$ with the SMRT and iterative LBTE solutions (Sec.~\ref{sec: thermal_con}).~\cite{PhysRev.148.766} Both methods yield the same ordering across compositions. The iterative values are close to the SMRT curves over the displayed 300--1200~K range. This comparison measures the numerical effect of the collective solution for the same force constants. It does not separate normal and Umklapp contributions.
\par\endgroup

\begin{figure}
    \centering
\TaRhLatticePlot
\caption{ Lattice thermal conductivity as a function of temperature. Black, red, and blue curves and matching open markers denote TaRhSi, TaRhGe, and TaRhSn, respectively. Lines show SMRT and circles show the iterative solution. The compound assignments follow the colors of the corresponding lines.}
    \label{fig:kappa}
\end{figure}
\begin{figure*}
    \centering
    \includegraphics[width=\linewidth]{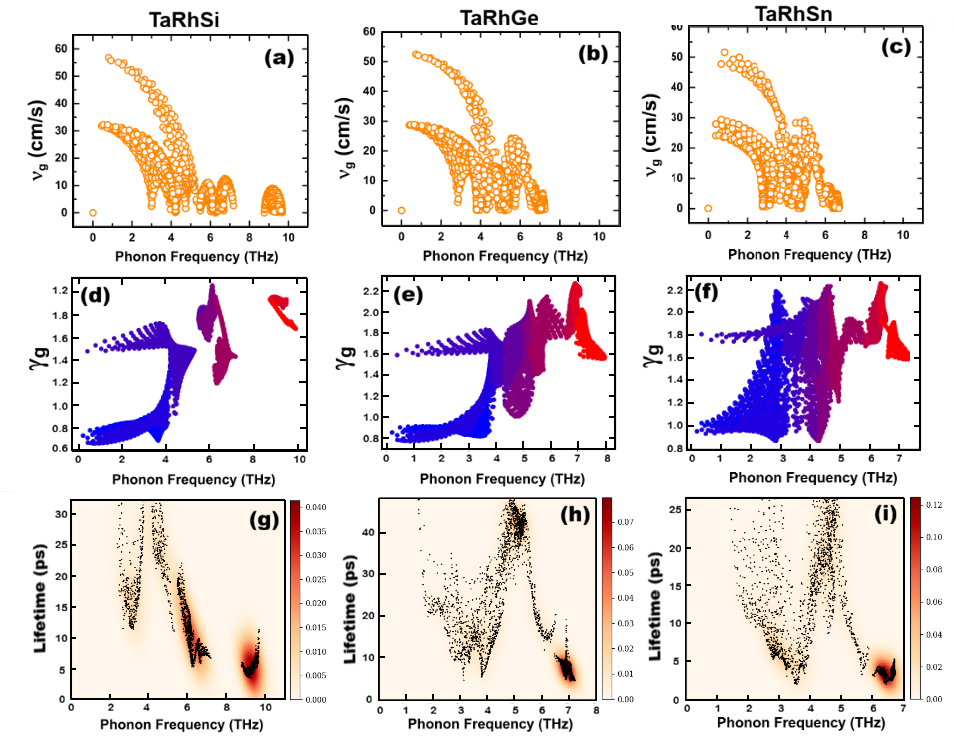}
    \caption{Variation of phonon transport properties with phonon frequency of TaRh$X$ ($X=\mathrm{Si, Ge, Sn}$) HH compounds. (a-c) phonon group velocities, $v_g$, (d-f) mode Gr\"uneisen parameters, $\gamma_g$, and (g-i) phonon lifetimes of the TaRhSi, TaRhGe, and TaRhSn HH compounds respectively.}
    \label{fig:phonon_properties}
\end{figure*}
\begin{figure*}
\centering
\includegraphics[width=\linewidth,height=0.90\textheight,keepaspectratio]{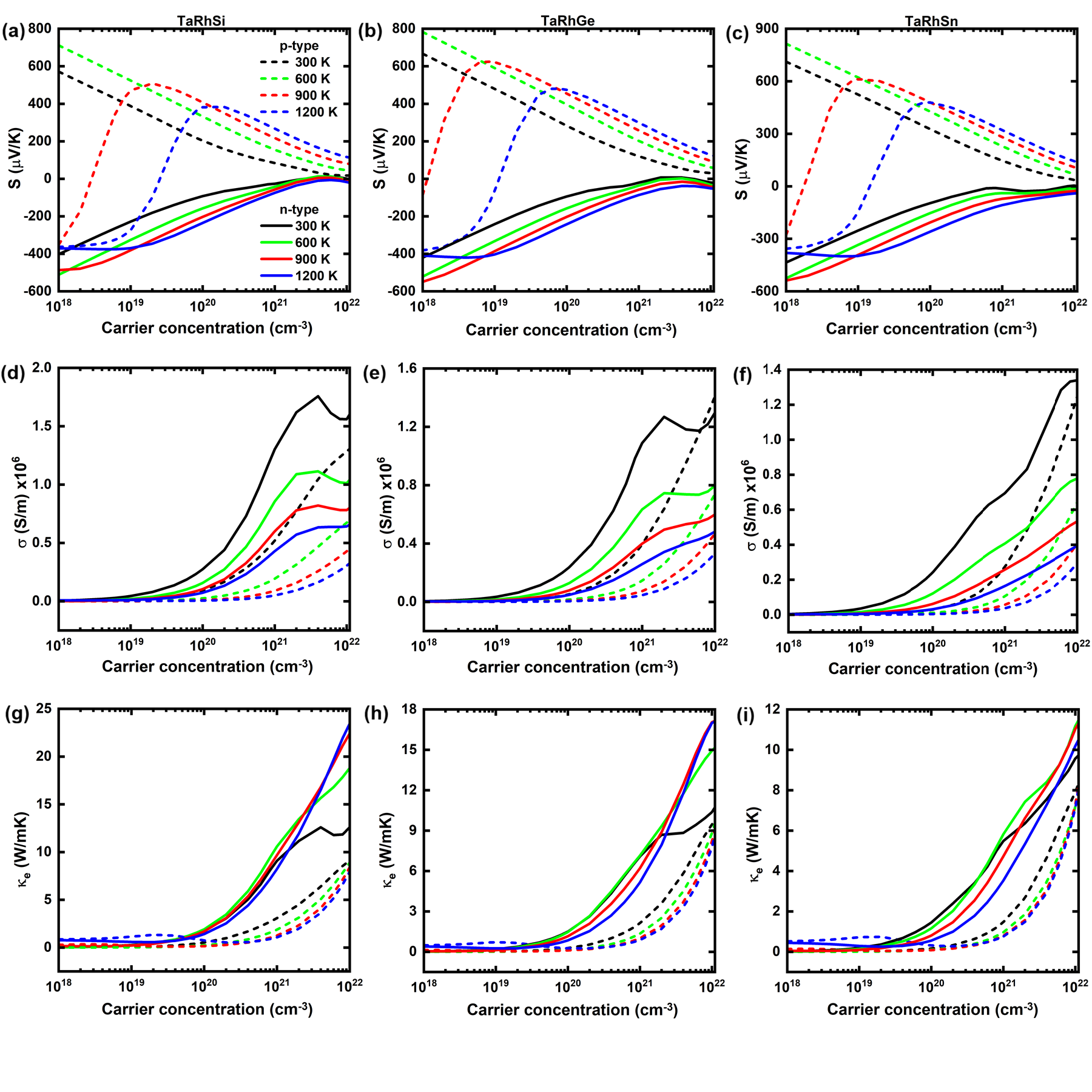}
\caption{ Calculated Seebeck coefficient (a--c), electrical conductivity (d--f), and electronic thermal conductivity (g--i) for TaRhSi, TaRhGe, and TaRhSn, from left to right. Dashed curves denote $p$-type doping and solid curves denote $n$-type doping.}
\label{fig:TE_properties}
\end{figure*}
\begin{figure}
\centering
\includegraphics[width=\linewidth,height=0.5\textheight,keepaspectratio]{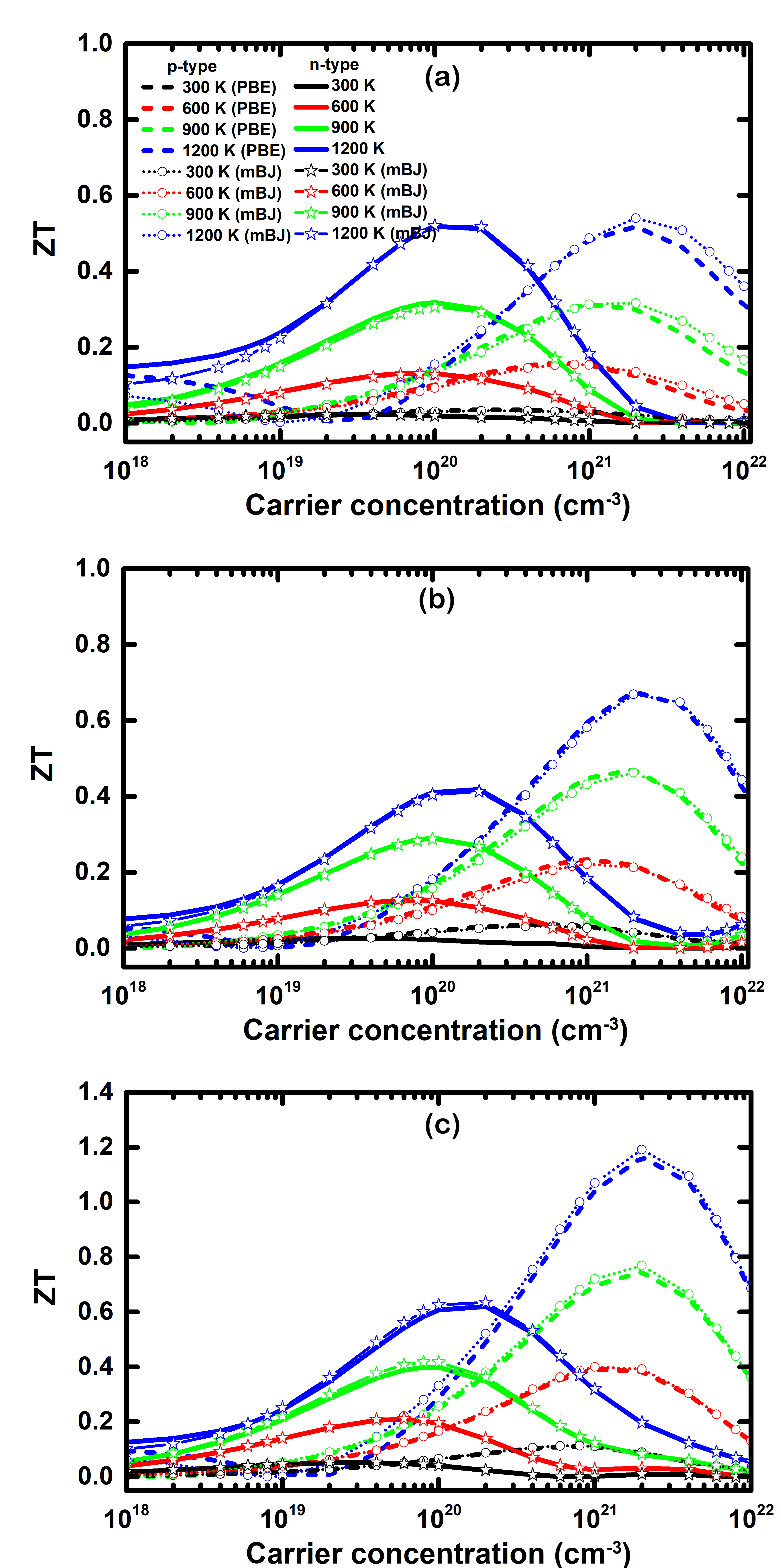}
\caption{ AMSET $ZT$ for (a) TaRhSi, (b) TaRhGe, and (c) TaRhSn. Dashed and solid curves denote $p$- and $n$-type PBE results, respectively. Circles and stars denote $p$- and $n$-type mBJ results, respectively.}
\label{fig:AMSET_ZT}
\end{figure}
\begin{figure*}
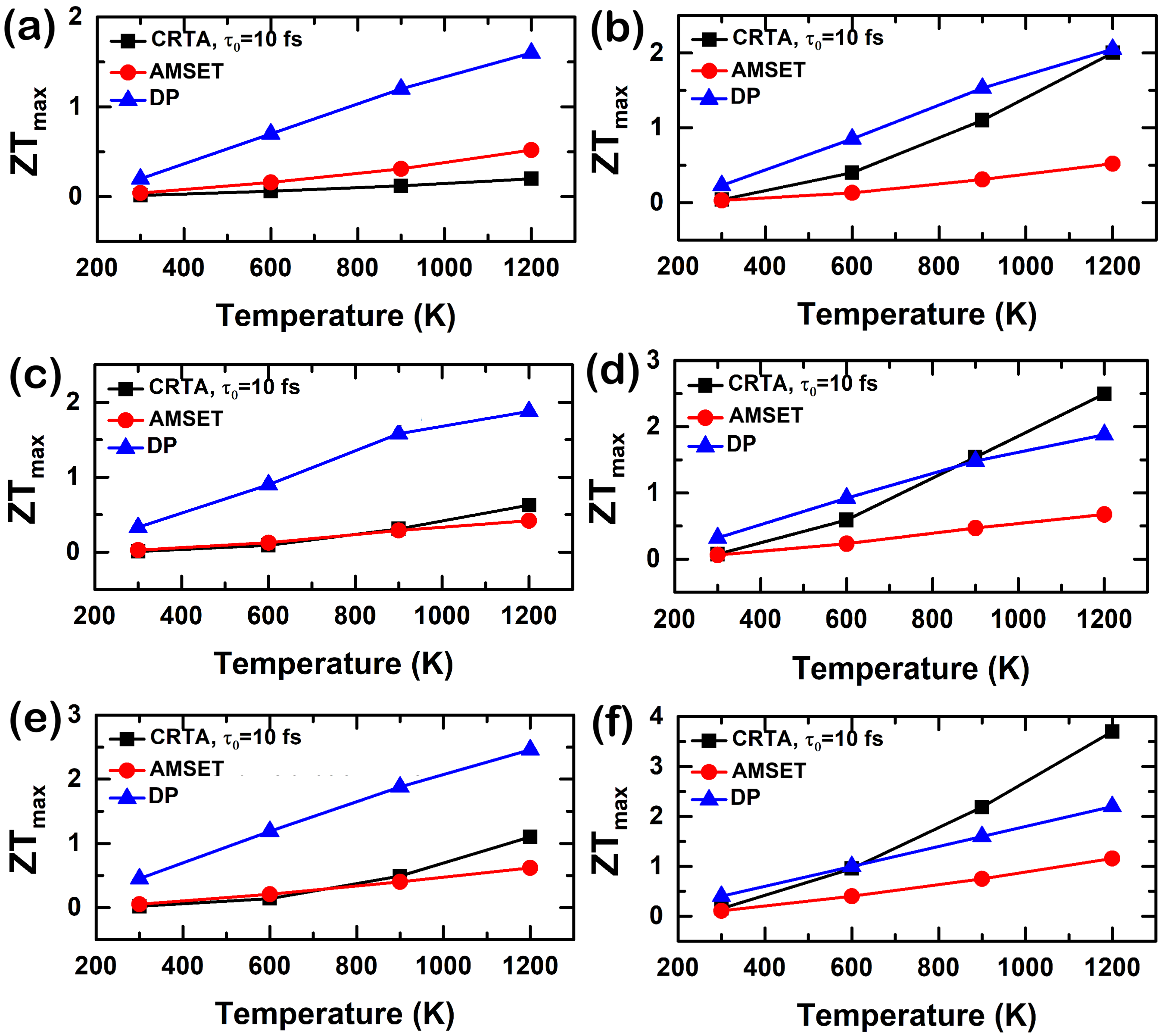

    \centering
\TaRhComparisonPlot
\caption{ Maximum $ZT$ versus temperature for TaRhSi (a, b), TaRhGe (c, d), and TaRhSn (e, f), with $n$-type results in the left column and $p$-type results in the right. Squares denote CRTA, circles denote AMSET, and triangles denote DP in every panel.}
    \label{fig:ZT_compare}
\end{figure*}
\begingroup Figure~\ref{fig:kappa} shows the calculated $\kappa_l$ across the three compositions. At 300~K the SMRT estimates are approximately 38, 28, and 15~W\,m$^{-1}$\,K$^{-1}$ for TaRhSi, TaRhGe, and TaRhSn, respectively. The TaRhSn value is of the same order as the previously computed 19.4~W\,m$^{-1}$\,K$^{-1}$.~\cite{kaur2017TaRhSn} The respective SMRT values at 1200~K are about 9, 7, and 4~W\,m$^{-1}$\,K$^{-1}$. Over the simulated range, $\kappa_l$ broadly follows $T^{-1}$, consistent with stronger anharmonic phonon scattering at higher temperature.
\par\endgroup
The calculated phonon dispersion relations (Fig. \ref{fig:phonon_band}) reveal a systematic evolution with the substitution of heavier $X$ atoms in TaRh$X$ ($X =$ Si, Ge, Sn). As the atomic mass increases from Si to Ge to Sn, the phonon frequencies shift toward lower values, which can be interpreted from the relation $\omega \propto \sqrt{k/m}$, where $k$ is the effective force constant and $m$ is the atomic mass. The higher $m$ corresponding to heavier atom leads to a noticeable softening of the optical phonon modes, while the acoustic branches near the $\Gamma$ point remain comparatively similar since they are primarily driven by the elastic properties of the lattice. Consequently, TaRhSi exhibits the highest phonon frequencies, followed by TaRhGe and TaRhSn, consistent with the increasing mass of the substituted element.

\begingroup To gain deeper insight into the behavior of $\kappa$, we look into key phonon properties, including the phonon group velocity ($\nu_g$), Gr\"uneisen parameter ($\gamma_g$), and phonon lifetime, as shown in Fig.~\ref{fig:phonon_properties}. Since acoustic phonons are important contributors to $\kappa_l$, our analysis focuses on the acoustic region (0--4~THz) for TaRhX ($X$ = Si, Ge, and Sn) (see Fig.~\ref{fig:phonon_band}). A systematic reduction in $\nu_g$ of the acoustic phonon is observed across the series (Fig. \ref{fig:phonon_properties}(a-c)), which is also reflected in the reduced dispersion of the phonon bands (Fig.~\ref{fig:phonon_band}). The $\gamma_g$ (Fig.~\ref{fig:phonon_properties}(d-f)) depicts a progressive increase with heavier atomic substitution, indicating enhanced lattice anharmonicity and lattice softening. Furthermore, the phonon lifetime (Fig.~\ref{fig:phonon_properties}(g-i)) decreases with increasing atomic mass, suggesting stronger phonon scattering. Overall, the observed reduction in $\kappa_l$ from TaRhSi to TaRhSn arises from the combined effects of reduced $\nu_g$, shortened phonon lifetimes, and increased $\gamma_g$. The calculated phonon dispersions and elastic Debye temperatures also document lattice softening from TaRhSi to TaRhSn (SI Section~S10, Table~S8).

\subsection{Thermoelectric Properties}

\begingroup The TE properties of TaRhX (X = Si, Ge, and Sn) are shown and discussed in this section. The transport coefficients are evaluated by incorporating energy- and momentum-dependent scattering rates calculated using the AMSET code\cite{ganose2021efficient}, extending beyond the commonly employed CRTA and DP theory. The comparison below examines the sensitivity of the TE predictions to the scattering and interpolation assumptions. In this part, the TE properties are also calculated using the BoltzTraP2 code within the CRTA and DP frameworks, enabling a direct evaluation of the differences between these methodologies.
\par\endgroup

\begingroup Furthermore, because the standard PBE functional systematically underestimates semiconductor band gaps, we also performed transport calculations using the mBJ potential within the AMSET model. We observe that mBJ functional generally yields similar transport trends. Consequently, the comprehensive TE data obtained via the mBJ functional are compiled in the SI (Figs.~S15--S17), while only the resulting $ZT$ values are discussed herein.
\par\endgroup

\subsubsection{Seebeck coefficient}

\begingroup Figure~\ref{fig:TE_properties} shows the concentration and temperature dependence of $S$. In the predominantly hole-conducting regime, replacing Si with Ge and Sn generally increases $S$. The closer valence edges and larger fitted hole DOS mass in TaRhSn may contribute to this change (Sec.~\ref{sec:electronic}). At high hole concentrations the Seebeck coefficient generally decreases with increasing concentration, consistent with the qualitative Pisarenko trend. In the degenerate single-parabolic-band limit the relation is
\par\endgroup
\begin{equation}
S = \frac{8 \pi^2 k_B^2}{3 e h^2} \, m^*_{\mathrm{DOS}} \, T
\left( \frac{\pi}{3 n} \right)^{2/3}
\end{equation}
\begingroup Here $n$ denotes the carrier concentration and $m^*_{\mathrm{DOS}}$ is the density-of-states effective mass. The equation illustrates the trend under its single-band assumptions. It should be noted that, at high temperatures (900 and 1200 K) and low carrier concentrations, thermally activated minority carriers become increasingly significant, leading to the onset of bipolar transport. Under these conditions, the contribution of thermally excited electrons competes with that of holes. When the electron contribution to the thermopower outweighs the hole contribution, the net Seebeck coefficient changes sign, resulting in the observed negative values.
\par\endgroup

\begingroup In contrast, the n-type \(S\) displays only a modest change across the TaRhX series. This behavior is consistent with the electronic structure of the conduction band, where the conduction-band minimum (CBM) remains at the same high-symmetry k-point, with only minor changes in band curvature upon substitution with heavier X elements. Consequently, the electron effective mass exhibits only a slight increase from Si to Sn, leading to a relatively weak enhancement in \(m^*_{\mathrm{DOS}}\). As a result, the n-type Seebeck coefficient shows only a marginal increase with heavier substitution, in stark contrast to the pronounced improvement observed for p-type transport. The dependence of \(S\) on carrier concentration continues to follow the Pisarenko relation, decreasing at higher doping levels. The small change in band dispersion limits further enhancement, indicating that n-type TE performance in this series is comparatively insensitive to chemical substitution.
\par\endgroup

\subsubsection{Electrical Conductivity}
\begingroup Figure~\ref{fig:TE_properties}(d--f) shows the calculated electrical conductivity $\sigma$. It generally rises with carrier concentration, as expected from $\sigma=ne\mu$ when the density increase outweighs the mobility loss. The 300~K $n$-type TaRhSi curve shows a downturn at high carrier concentration. For $p$-type transport, $\sigma$ decreases from TaRhSi to TaRhSn over much of the moderate concentration range, even where TaRhSn has the larger $S$. The results reflect the band velocities and the mobility computed using the ADP, POP, and IMP models. At high concentrations the relative conductivity trends depend on temperature and composition. The plotted electron conductivities are generally larger than the hole conductivities.
\par\endgroup

\subsubsection{Electronic thermal conductivity}

\begingroup Figure~\ref{fig:TE_properties}(g--i) shows $\kappa_e$ for electrons and holes as a function of temperature and net carrier concentration. In a predominantly unipolar regime, the Wiedemann--Franz relation $\kappa_e=L\sigma T$ relates the electronic heat transport to $\sigma$ through the Lorenz number $L$. The calculated hole $\kappa_e$ is generally lower for TaRhSn than for TaRhSi over much of the moderate-doping range. The transport moments sum valence- and conduction-band contributions at a common chemical potential before the open-circuit thermoelectric subtraction. In the scalar two-carrier limit, this adds the bipolar term $\kappa_{\rm bi}=T\sigma_n\sigma_p(S_n-S_p)^2/(\sigma_n+\sigma_p)$ to the separate unipolar terms. Thus the modeled bipolar contribution enters the $ZT$ denominator. Its magnitude is sensitive to the band gap at high temperature and low net doping.
\par\endgroup

\subsubsection{Figure of Merit, $ZT$}

\begingroup At 1200~K, the $p$-type peak $ZT$ rises from about 0.5--0.6 for TaRhSi to 0.7 for TaRhGe and 1.2 for TaRhSn. The TaRhSn peak lies near $2\times10^{21}$~cm$^{-3}$ on the sampled carrier grid, whereas its $n$-type peak is about 0.6 near $10^{20}$~cm$^{-3}$. Notably, the predicted p-type $ZT$ of TaRhSn approaches the experimental performance of several established HH thermoelectrics. For instance, NbFeSb-based alloys have demonstrated peak $ZT$ values exceeding 1.4 at high temperatures \cite{Tavassoli2017}, while optimized TaFeSb- and ZrCoBi-based compounds have achieved experimental peak $ZT$ values of approximately 1.52 and 1.42, respectively, at 973~K \cite{TaFeSb2019,ZrCoBi2018}. These results highlight the competitiveness of TaRhSn with established p-type HH systems. For n-type HH compounds, Hf/ZrCoSb-based alloys have demonstrated peak $ZT$ values exceeding 1 at elevated temperatures \cite{He2017}.
Overall, the predicted $ZT$ of TaRhSn is particularly encouraging, reaching approximately 1.2 at 1200~K.

At fixed $T$, the product $S^2\sigma$ controls the numerator, whereas $\kappa_e+\kappa_l$ determines the heat-transport penalty. SI Table~S9 compares these contributions at a common hole density near the TaRhSn optimum. TaRhSn has a larger p-type $S^2\sigma$ than others. Its $\kappa_l$ at 1200~K is less than half that of TaRhSi. Band convergence could be the possible origin of the enhancement of power factor, but thermal population of several valence edges in every composition at this temperature limits a convergence-only explanation. Alloy and microstructure design could further reduce $\kappa_l$, with potential trade-offs in carrier mobility.

The predicted optimum for TaRhSn represents about 0.12 holes per formula unit, using four formula units in the 6.17~\AA{} conventional cell. At one fully activated hole per substitution this corresponds to about 12\% of one sublattice. Group-IV substitution on Ta (Ti, Zr, or Hf) or group-III substitution on Sn (In or Ga) would lower the nominal valence count and provides candidates for defect screening. Whether they act as shallow acceptors at the required concentrations depends on solubility, charge-state energetics, and competing phases. Rh on the vacant site and Ta/Rh antisites are possible compensating defects if donor charge states are favored. Explicit alloy and defect calculations are needed to test the rigid-band estimate. Approaching the predicted peak also requires experimental verification of high-temperature phase retention, doping, and transport.
\par\endgroup

\subsubsection{Comparison of $ZT$ Using Different Relaxation Time Approaches}

\begingroup The TE properties are evaluated within the rigid band approximation using AMSET and BoltzTraP2. While BoltzTraP2 provides relaxation time--independent transport coefficients ($\sigma/\tau$ and $\kappa_e/\tau$), we used either constant $\tau$ or the DP estimate in Eq.~(\ref{eq:tau_dpt}). In contrast, AMSET computes state-dependent $\tau$ using the analytical POP, ADP, and IMP models, yielding transport coefficients directly.
\par\endgroup

In ideal, defect-free HH systems, extrinsic scattering sources such as impurities and grain boundaries are minimal. At elevated temperatures, carrier transport is primarily governed by phonon scattering. While acoustic phonon scattering is often dominant in non-polar systems~\cite{quinn2022electronic, he2016achieving, fu2013electron, fu2012enhanced}, polar optical phonon (POP) scattering plays a significant role in polar compounds and must be considered to study the accurate transport properties.

\begingroup To assess the impact of different approximations, we have compared the three approaches: (i) constant relaxation time approximation (CRTA, $\tau = 10^{-14}$~s)\cite{artini2023roadmap, goyal2021effect, ryu2016computational, parker2010high,chen2016understanding}, (ii) DP theory, and (iii) state-dependent calculations using AMSET \cite{ganose2021efficient}, which include both acoustic and optical phonon scattering. Accurate determination of $\tau$ is crucial, as simplified models such as CRTA neglect its energy and temperature dependence, with DP theory further limited by assumptions of parabolic and isotropic band structures.
\par\endgroup

\begingroup Figure~\ref{fig:ZT_compare} compares the maximum $ZT$ obtained with these three approaches. The full coefficient curves and the DP $\tau$ inputs are in SI Figs.~S18--S23 and Table~S2. The DP model gives higher peak $ZT$ than AMSET in the displayed comparison. Both the electronic interpolation and the relaxation-time approximation differ between BoltzTraP2 and AMSET, so the differences cannot be assigned individually to POP or IMP. A matched ADP-only AMSET calculation would help separate the choice of code and interpolation from the contribution of the additional scattering mechanisms. We regard the spread in $ZT$ as model sensitivity. Benchmarking against experiment or mode-resolved electron--phonon calculations is needed to assess predictive accuracy.
\par\endgroup

\section{Conclusions}
\label{conclusions}

\begingroup We investigated the structural, electronic, phononic, and thermoelectric properties of TaRh$X$ ($X=$ Si, Ge, Sn) half-Heusler compounds using first-principles calculations. Their thermodynamic stability is supported by favorable formation energies and convex hull analysis, while mechanical and dynamical stability are established by satisfying the elastic stability criteria and the absence of imaginary phonon branches along the sampled paths. Short \textit{ab initio} molecular dynamics simulations further confirm the retention of their cubic frameworks. The calculated PBE indirect band gaps are 0.88, 1.08, and 1.07~eV for TaRhSi, TaRhGe, and TaRhSn, respectively. Substitution from Si to Sn promotes the convergence of competing valence-band edges and softens the phonon modes, leading to reduced phonon group velocities and lifetimes. These effects suppress the lattice thermal conductivity, while enhanced valence-band convergence favors the p-type Seebeck coefficient. Consequently, TaRhSn exhibits the highest predicted p-type thermoelectric performance, reaching $ZT \approx 1.2$ at 1200~K for a hole concentration of approximately $2\times10^{21}$~cm$^{-3}$. In contrast, the maximum n-type $ZT$ varies less significantly across the series. Comparisons of CRTA, DP, and AMSET calculations highlight the sensitivity of the predicted thermoelectric performance to the treatment of carrier relaxation and scattering mechanisms, particularly polar optical phonon scattering. Overall, TaRhSn emerges as a promising candidate for high-temperature thermoelectric applications. Further experimental investigations are required to verify phase stability, assess the achievable hole concentration, and establish the practical thermoelectric performance of these compounds.
\par\endgroup

\begin{acknowledgments}
S.M. acknowledges financial support from the Indian Institute of Technology, Bombay, through IPDF. We also acknowledge Prof. Titas Dasgupta for valuable discussions.
\end{acknowledgments}

\section*{Data Availability}
The data that support the findings of this study are available from the corresponding
authors upon reasonable request.

\providecommand{\latin}[1]{#1}
\makeatletter
\providecommand{\doi}
  {\begingroup\let\do\@makeother\dospecials
  \catcode`\{=1 \catcode`\}=2 \doi@aux}
\providecommand{\doi@aux}[1]{\endgroup\texttt{#1}}
\makeatother
\providecommand*\mcitethebibliography{\thebibliography}
\csname @ifundefined\endcsname{endmcitethebibliography}
  {\let\endmcitethebibliography\endthebibliography}{}

\end{document}


\maketitle
\thispagestyle{empty}
\clearpage

\pagestyle{fancy}
\fancyhf{}
\cfoot{S-\thepage}
\renewcommand{\headrulewidth}{0pt}

\setcounter{page}{1}

\section*{Organization of Supporting Information}

\begin{figure}[!htbp]
\centering
\includegraphics[width=1\linewidth]{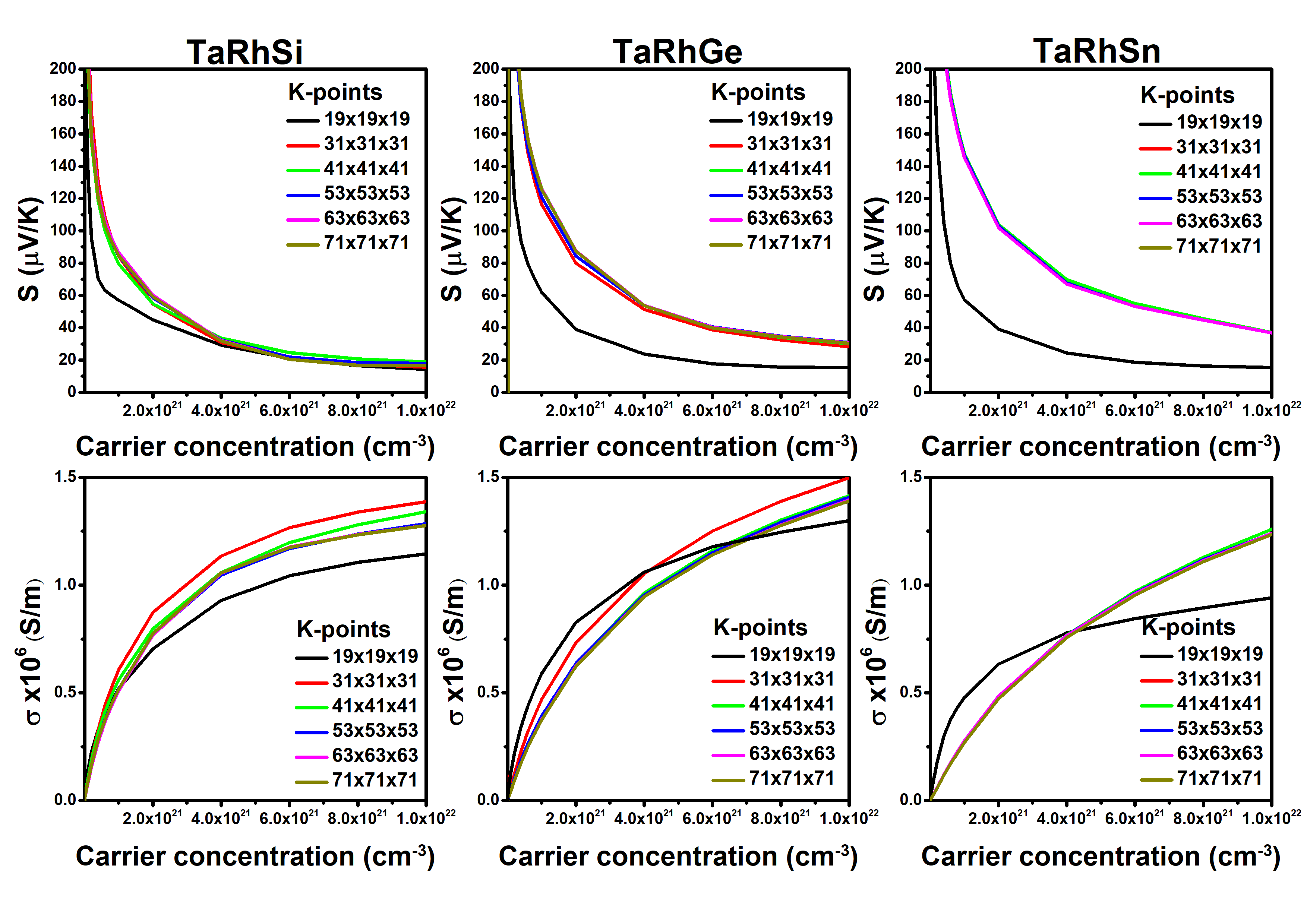}
\caption{\textbf{$k$-point convergence test} of the transport properties, namely the Seebeck coefficient ($S$) and electrical conductivity ($\sigma$), as a function of carrier concentration for p-type TaRhX ($X=\mathrm{Si}$, $\mathrm{Ge}$, and $\mathrm{Sn}$) half-Heusler materials at 300~K.}
\label{fig:K_converge}
\end{figure}

\begin{figure}[!htbp]
\centering
\includegraphics[width=1\linewidth]{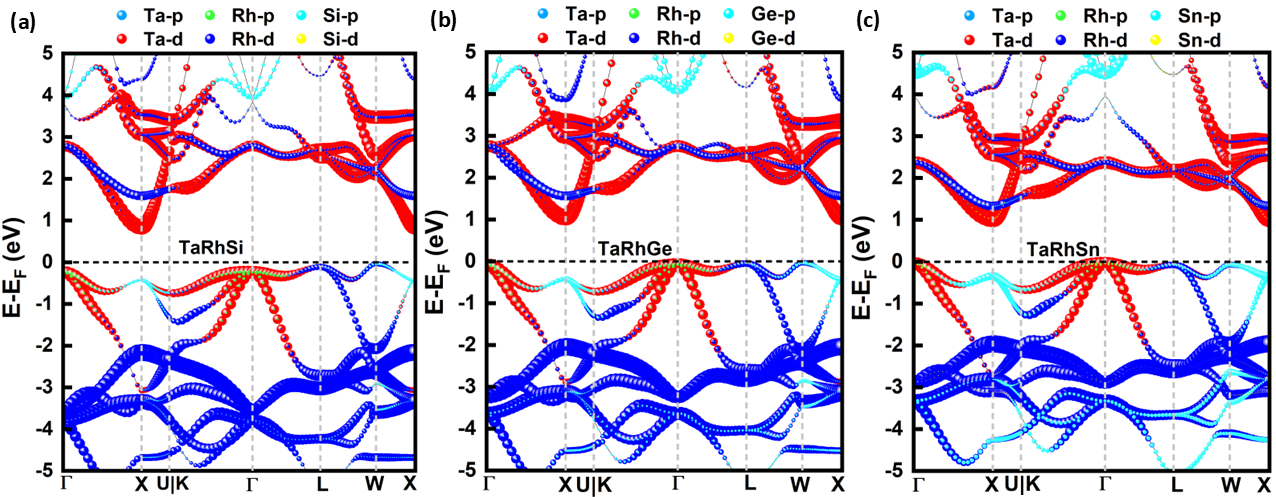}
\caption{Orbital projected band structure (PBAND) for TaRhX (X = Si, Ge, Sn) compounds obtained employing PBE functional.}
\label{fig:PBAND}
\end{figure}

\begin{figure}[!htbp]
\centering
\includegraphics[width=0.5\linewidth]{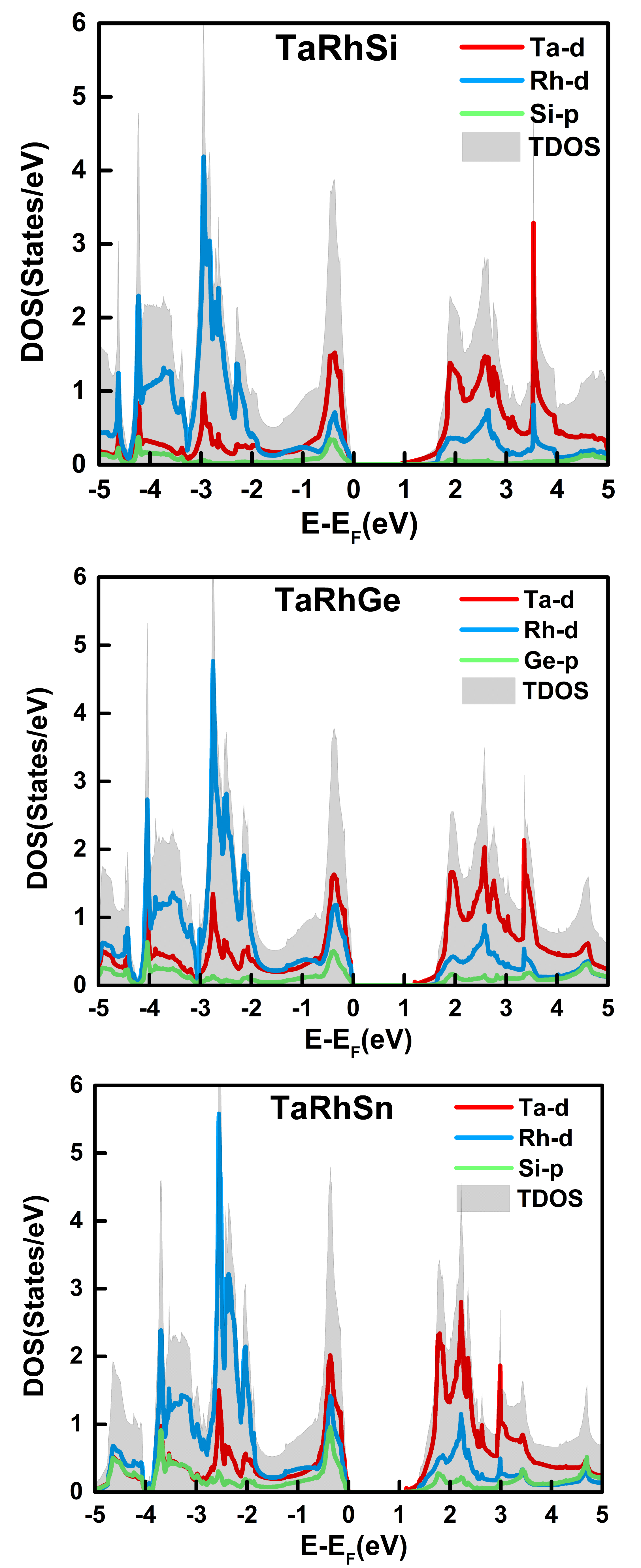}
\caption{Total and orbital-resolved electronic density of states (DOS) for TaRhX (X = Si, Ge, Sn) compounds.}
\label{fig:S5}
\end{figure}

\begin{figure}[!htbp]
\centering
\includegraphics[width=.47\linewidth,height=.68\textheight,keepaspectratio]{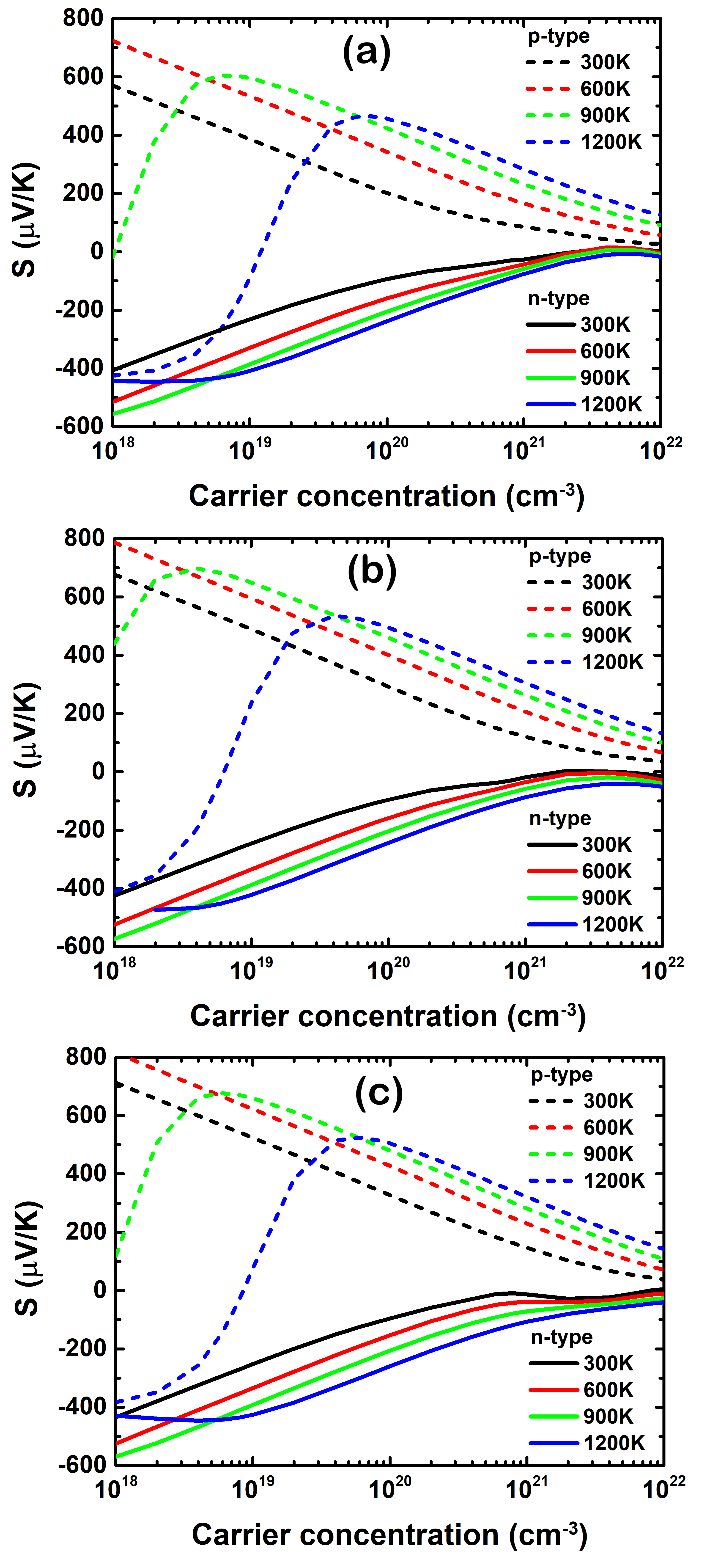}
\caption{Seebeck coefficient ($S$) as a function of carrier concentration for n- and p-type (a-c) TaRhX ($X=\mathrm{Si}$, $\mathrm{Ge}$, and $\mathrm{Sn}$) half-Heusler (HH) compounds at temperatures of 300, 600, 900, and 1200~K, calculated using the mBJ exchange--correlation functional within the AMSET framework.}
\label{fig:mBJ_S}
\end{figure}

\begin{figure}[!htbp]
\centering
\includegraphics[width=.515\linewidth]{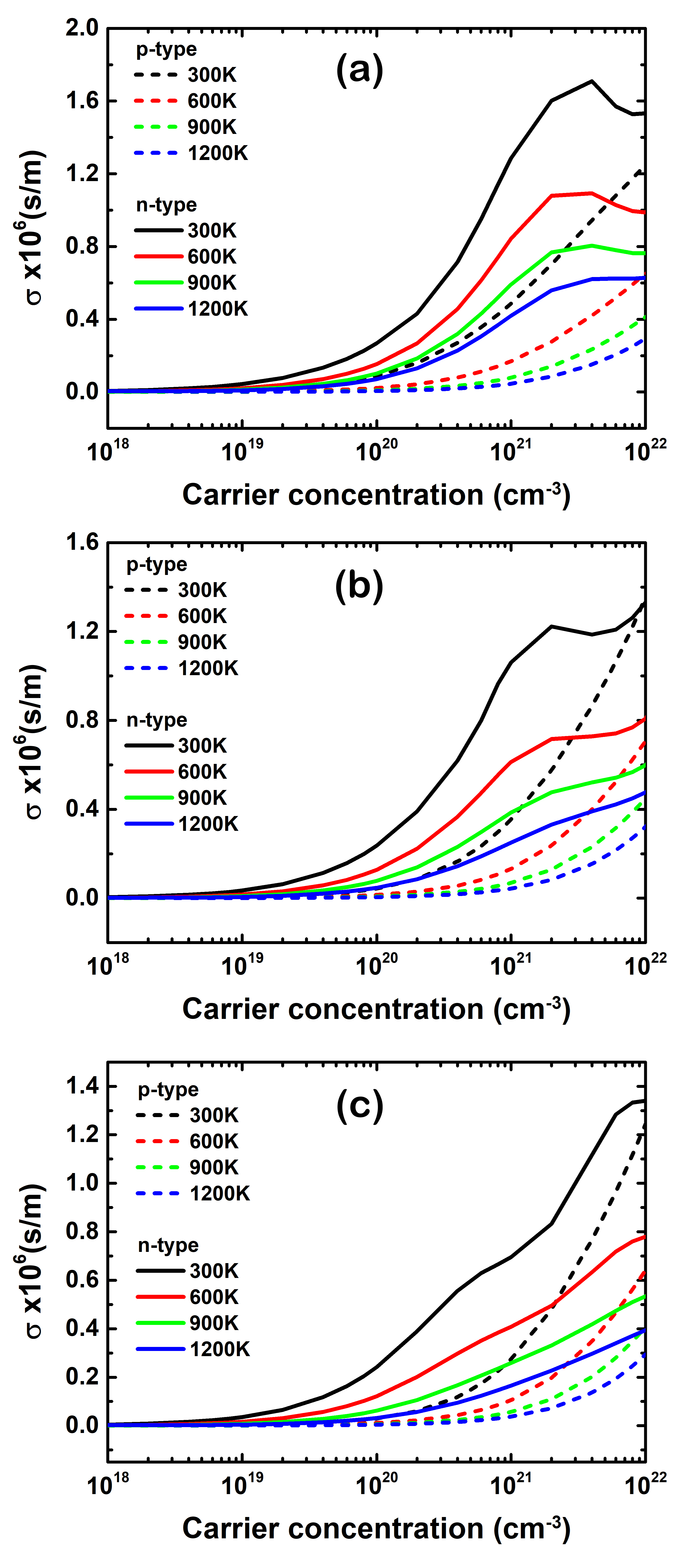}
\caption{Electrical conductivity ($\sigma$) as a function of carrier concentration for n- and p-type (a-c) TaRhX (X=Si, Ge and Sn) HH materials at different temperatures (300, 600, 900, and 1200~K) calculated using the mBJ exchange--correlation functional within the AMSET framework.}
\label{fig:mBJ_sigma}
\end{figure}

\begin{figure}[!htbp]
\centering
\includegraphics[width=.515\linewidth]{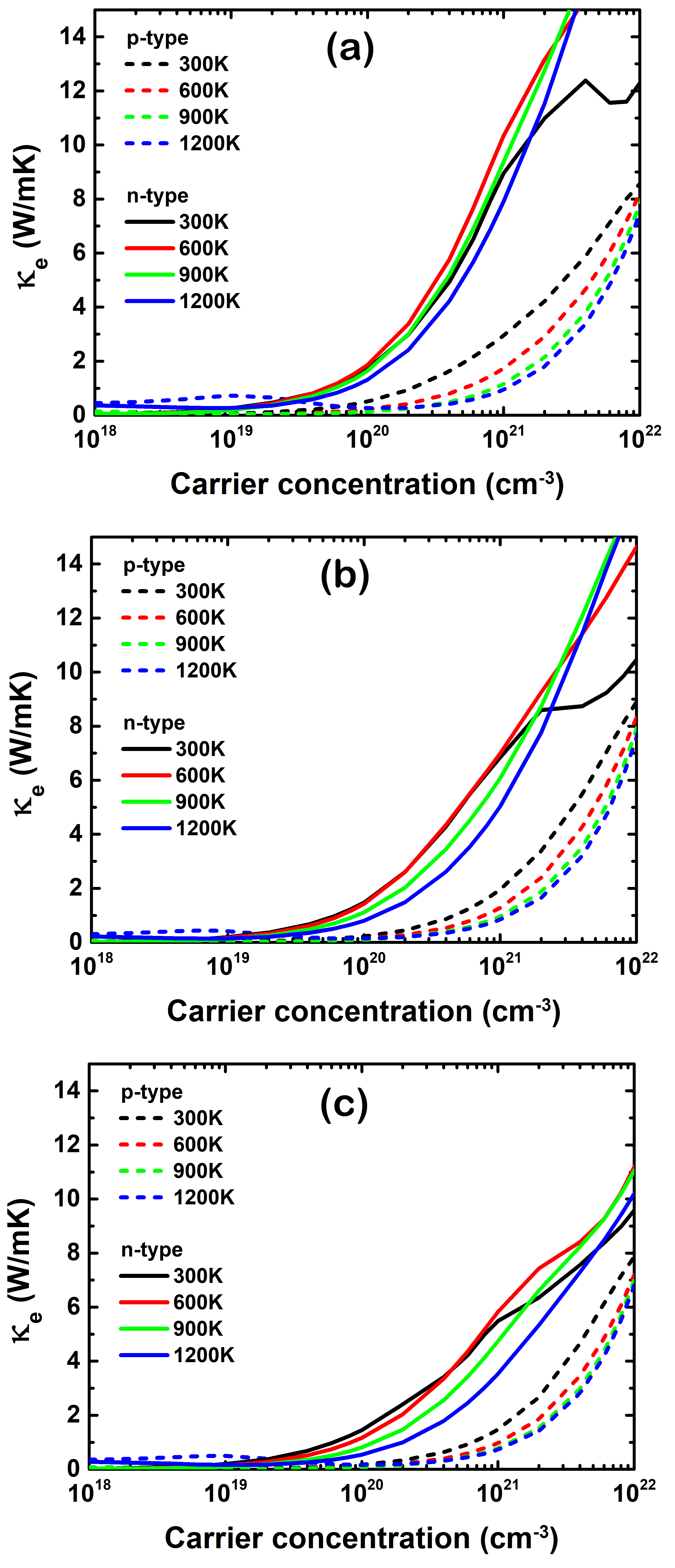}
\caption{Electronic thermal conductivity ($\kappa_e$) as a function of carrier concentration for n- and p-type (a-c) TaRhX (X=Si, Ge and Sn) HH materials at different temperatures (300, 600, 900, and 1200~K) calculated using the mBJ exchange--correlation functional within the AMSET framework.}
\label{fig:mBJ_kappa}
\end{figure}

\begin{figure}[!htbp]
\centering
\includegraphics[width=.50\linewidth]{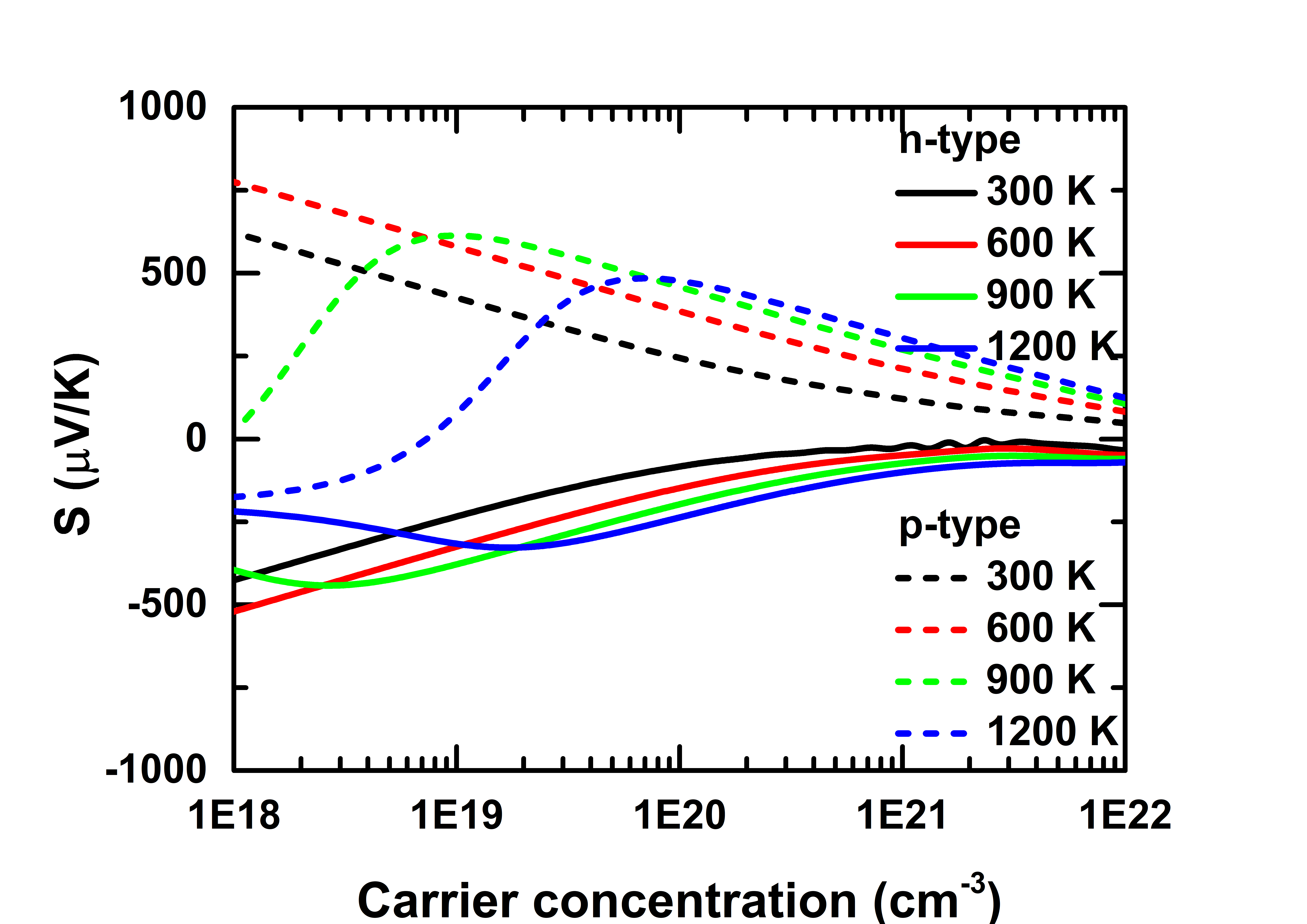}
\includegraphics[width=.50\linewidth]{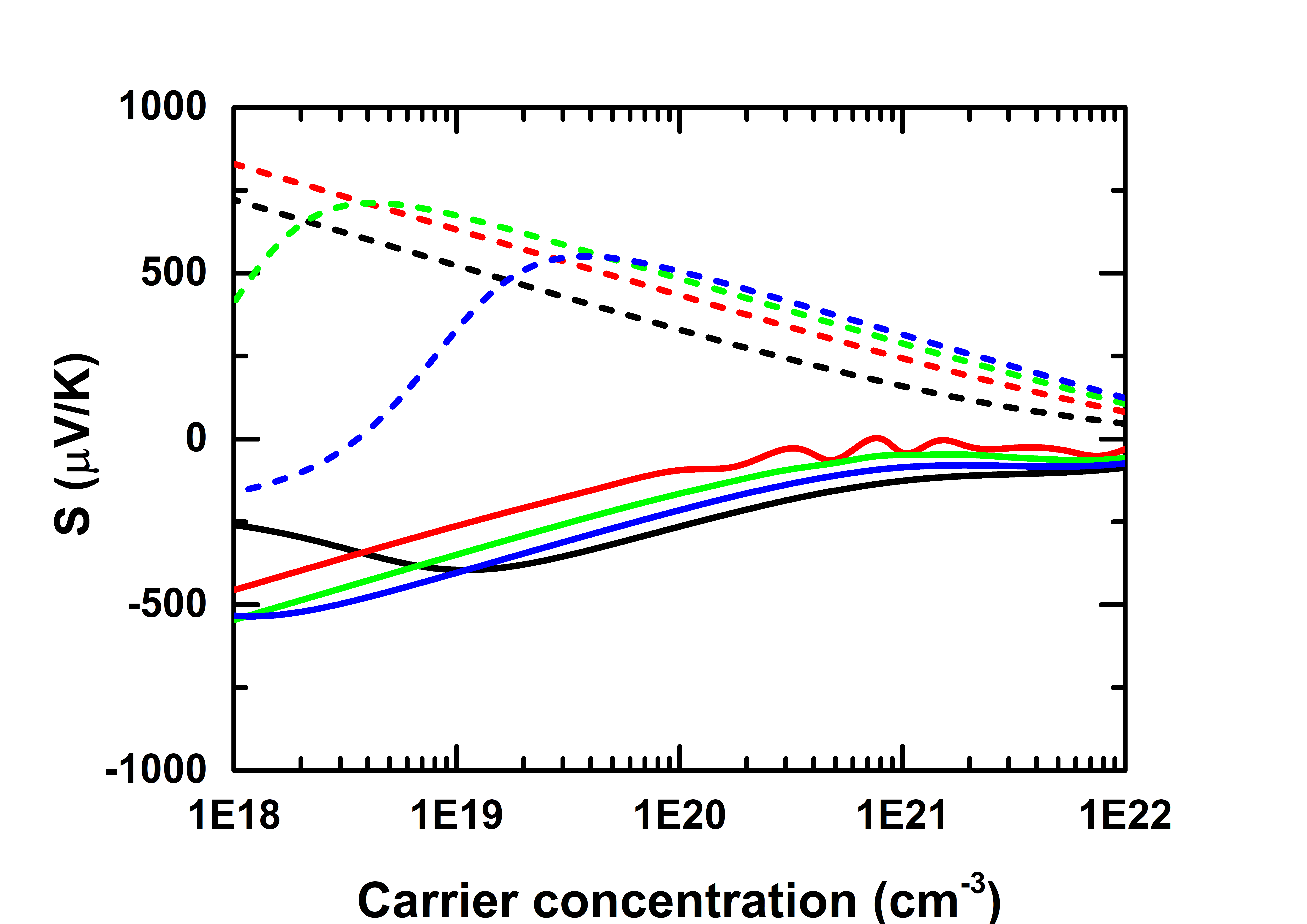}
\includegraphics[width=.50\linewidth]{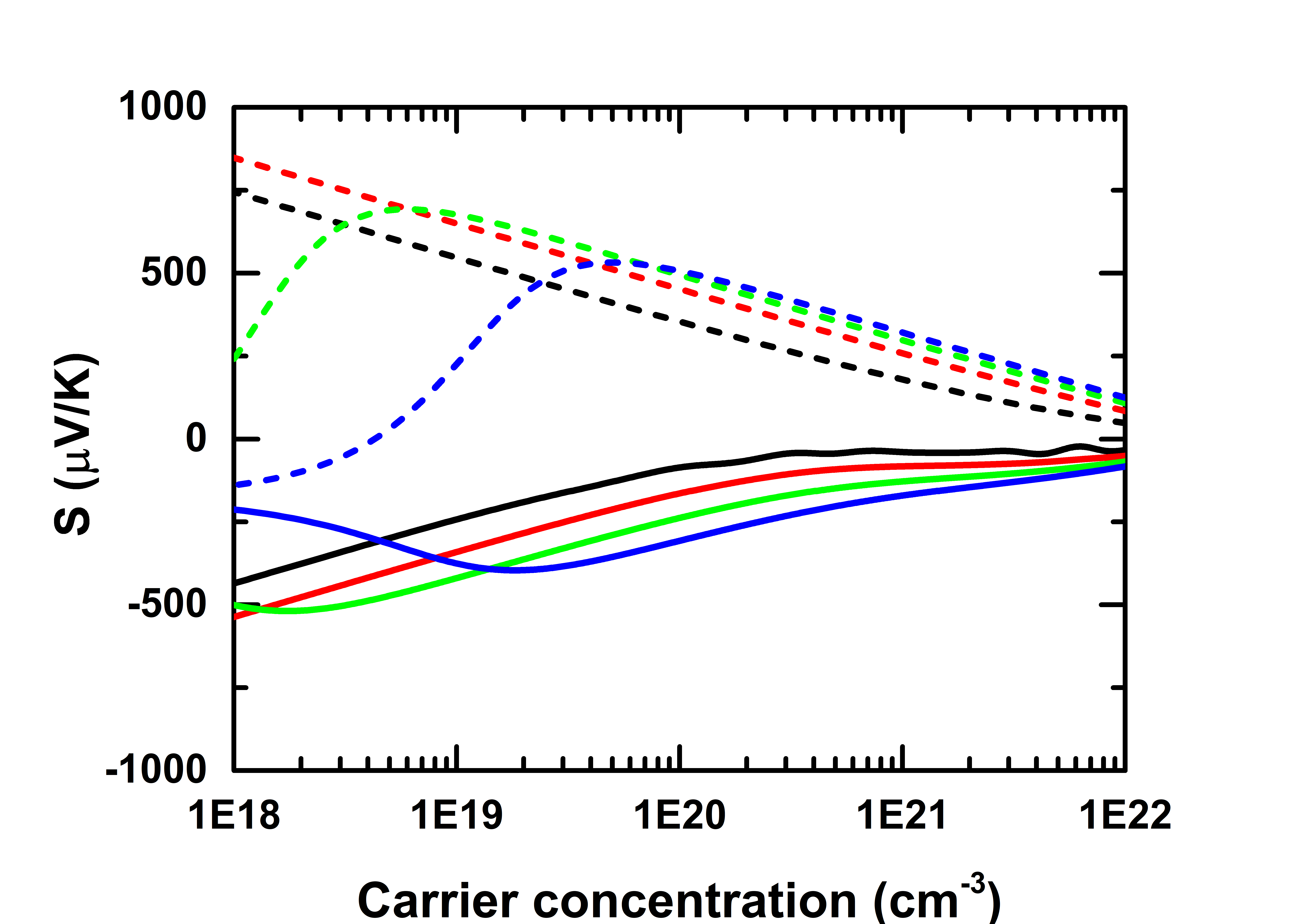}
\caption{Seebeck coefficient ($S$) as a function of carrier concentration for n- and p-type (a-c) TaRhX (X=Si, Ge and Sn) HH materials at different temperatures (300, 600, 900, and 1200~K) calculated using the PBE exchange--correlation functional within the BoltzTrap2 framework.}
\label{fig:S6}
\end{figure}

\begin{figure}[!htbp]
\centering
\includegraphics[width=.54\linewidth]{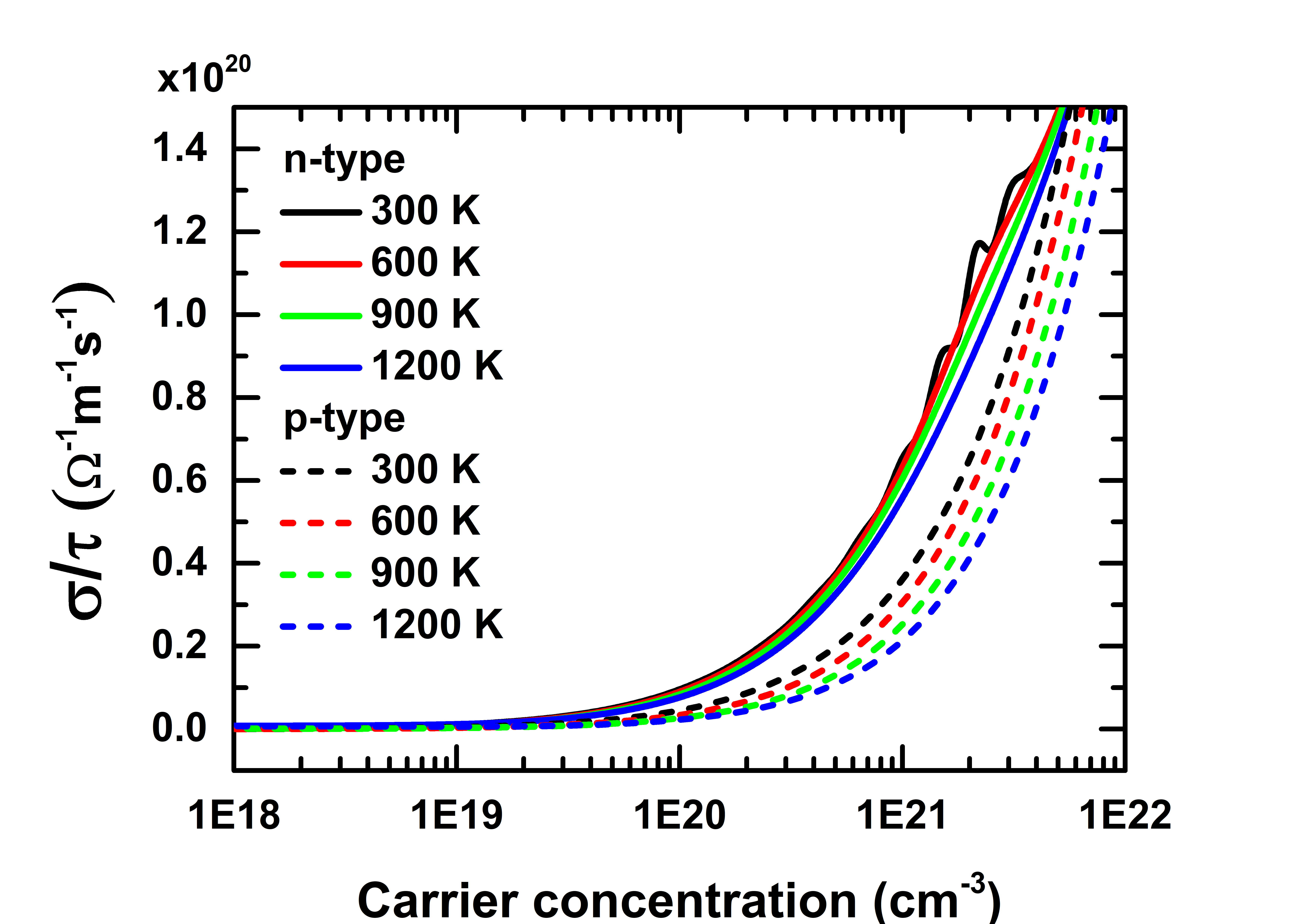}
\includegraphics[width=.54\linewidth]{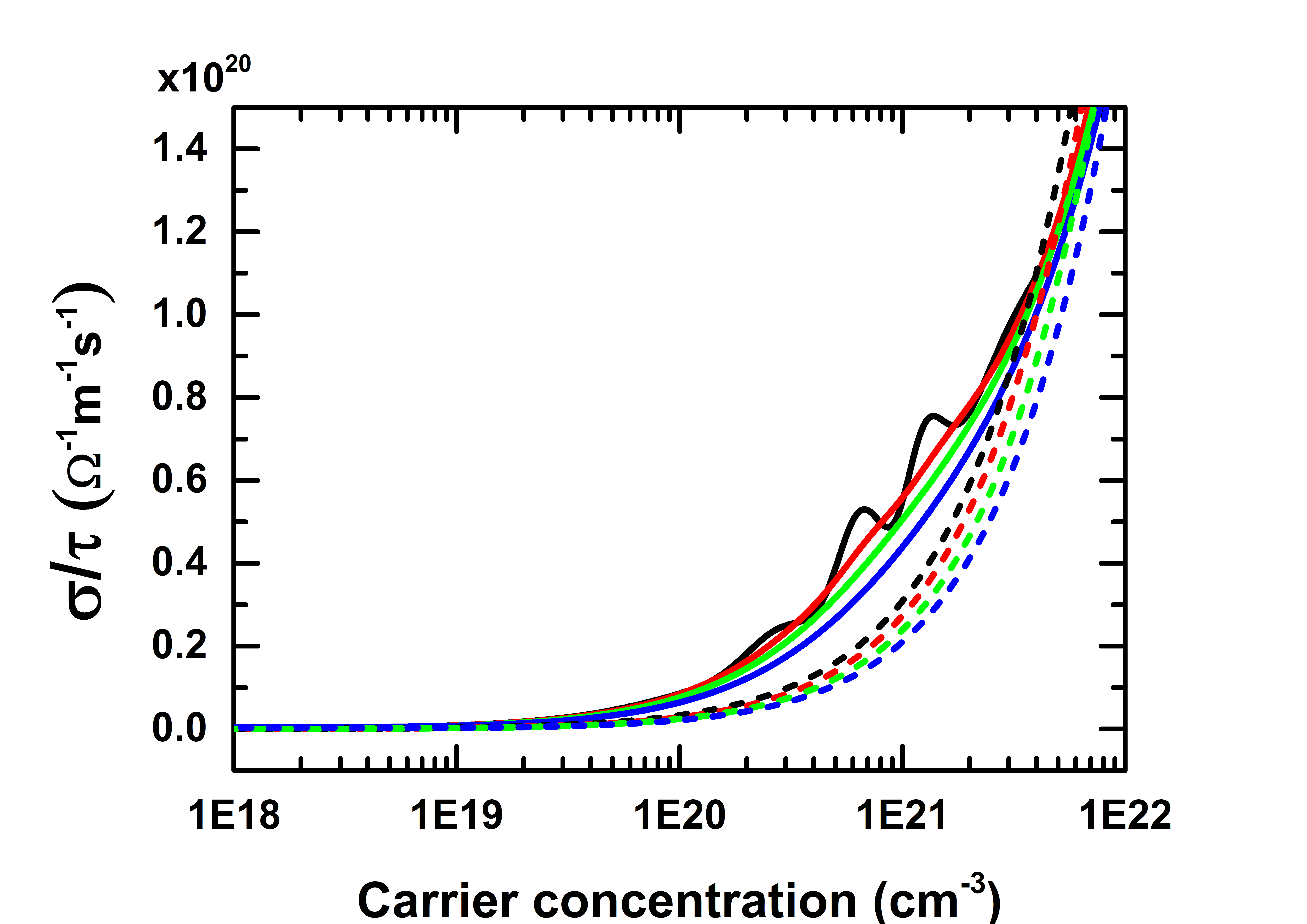}
\includegraphics[width=.54\linewidth]{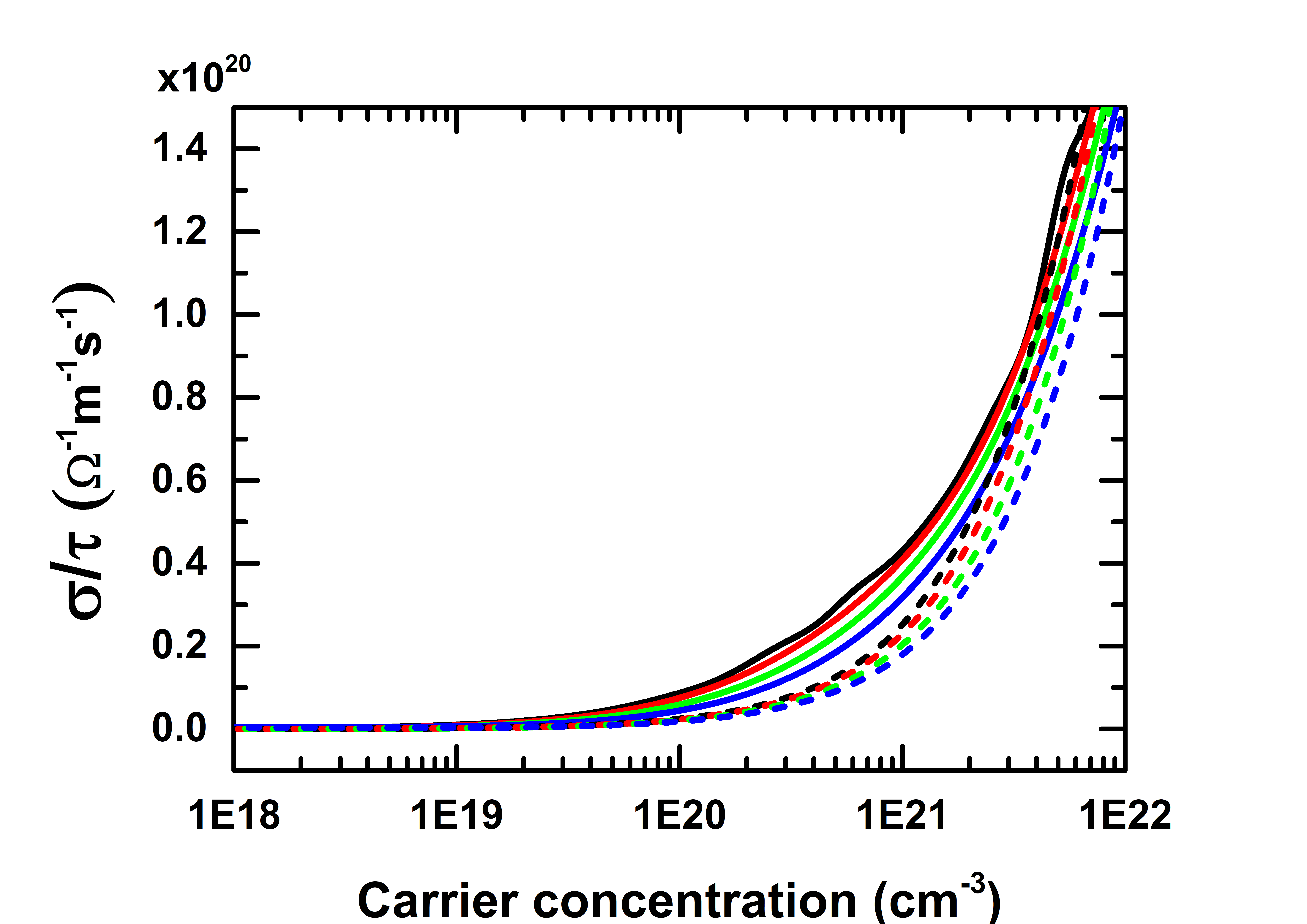}
\caption{Relaxation time independent electrical conductivity ($\sigma/\tau$) as a function of carrier concentration for n- and p-type (a-c) TaRhX (X=Si, Ge and Sn) HH materials at different temperatures (300, 600, 900, and 1200~K) calculated using the PBE exchange--correlation functional within the BoltzTrap2 framework.}
\label{fig:S7}
\end{figure}

\begin{figure}[!htbp]
\centering
\includegraphics[width=.54\linewidth]{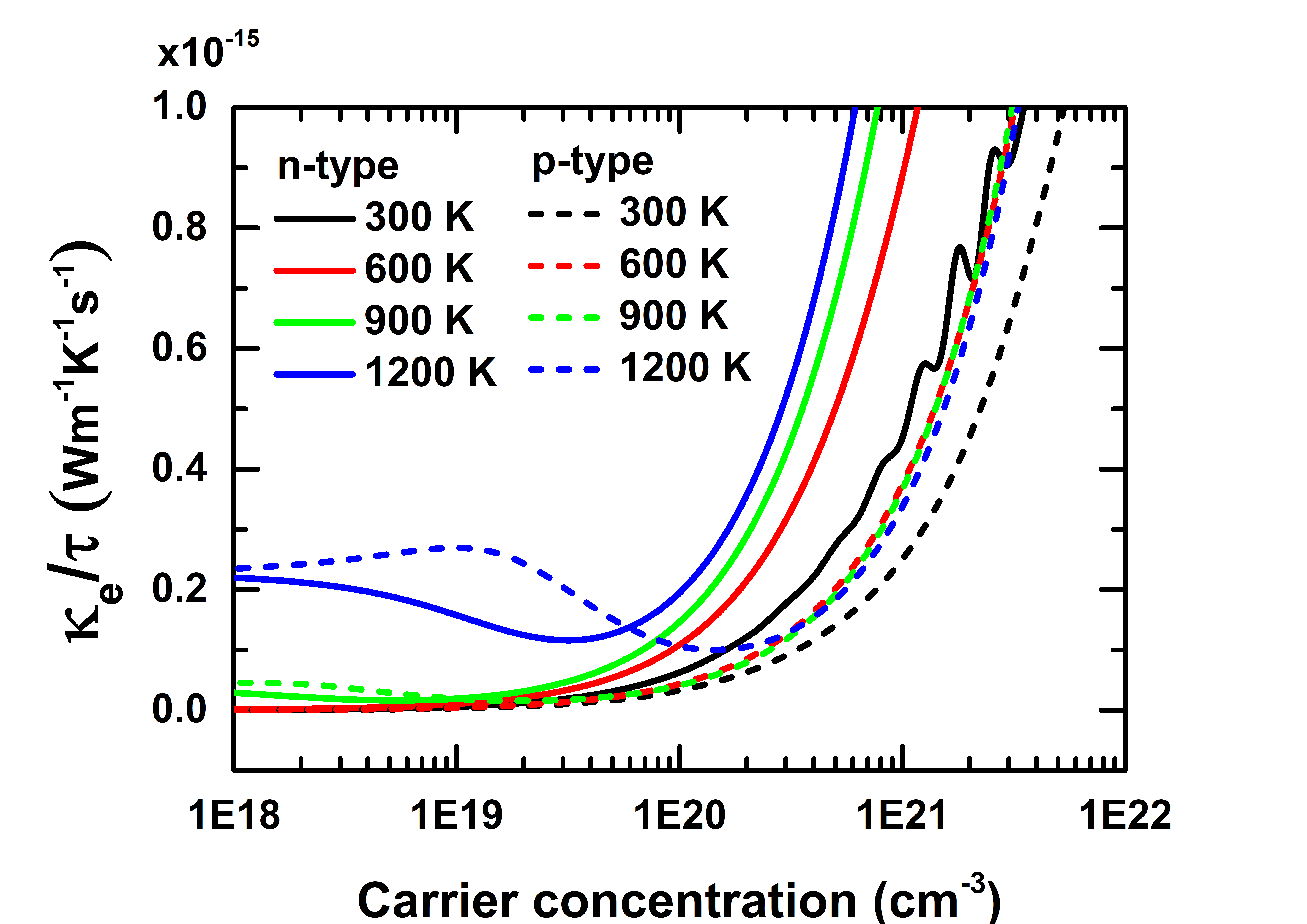}
\includegraphics[width=.54\linewidth]{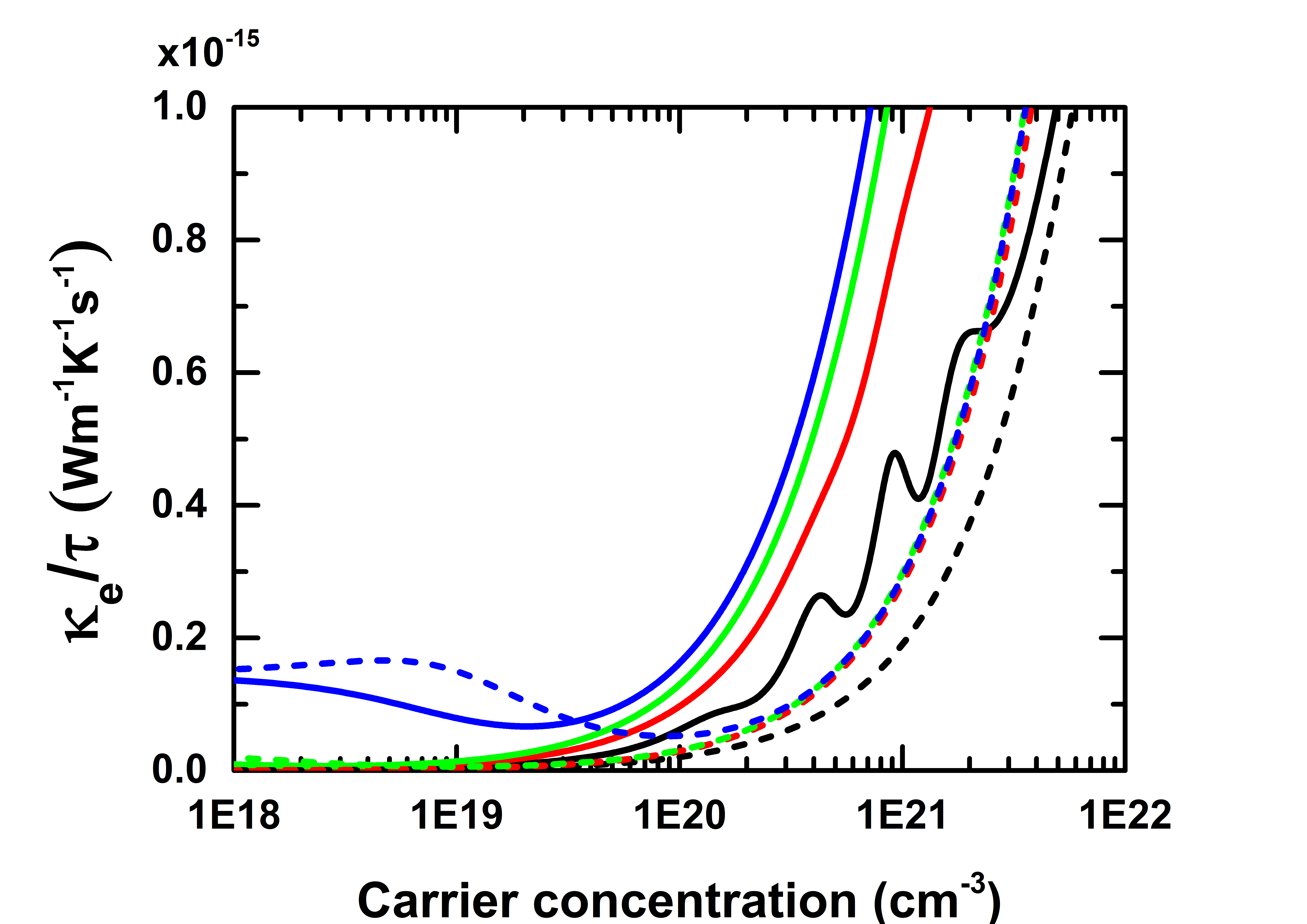}
\includegraphics[width=.54\linewidth]{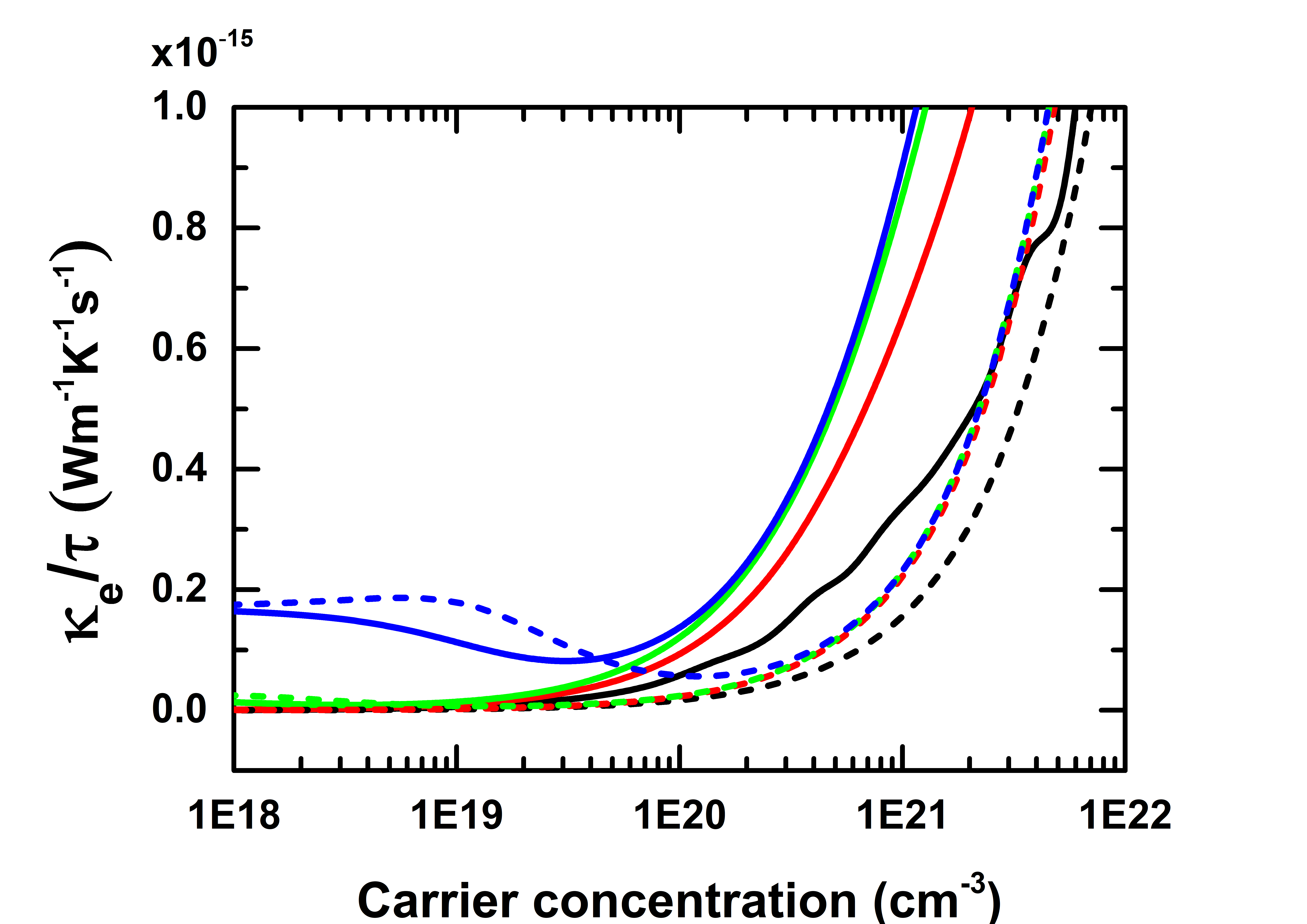}
\caption{Relaxation time independent electronic thermal conductivity ($\kappa_e/\tau$) as a function of carrier concentration for n- and p-type (a-c) TaRhX (X=Si, Ge and Sn) HH materials at different temperatures (300, 600, 900, and 1200~K) calculated using the PBE exchange--correlation functional within the BoltzTrap2 framework.}
\label{fig:S8}
\end{figure}

\begin{figure} \centering \includegraphics[width=.515\linewidth]{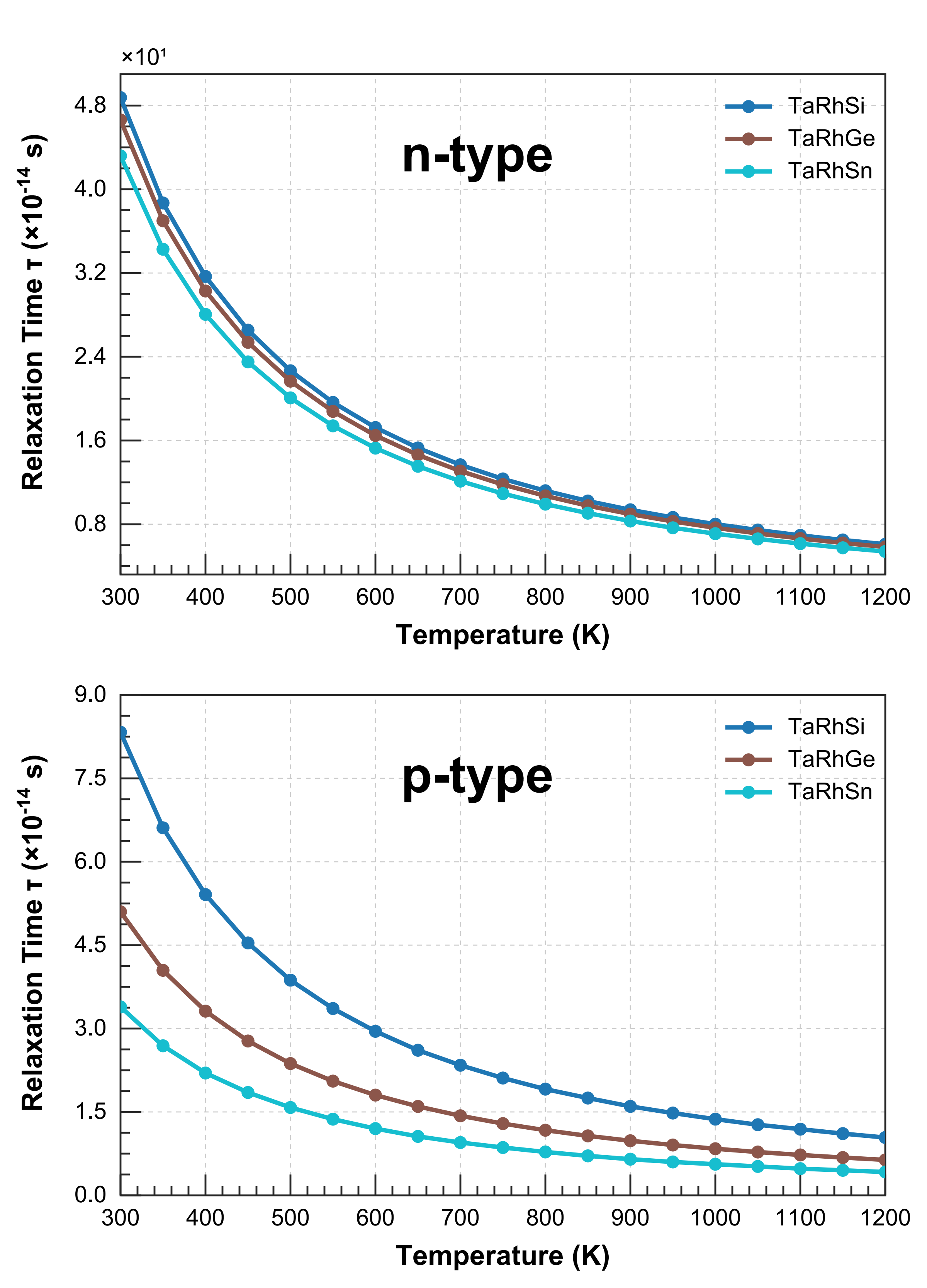} \caption{Temperature-dependent relaxation time ($\tau$), estimated from deformation potential (DP) theory for n-type and p-type $\mathrm{TaRhX}$ HH compounds over the temperature range 300--1200~K.} \label{fig:tau} \end{figure}

\begin{figure}[!htbp] \centering \includegraphics[width=.515\linewidth]{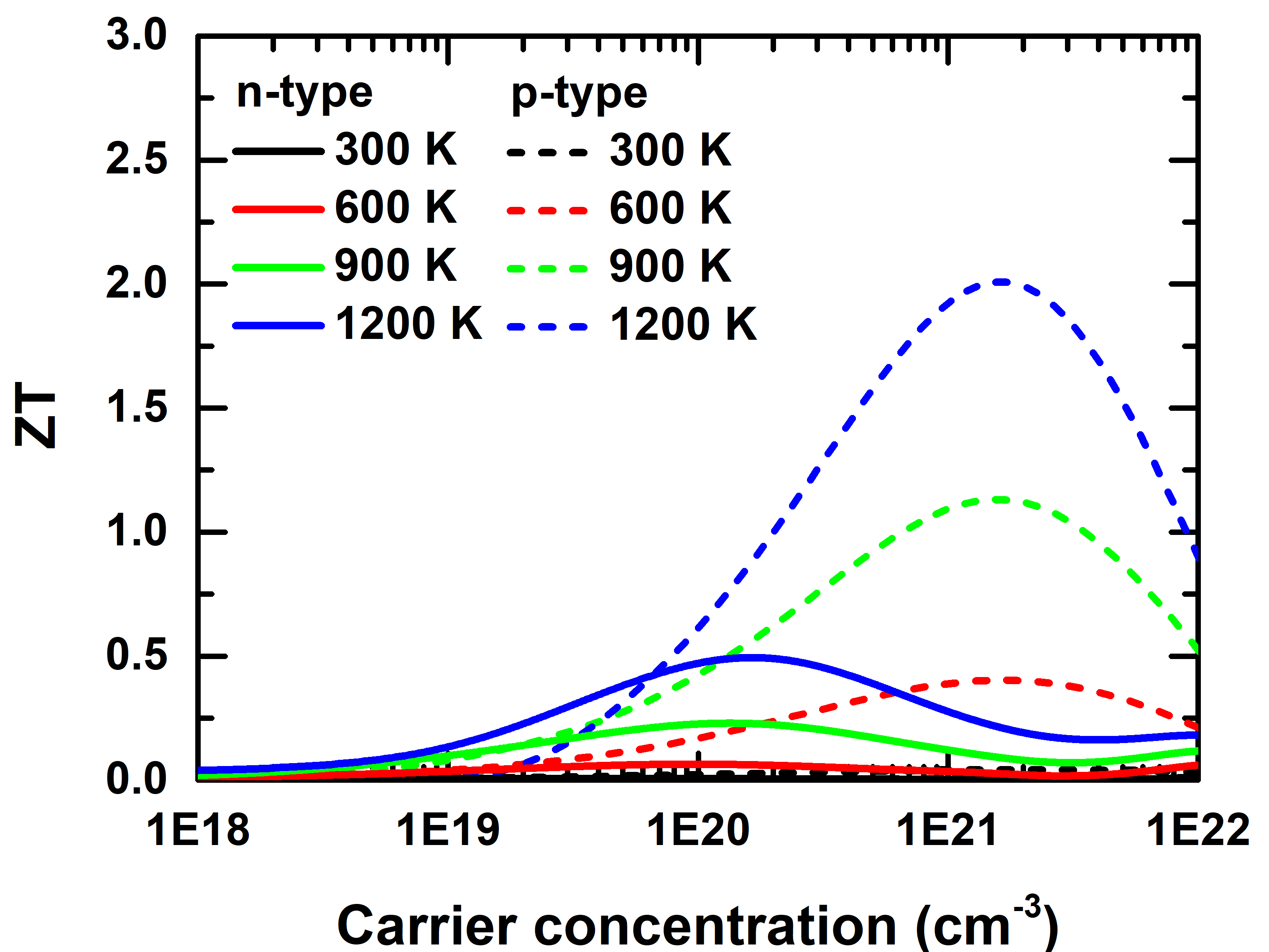} \includegraphics[width=.515\linewidth]{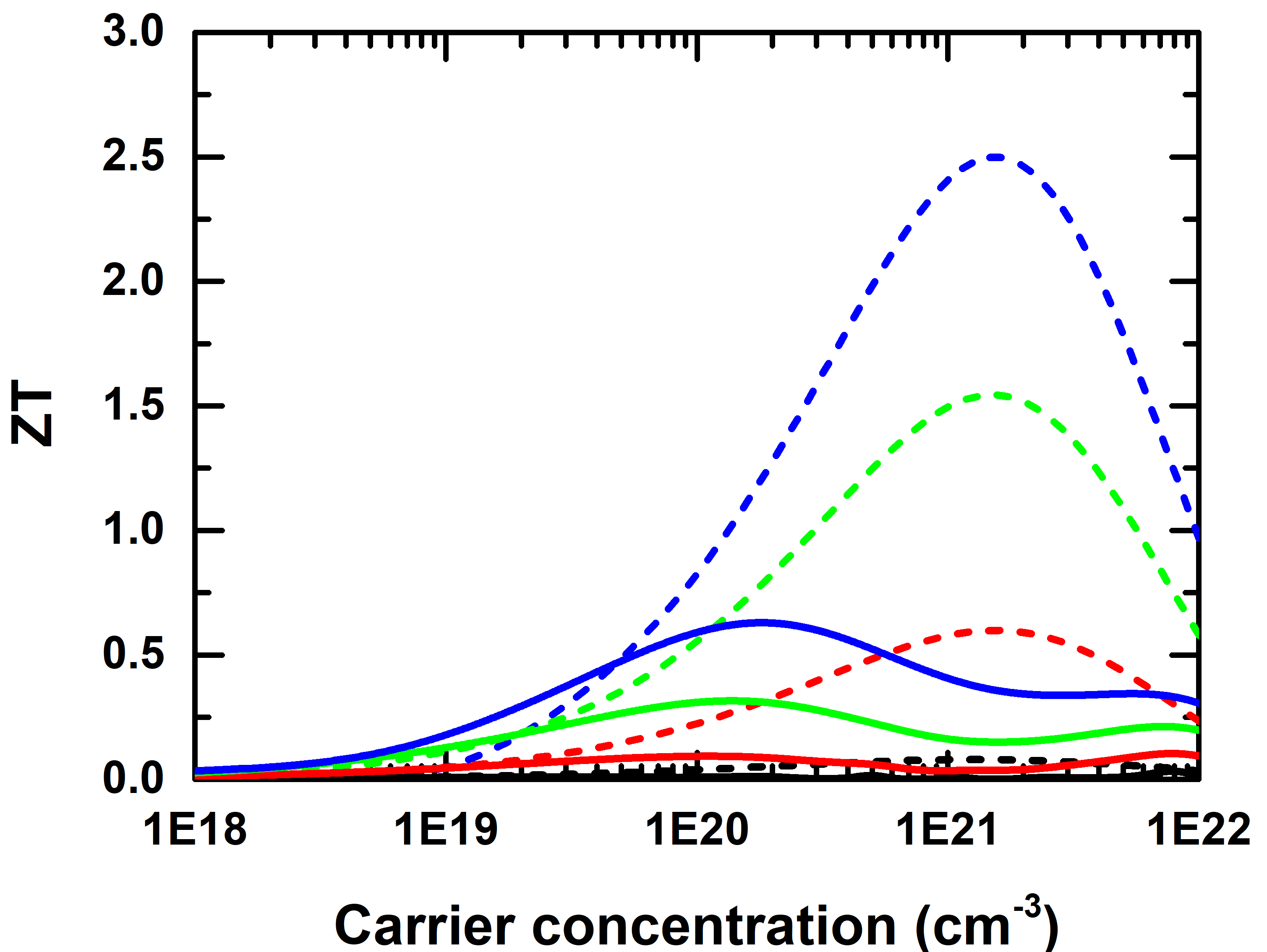} \includegraphics[width=.515\linewidth]{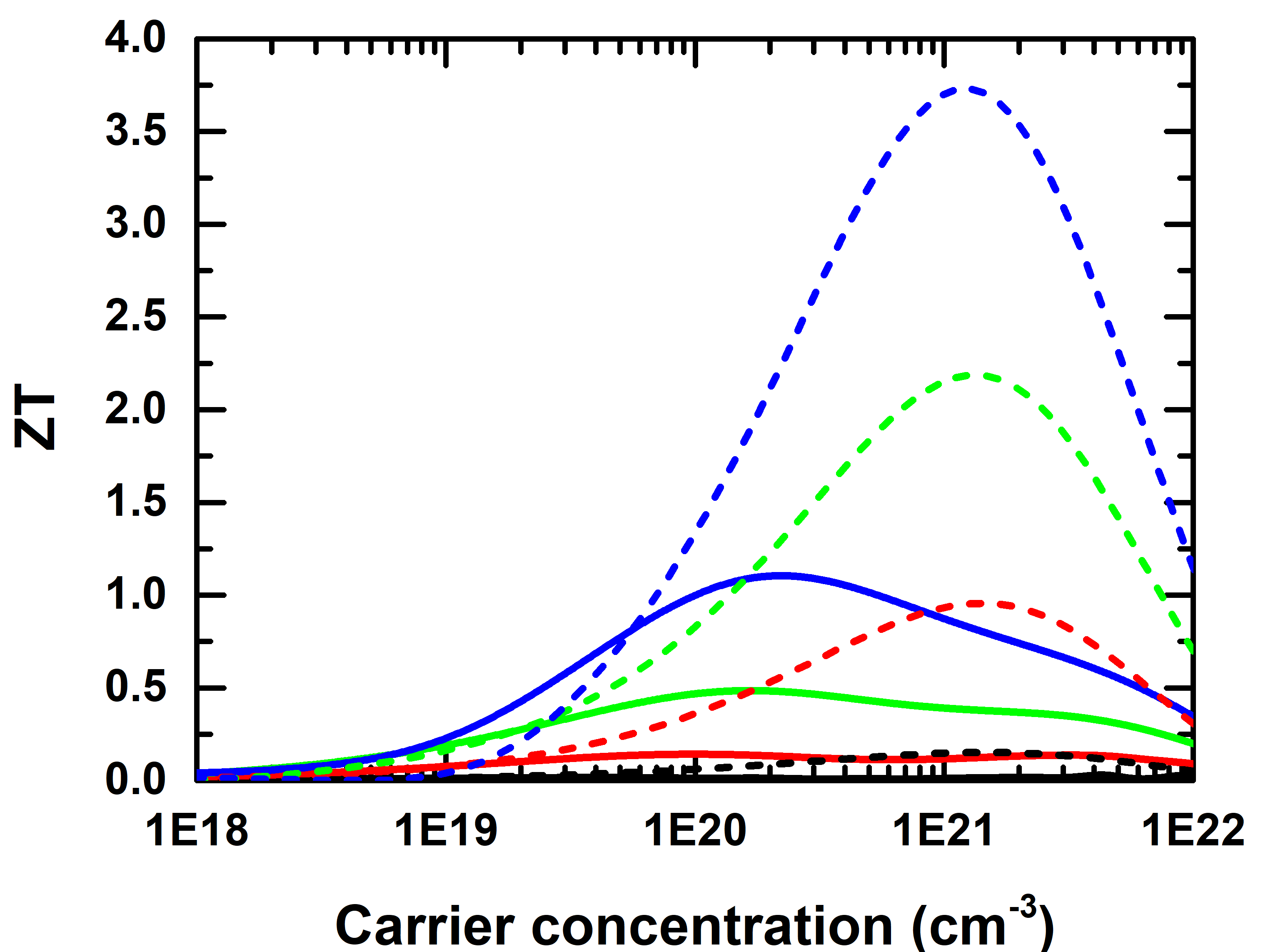} \caption{Variation of the thermoelectric figure of merit ($ZT$) as a function of carrier concentration for TaRhX (X = Si, Ge, Sn) at different temperatures (300, 600, 900, and 1200 K), calculated using CRTA ($\tau=10^{-14}$) and PBE exchange--correlation functional within the BoltzTrap2 framework. Solid lines represent n-type doping, while dashed lines correspond to p-type doping.} \label{fig: ZT_CRTA} \end{figure}

\begin{figure}[!htbp] \centering \includegraphics[width=.515\linewidth]{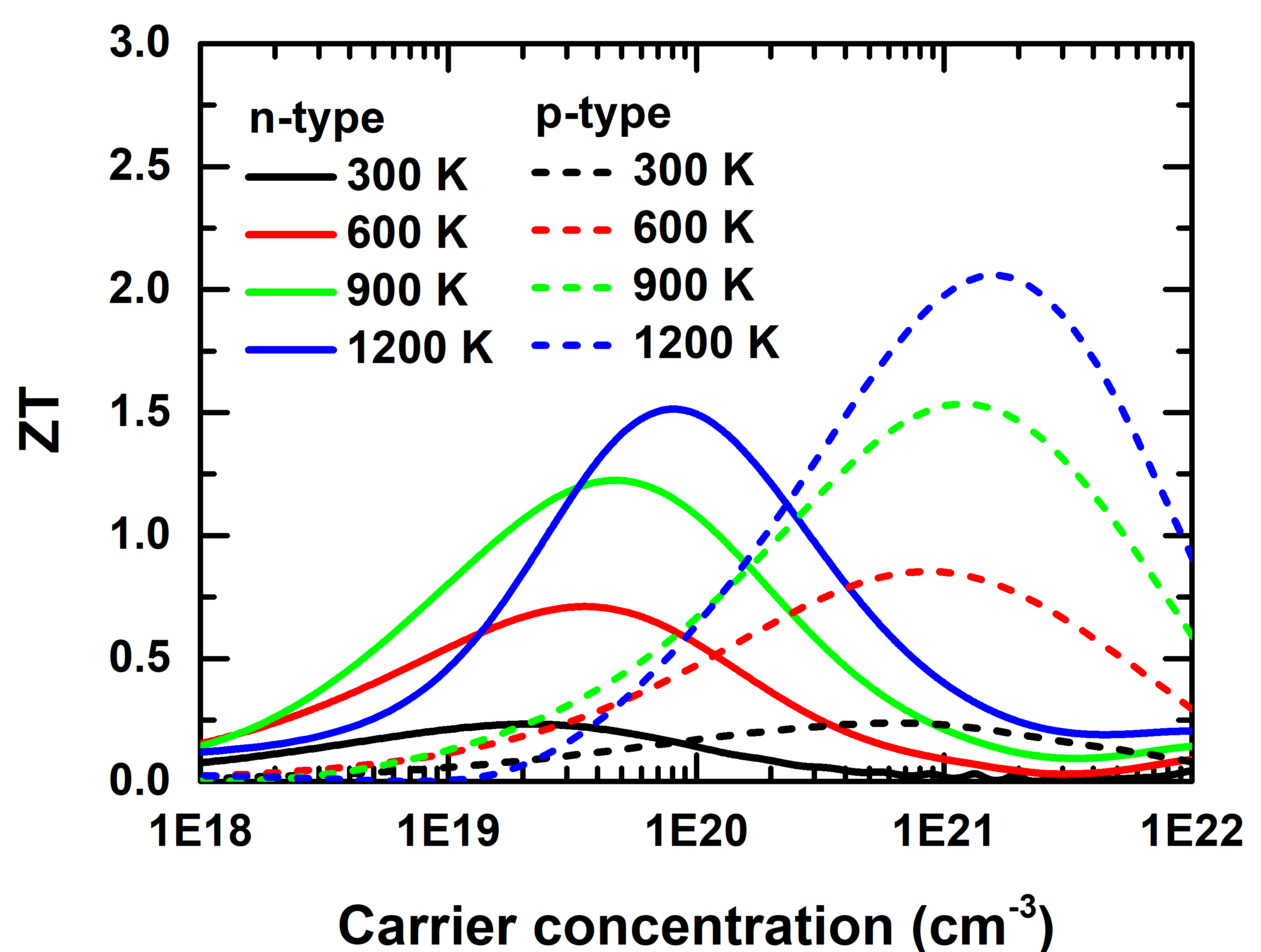} \includegraphics[width=.515\linewidth]{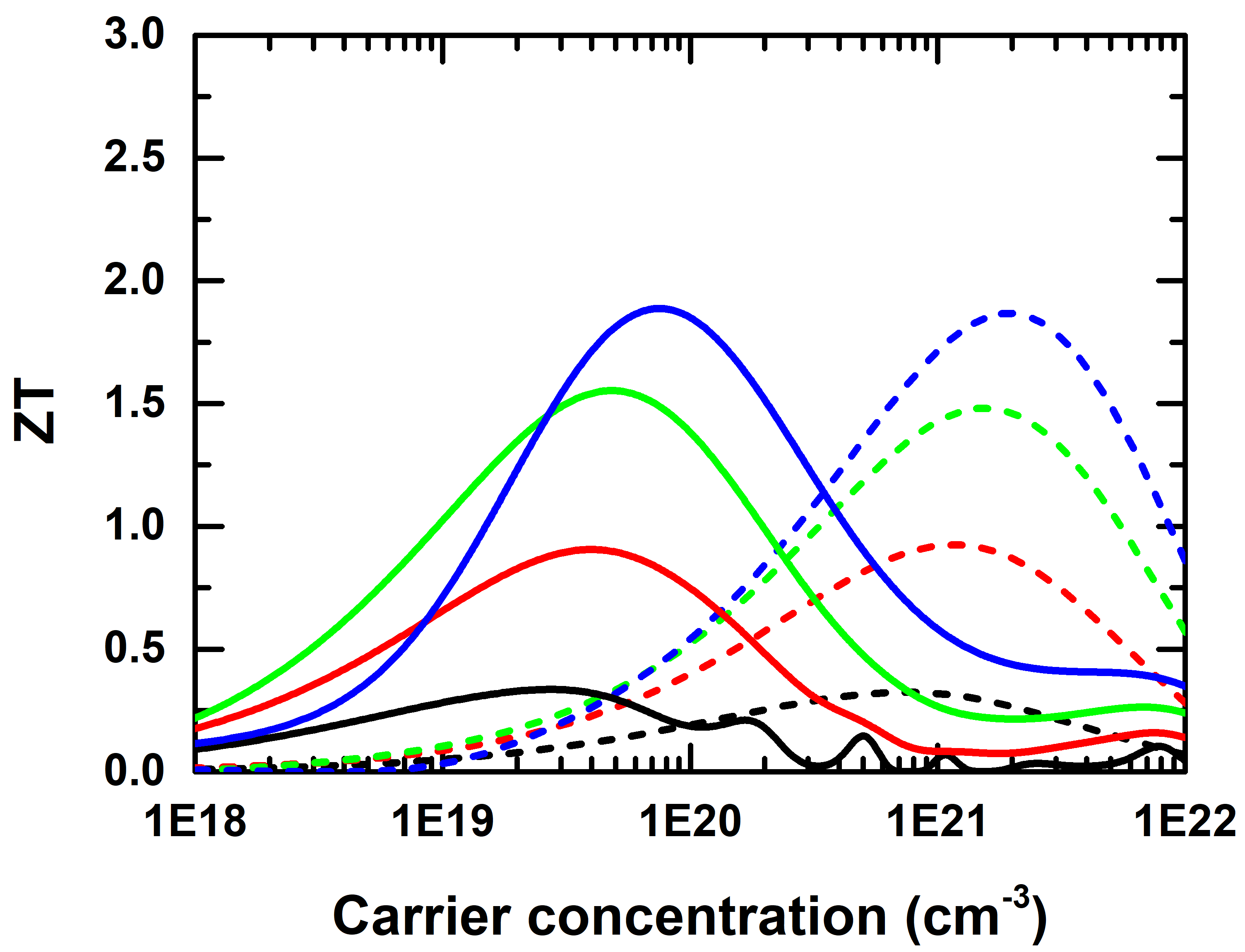} \includegraphics[width=.515\linewidth]{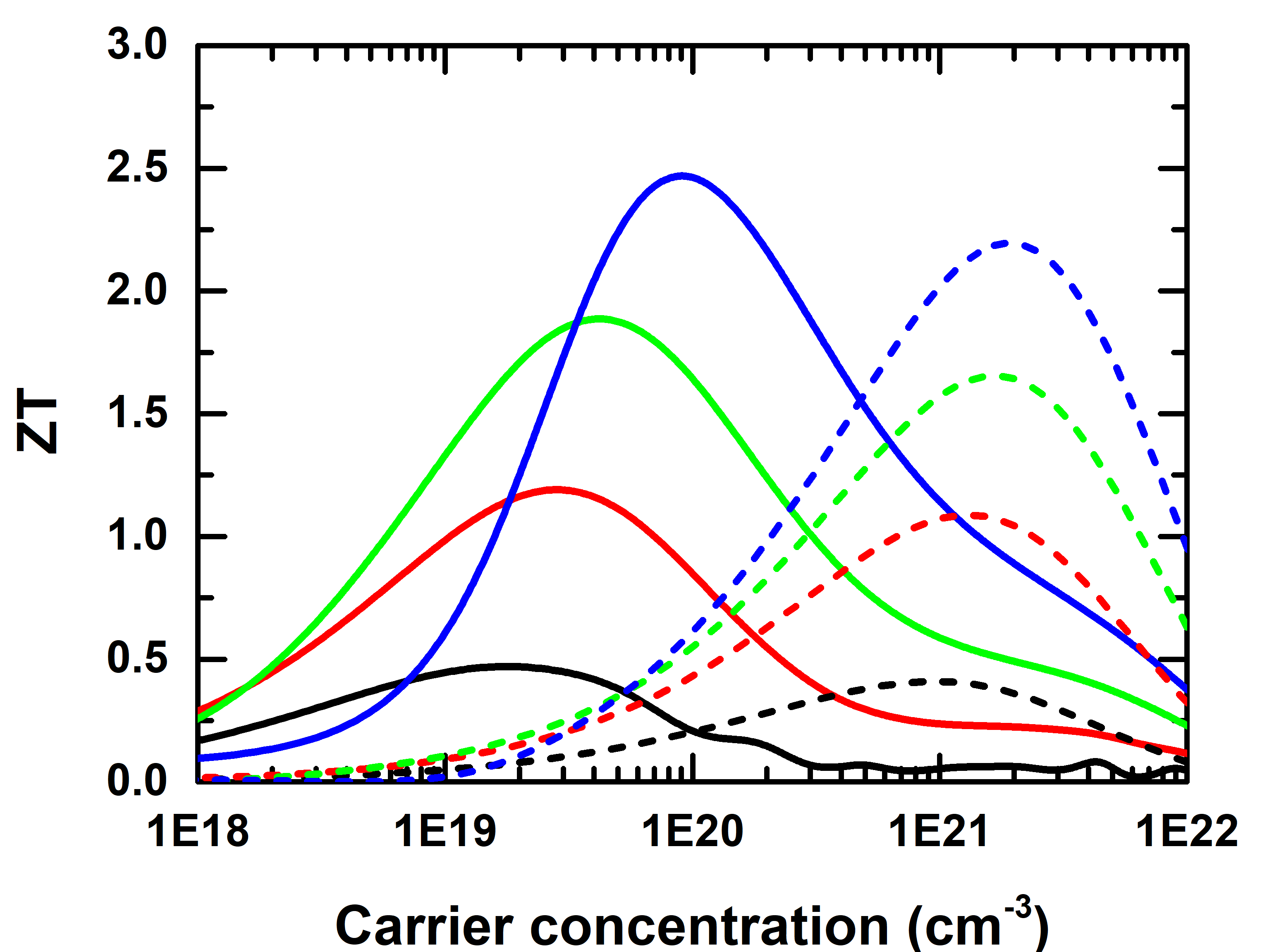} \caption{Variation of the thermoelectric figure of merit ($ZT$) as a function of carrier concentration for TaRhX (X = Si, Ge, Sn) at different temperatures (300, 600, 900, and 1200 K), calculated using DP theory and PBE exchange--correlation functional within the BoltzTrap2 framework. Solid lines represent n-type doping, while dashed lines correspond to p-type doping.} \label{fig: ZT_DP} \end{figure}

\newcommand{\sirow}[2]{\noindent\textbf{\ref{#1}}\quad #2\dotfill\ \Srefpage{#1}\par}
\newcommand{\sifig}[2]{\noindent\hspace*{1em}Fig.~\ref{#1}\quad #2\dotfill\ \Srefpage{#1}\par}
\newcommand{\sitab}[2]{\noindent\hspace*{1em}Table~\ref{#1}\quad #2\dotfill\ \Srefpage{#1}\par}
\begingroup\setlength{\parskip}{1pt}
\par\medskip\noindent\textbf{Computational methods}\par\smallskip
\sirow{sec:S1}{Mechanical properties}
\sirow{sec:S2}{Phonon dispersion}
\sirow{sec:S3}{Dielectric response and polar optical phonon frequency}
\sitab{tab:pop_dielectric}{Dielectric constants and effective phonon frequencies}
\sirow{sec:S4}{Ab initio molecular dynamics}
\textbf{Transport convergence and model inputs}\par
\sifig{fig:K_converge}{$k$-point convergence of transport coefficients}
\sitab{tab:S1}{Deformation potential model parameters}
\sirow{sec:S5}{Acoustic, polar optical and ionized impurity scattering}
\par\medskip\noindent\textbf{Crystal structure and stability}\par\smallskip
\sirow{sec:hulls}{Ternary convex hulls and chemical potentials}
\sifig{fig:hullSi}{Ta--Rh--Si phase stability}
\sifig{fig:hullGe}{Ta--Rh--Ge phase stability}
\sifig{fig:hullSn}{Ta--Rh--Sn phase stability}
\sitab{tab:phase_energy_coordinates}{Energies and coordinates of the three site orderings}
\sirow{sec:nac}{Elastic, vibrational and thermal stability}
\sifig{fig:S1}{Mechanical properties of TaRhSi}
\sifig{fig:S2}{Mechanical properties of TaRhGe}
\sifig{fig:S3}{Mechanical properties of TaRhSn}
\sifig{fig:S4}{Element-resolved phonon densities of states}
\sitab{tab:born}{Born effective charges}
\sitab{tab:loto}{Zone-center optical frequencies}
\sifig{fig:AIMD}{Molecular dynamics trajectories at 900~K}
\clearpage
\par\medskip\noindent\textbf{Electronic structure and bonding}\par\smallskip
\sirow{sec:bz}{Brillouin zone and valence-band multiplicities}
\sifig{fig:bz}{High-symmetry points and band path}
\sitab{tab:edges}{Valence-band edge energies}
\sifig{fig:PBAND}{Orbital-projected band structures}
\sifig{fig:S5}{Electronic densities of states}
\sirow{sec:cdd}{Charge redistribution and Bader analysis}
\sifig{fig:cdd}{Valence charge-density differences}
\sitab{tab:bader}{Net Bader charges}
\sirow{sec:debye}{Sound velocities and Debye temperature}
\sitab{tab:debye}{Densities, sound velocities and Debye temperatures}
\par\medskip\noindent\textbf{Carrier scattering and thermoelectric properties}\par\smallskip
\sirow{sec:rates}{Scattering near the optimum hole concentration}
\sifig{fig:rates}{Energy-resolved scattering rates at 300~K}
\sirow{sec:mbj}{Transport coefficients from mBJ calculations}
\sifig{fig:mBJ_S}{Seebeck coefficient}
\sifig{fig:mBJ_sigma}{Electrical conductivity}
\sifig{fig:mBJ_kappa}{Electronic thermal conductivity}
\sirow{sec:pfa}{Comparison near the predicted TaRhSn optimum}
\sitab{tab:pfa}{Power factor and thermal conductivities at 1200~K}
\sirow{sec:models}{Comparison of relaxation-time models}
\sifig{fig:S6}{Seebeck coefficient}
\sifig{fig:S7}{Electrical conductivity}
\sifig{fig:S8}{Electronic thermal conductivity}
\sifig{fig:tau}{Deformation potential relaxation times}
\sifig{fig: ZT_CRTA}{Figure of merit with constant relaxation time}
\sifig{fig: ZT_DP}{Figure of merit with deformation potential scattering}
\endgroup
\clearpage

\section{Mechanical Properties Calculation}
\label{sec:S1}

\leavevmode The elastic constants ($C_{ij}$) were evaluated using a stress--strain methodology \cite{born1996dynamical}. A series of finite deformations ($-1.5\%$, $-1.0\%$, $-0.5\%$, $0\%$, $+0.5\%$, $+1.0\%$, and $+1.5\%$) were systematically applied to the relaxed conventional cell. For each deformation, the corresponding stress tensors were calculated and subsequently fitted to Hooke's law to obtain the independent elastic constants ($C_{ij}$). The post processing of the fittings of Hookes law was done in vaspkit associated with the VASP software \cite{kresse1996efficient}. To ensure reliable stress evaluation, the same computational parameters employed for the electronic structure calculations were retained, including a plane-wave cutoff energy of 600~eV, a $24\times24\times24$ Monkhorst--Pack $k$-point mesh. The three-dimensional visualizations of Young's modulus, linear compressibility, and shear modulus are generated using the \texttt{ELATE}  \cite{gaillac2016elate}.

\section{Phonon Dispersion Calculations}
\label{sec:S2}

\leavevmode Harmonic phonon dispersions and densities of states were calculated with Phonopy by Fourier interpolation of real-space force constants.~\cite{togo2015first} The finite-displacement calculations used a $2\times2\times2$ supercell, a $6\times6\times6$ electronic $k$ mesh, a plane-wave cutoff of 600~eV, and an electronic convergence threshold of $10^{-8}$~eV.

\section{Dielectric calculation and POP frequency}
\label{sec:S3}
To evaluate the contribution of polar optical phonon (POP) scattering in $\mathrm{TaRhX}$ ($X=\mathrm{Si}$, Ge, Sn), the relevant dielectric and dynamical response properties were determined from density functional perturbation theory (DFPT) calculations. Specifically, the high-frequency electronic dielectric tensor ($\varepsilon_{\infty}$), static dielectric tensor ($\varepsilon_{0}$), and Born effective charge tensors ($Z^{*}$) were obtained using the linear-response formalism implemented in the Vienna Ab initio Simulation Package (VASP) \cite{kresse1996efficient}, following the approach of Gonze and co-workers \cite{gonze1997dynamical}. These calculations were performed with the \texttt{LEPSILON = .TRUE.} and \texttt{IBRION = 8} settings. The DFPT calculations were carried out on fully optimized crystal structures, where both the total energy and residual atomic forces satisfied the convergence requirements described in the structural relaxation section.

To ensure reliable dielectric and Born charge responses, the same plane-wave cutoff energy used for the ground-state calculations was adopted, together with the \texttt{PREC = Accurate} and \texttt{ADDGRID = .TRUE.} settings. A stringent electronic self-consistent convergence criterion of $10^{-8}$ eV was employed. Since $\mathrm{TaRhX}$ compounds exhibit polar characteristics, the coupling between macroscopic electric fields and lattice vibrations leads to longitudinal optical--transverse optical (LO--TO) mode splitting at the Brillouin zone center ($\Gamma$). This non-analytic contribution was included through the non-analytical correction (NAC) scheme \cite{srinivasan2025understanding}, where the calculated Born effective charges and high-frequency dielectric tensors were incorporated into the dynamical matrix.

The effective polar optical phonon frequency, $\omega_{\mathrm{POP}}$, required for describing the Fr\"ohlich carrier--phonon interaction \cite{frohlich1954electrons}, was subsequently obtained using the phonon-frequency analysis utility provided by \textsc{AMSET} \cite{ganose2021efficient}. This approach derives a representative polar phonon frequency from the NAC-corrected phonon dispersion by weighting the phonon modes according to their coupling strength, which is determined from the dielectric response and Born effective charges. The resulting $\omega_{\mathrm{POP}}$ values were then employed as material-specific parameters in the AMSET carrier transport calculations.

\begin{table}[h]
\centering
\caption{Dielectric properties and polar optical phonon (POP) parameters for TaRhX (X = Si, Ge, Sn).}
\begin{tabular}{lccc}
\hline
Compound & $\varepsilon_0$ (static) & $\varepsilon_{\infty}$ (high-frequency) & $\omega_{\mathrm{POP}}$ (THz) \\
\hline
TaRhSi  & 27.83 & 19.22 & 7.67 \\
TaRhGe  & 31.80 & 20.32 & 6.88 \\
TaRhSn  & 30.11 & 20.71 & 6.26 \\
\hline
\end{tabular}
\label{tab:pop_dielectric}
\end{table}

\section{Ab Initio Molecular Dynamics (AIMD) Simulation}
\label{sec:S4}

\begin{figure}[!htbp]
    \centering
    \includegraphics[width=0.64\linewidth,height=.70\textheight,keepaspectratio]{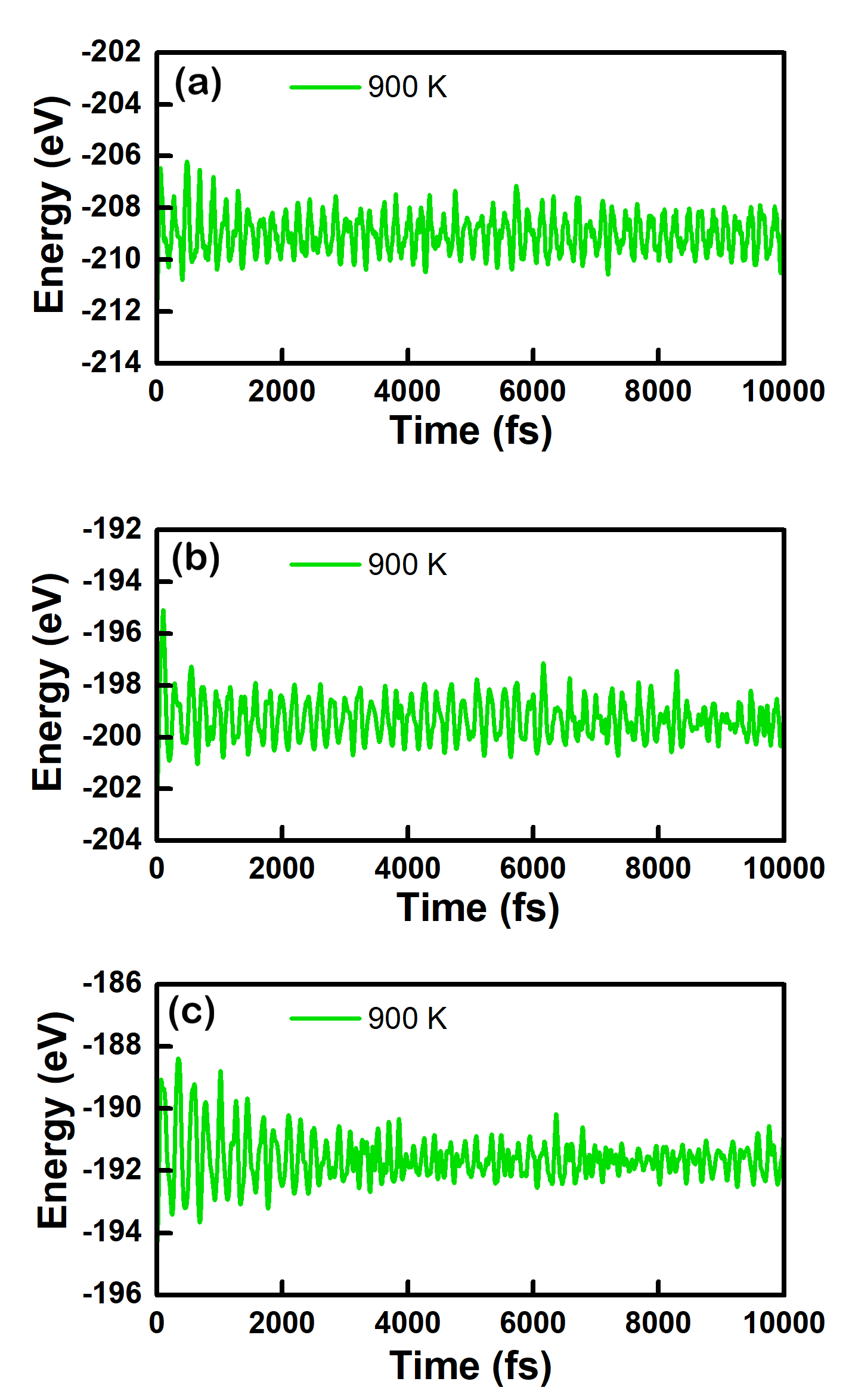}
      \caption{Time evolution of the total energy obtained from ab initio molecular dynamics (AIMD) simulations for (a) TaRhSi, (b) TaRhGe, and (c) TaRhSn at 900 K. The traces show energy evolution over the 10~ps simulation.}
    \label{fig:AIMD}
\end{figure}

\leavevmode AIMD used a $2\times2\times2$ primitive-cell supercell (24 atoms) and $\Gamma$-point sampling. NVT trajectories used a Nos\'e--Hoover thermostat at 300, 900, and 1200~K, with a 1~fs time step for 10\,000 steps (10~ps). The reported comparison uses the energy trajectories and final snapshots shown in the main figure. Figure~\ref{fig:AIMD} plots the 900~K trajectories.

\clearpage

\par\medskip\noindent\textbf{Transport convergence and model inputs}\par\smallskip

\begin{table}[!htbp] \centering \caption{Parameters used in the scalar deformation potential (DP) model. Here $C_{ii}$ is the directional longitudinal stiffness used as the scalar model input. The fitted DOS masses are fixed model parameters.} \label{tab:S1} \begin{tabular}{lccccc} Compound & $C_{ii}$ (eV/\AA$^3$) & \multicolumn{2}{c}{n-type} & \multicolumn{2}{c}{p-type} \\ \cline{3-4} \cline{5-6} & & $E_1$ (eV) & $m_d^*/m_0$ & $E_1$ (eV) & $m_d^*/m_0$ \\ \hline TaRhSi & 1.74 & 11.90 & 0.27 & 11.60 & 0.89 \\ TaRhGe & 1.62 & 10.85 & 0.30 & 10.73 & 1.33 \\ TaRhSn & 1.60 & 11.54 & 0.33 & 10.43 & 1.80 \\ \end{tabular} \end{table}

\clearpage

\section{Treatment of ADP, POP, and IMP Scattering}
\label{sec:S5}

\leavevmode The charge-carrier transport properties were computed using the \textsc{AMSET} approach, which incorporates the major carrier scattering channels, including acoustic deformation potential (ADP), polar optical phonon (POP), and ionized impurity (IMP) scattering. The scattering rates were calculated using the Born approximation, with the transition matrix elements determined from the overlap of PAW-based electronic wavefunctions. Assuming independent scattering mechanisms, the overall relaxation time was obtained by summing the individual scattering rates according to Matthiessen's rule,

\begin{equation}
\frac{1}{\tau_{\mathrm{tot}}}
=
\frac{1}{\tau_{\mathrm{ADP}}}
+
\frac{1}{\tau_{\mathrm{POP}}}
+
\frac{1}{\tau_{\mathrm{IMP}}},
\label{eq:matthiessen}
\end{equation}

where $\tau_{\mathrm{ADP}}$, $\tau_{\mathrm{POP}}$, and $\tau_{\mathrm{IMP}}$ denote the relaxation times associated with ADP, POP, and IMP scattering, respectively.

Acoustic deformation potential (ADP) scattering is treated within the deformation-potential framework, where the interaction between charge carriers and low-energy acoustic phonon modes is considered. Within the \textsc{AMSET} methodology, the ADP scattering matrix elements are obtained from the first-principles deformation-potential tensor, elastic properties of the crystal, mass density, and electronic wavefunction overlap terms. The corresponding transition matrix element can be written as\cite{ganose2021efficient,rode1975low, shockley1950electrons}

\begin{equation}
g_{nm}^{\mathrm{ADP}}(\mathbf{k},\mathbf{q})
=
\sqrt{k_{\mathrm{B}}T}
\sum_{\mathbf{G}\neq-\mathbf{q}}
\left(
\frac{\tilde{\mathbf{D}}:\hat{\mathbf{S}}_{l}}{\sqrt{\rho c_l}}
+
\frac{\tilde{\mathbf{D}}:\hat{\mathbf{S}}_{t1}}{\sqrt{\rho c_{t1}}}
+
\frac{\tilde{\mathbf{D}}:\hat{\mathbf{S}}_{t2}}{\sqrt{\rho c_{t2}}}
\right)
\left\langle
m,\mathbf{k+q}
\left|
e^{i(\mathbf{q}+\mathbf{G})\cdot\mathbf{r}}
\right|
n,\mathbf{k}
\right\rangle ,
\label{eq:adp}
\end{equation}

where $\tilde{\mathbf{D}}$ is the generalized deformation-potential tensor, $\rho$ is the crystal density, and $c_l$ and $c_t$ represent the longitudinal and transverse elastic constants, respectively.

Polar optical phonon scattering is treated as an inelastic process describing the long-range Fr\"ohlich interaction between charge carriers and longitudinal optical (LO) phonons. The corresponding matrix element is\cite{ganose2021efficient, frohlich1954electrons, conwell1967high}

\begin{equation}
g_{nm}^{\mathrm{POP}}(\mathbf{k},\mathbf{q})
=
\left(
\frac{\hbar\omega_{\mathrm{LO}}}{2}
\right)^{1/2}
\sum_{\mathbf{G}\neq-\mathbf{q}}
\left(
\frac{1}
{\hat{\mathbf{n}}\cdot
\boldsymbol{\varepsilon}_{\infty}
\cdot
\hat{\mathbf{n}}}
-
\frac{1}
{\hat{\mathbf{n}}\cdot
\boldsymbol{\varepsilon}_{s}
\cdot
\hat{\mathbf{n}}}
\right)^{1/2}
\frac{
\left\langle
m,\mathbf{k+q}
\left|
e^{i(\mathbf{q}+\mathbf{G})\cdot\mathbf{r}}
\right|
n,\mathbf{k}
\right\rangle
}
{|\mathbf{q}+\mathbf{G}|},
\label{eq:pop}
\end{equation}

where $\omega_{\mathrm{LO}}$ is the effective LO phonon frequency, and $\boldsymbol{\varepsilon}_{s}$ and $\boldsymbol{\varepsilon}_{\infty}$ are the static and high-frequency dielectric tensors, respectively. Owing to the intrinsic polarity of TaRh$X$ ($X=\mathrm{Si}$, Ge, Sn), POP scattering constitutes a major mobility-limiting mechanism, particularly at elevated temperatures.

Ionized impurity scattering is treated as an elastic process arising from the screened Coulomb interaction between charge carriers and ionized dopants. The scattering matrix element is given by\cite{rode1975low,ganose2021efficient, dingle1955xciv}

\begin{equation}
g_{nm}^{\mathrm{IMP}}(\mathbf{k},\mathbf{q})
=
\sum_{\mathbf{G}\neq-\mathbf{q}}
\frac{
\sqrt{n_{\mathrm{imp}}}\,Ze
}
{
\hat{\mathbf{n}}
\cdot
\boldsymbol{\varepsilon}_{s}
\cdot
\hat{\mathbf{n}}
}
\frac{
\left\langle
m,\mathbf{k+q}
\left|
e^{i(\mathbf{q}+\mathbf{G})\cdot\mathbf{r}}
\right|
n,\mathbf{k}
\right\rangle
}
{
|\mathbf{q}+\mathbf{G}|^{2}
+\beta^{2}
},
\label{eq:imp}
\end{equation}

where $n_{\mathrm{imp}}$ is the ionized impurity concentration, $Z$ is the impurity charge state, and $\beta$ is the inverse screening length describing dielectric screening.

\clearpage

\section{Ternary convex hulls and chemical potentials}\label{sec:hulls}
\begin{figure}[!htbp]
\centering
\includegraphics[width=\linewidth]{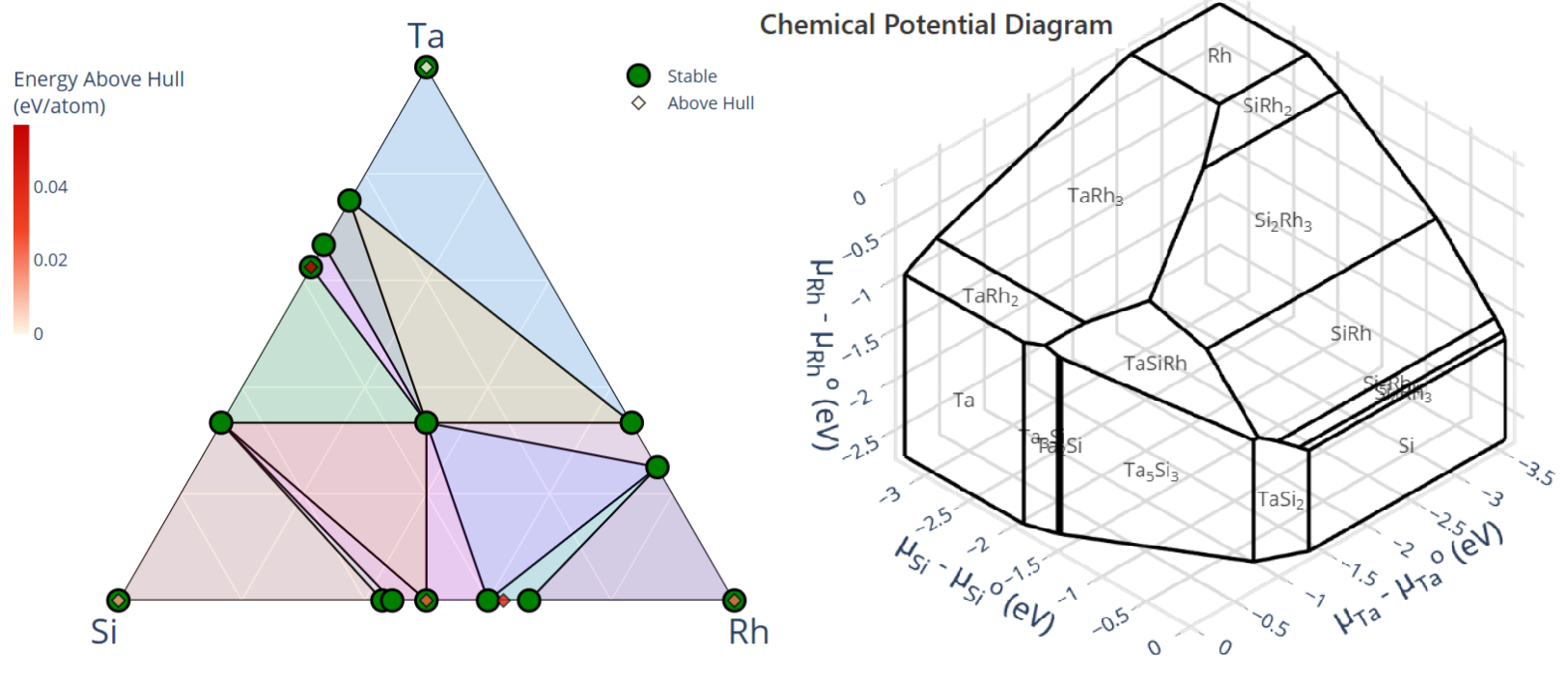}
\caption{Ta--Rh--Si convex hull (left) and chemical-potential diagram (right). The central green marker denotes equiatomic TaRhSi. The labeled region on the right gives the chemical potentials for which TaRhSi is stable against the included competing phases \cite{10.1063/1.4812323}.}
\label{fig:hullSi}
\end{figure}

\begin{figure}[!htbp]
\centering
\includegraphics[width=\linewidth]{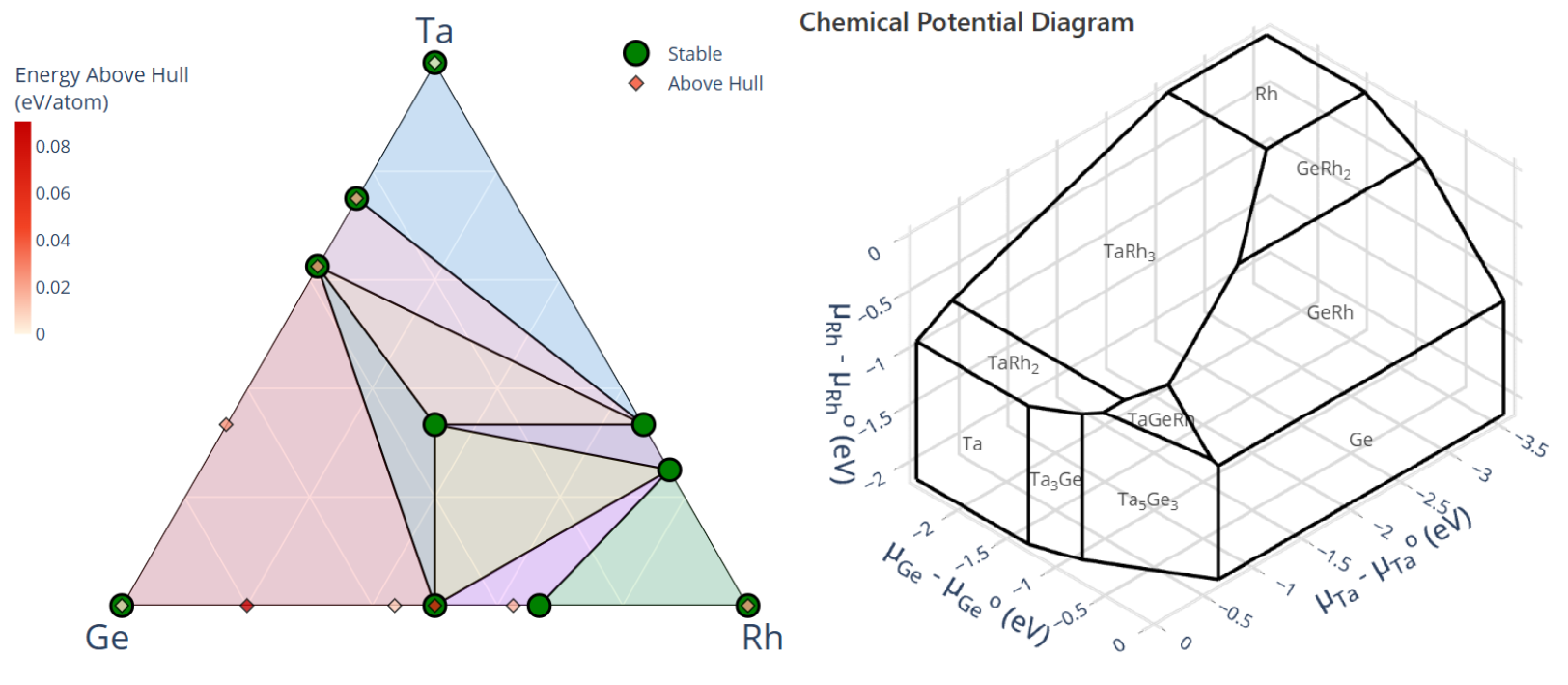}
\caption{Ta--Rh--Ge convex hull (left) and chemical-potential diagram (right). The central green marker denotes equiatomic TaRhGe. The labeled region on the right gives the chemical potentials for which TaRhGe is stable against the included competing phases \cite{10.1063/1.4812323}.}
\label{fig:hullGe}
\end{figure}

\begin{figure}[!htbp]
\centering
\includegraphics[width=\linewidth]{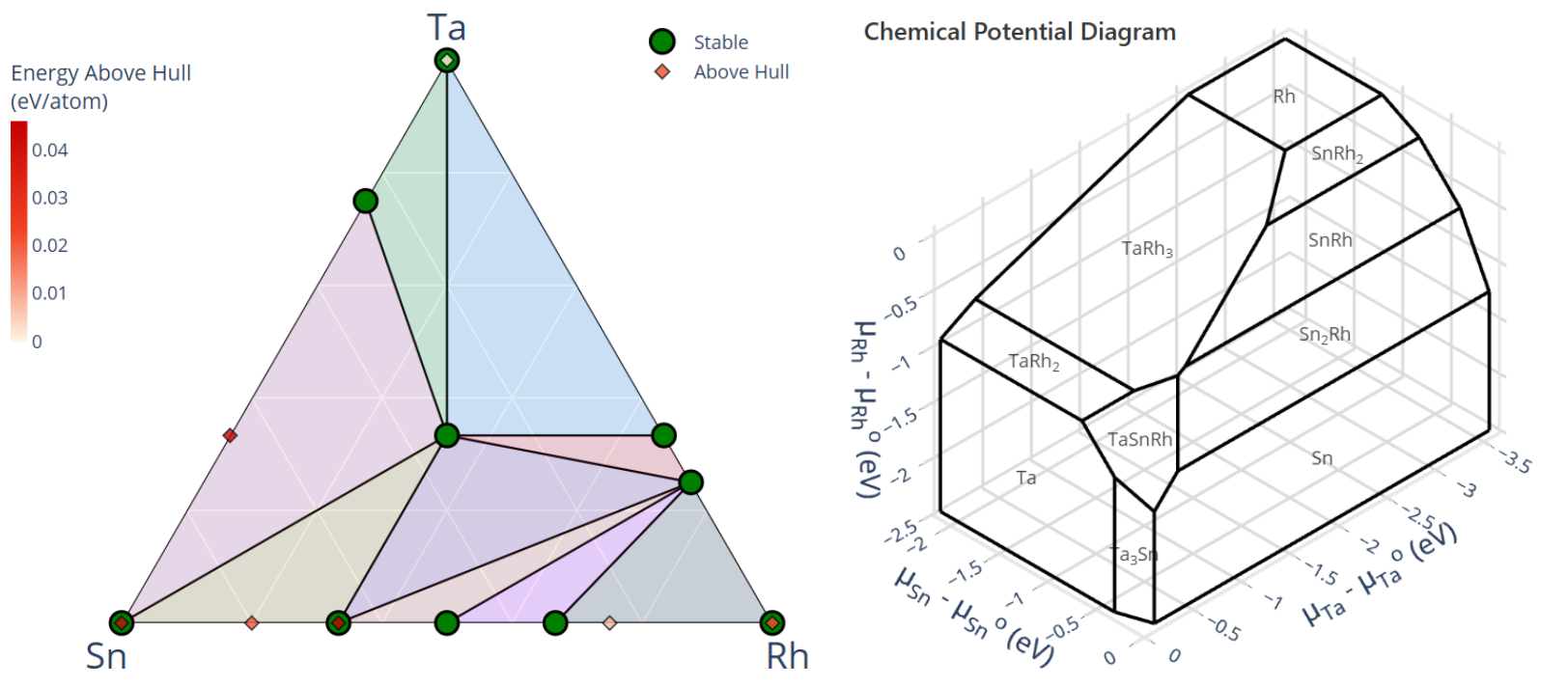}
\caption{Ta--Rh--Sn convex hull (left) and chemical-potential diagram (right). The central green marker denotes equiatomic TaRhSn. The labeled region on the right gives the chemical potentials for which TaRhSn is stable against the included competing phases \cite{10.1063/1.4812323}.}
\label{fig:hullSn}
\end{figure}

\leavevmode Figures~\ref{fig:hullSi}--\ref{fig:hullSn} compare the equiatomic compounds with competing phases in each ternary system. At composition $\mathbf{x}$, the energy above the convex hull is
\[
 E_{\mathrm{hull}}(\mathbf{x})=E_{\mathrm f}(\mathbf{x})-E_{\mathrm f}^{\mathrm{hull}}(\mathbf{x}),
\]
\leavevmode where $E_{\mathrm f}^{\mathrm{hull}}$ is the lowest formation energy per atom attainable by a mixture of the included phases at the same overall composition. All three equiatomic entries lie on their respective hulls ($E_{\mathrm{hull}}=0$~eV/atom) and have finite chemical-potential stability regions.

\leavevmode For $X=\mathrm{Si}$, Ge, or Sn, a balanced decomposition channel is $\mathrm{TaRh}X\rightarrow\mathrm{Ta}+\mathrm{Rh}X$. The diagrams do not give individual reaction energies or distinguish polymorphs at fixed composition. Table~\ref{tab:phase_energy_coordinates} compares the three calculated site orderings separately. The $\beta$ ordering has the lowest energy of the three for each compound.

\begin{table}[htbp]
\centering
\caption{Calculated energy per atom and fractional atomic coordinates of the
$\alpha$, $\beta$, and $\gamma$ phases.}
\label{tab:phase_energy_coordinates}
\small\setlength{\tabcolsep}{3pt}\resizebox{\linewidth}{!}{\begin{tabular}{llcccc}
\hline
Compound & Phase & Ta $(x,y,z)$ & Rh $(x,y,z)$ & $X$ $(x,y,z)$
& Energy (eV/atom) \\
\hline
TaRhSi & $\alpha$ & $(0,0,0)$ & $(0.5,0.5,0.5)$ & $(0.25,0.25,0.25)$ & $-8.34$ \\
       & $\beta$  & $(0.5,0.5,0.5)$ & $(0.25,0.25,0.25)$ & $(0,0,0)$ & $-8.83$ \\
       & $\gamma$ & $(0.25,0.25,0.25)$ & $(0,0,0)$ & $(0.5,0.5,0.5)$ & $-8.19$ \\
\hline
TaRhGe & $\alpha$ & $(0,0,0)$ & $(0.5,0.5,0.5)$ & $(0.25,0.25,0.25)$ & $-7.82$ \\
       & $\beta$  & $(0.5,0.5,0.5)$ & $(0.25,0.25,0.25)$ & $(0,0,0)$ & $-8.42$ \\
       & $\gamma$ & $(0.25,0.25,0.25)$ & $(0,0,0)$ & $(0.5,0.5,0.5)$ & $-7.84$ \\
\hline
TaRhSn & $\alpha$ & $(0,0,0)$ & $(0.5,0.5,0.5)$ & $(0.25,0.25,0.25)$ & $-7.15$ \\
       & $\beta$  & $(0.5,0.5,0.5)$ & $(0.25,0.25,0.25)$ & $(0,0,0)$ & $-8.10$ \\
       & $\gamma$ & $(0.25,0.25,0.25)$ & $(0,0,0)$ & $(0.5,0.5,0.5)$ & $-7.42$ \\
\hline
\end{tabular}}
\end{table}

\clearpage

\section{Elastic, vibrational and thermal stability}\label{sec:nac}

\begin{figure}[!htbp]
\centering
\includegraphics[width=0.77\linewidth]{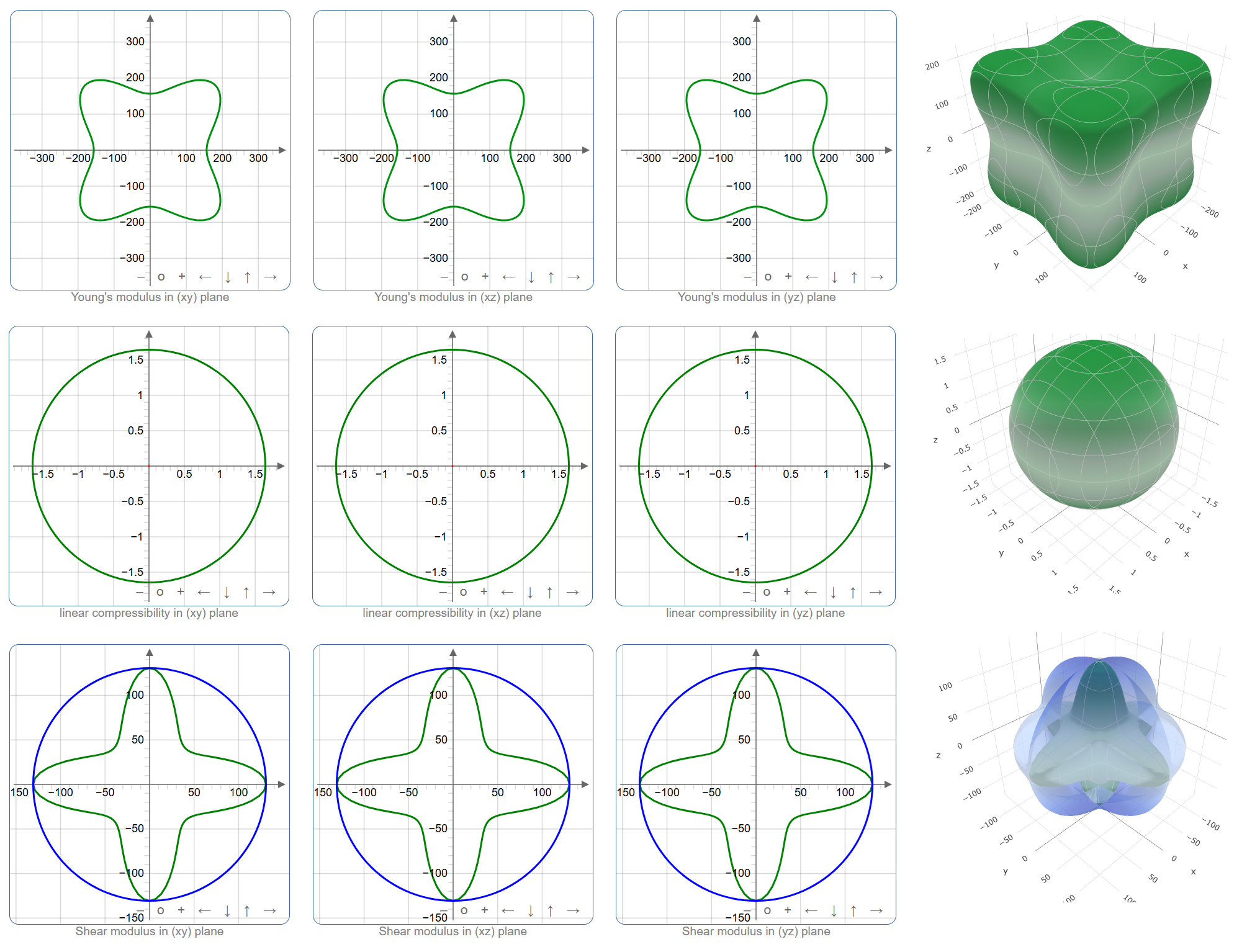}
\includegraphics[width=0.77\linewidth]{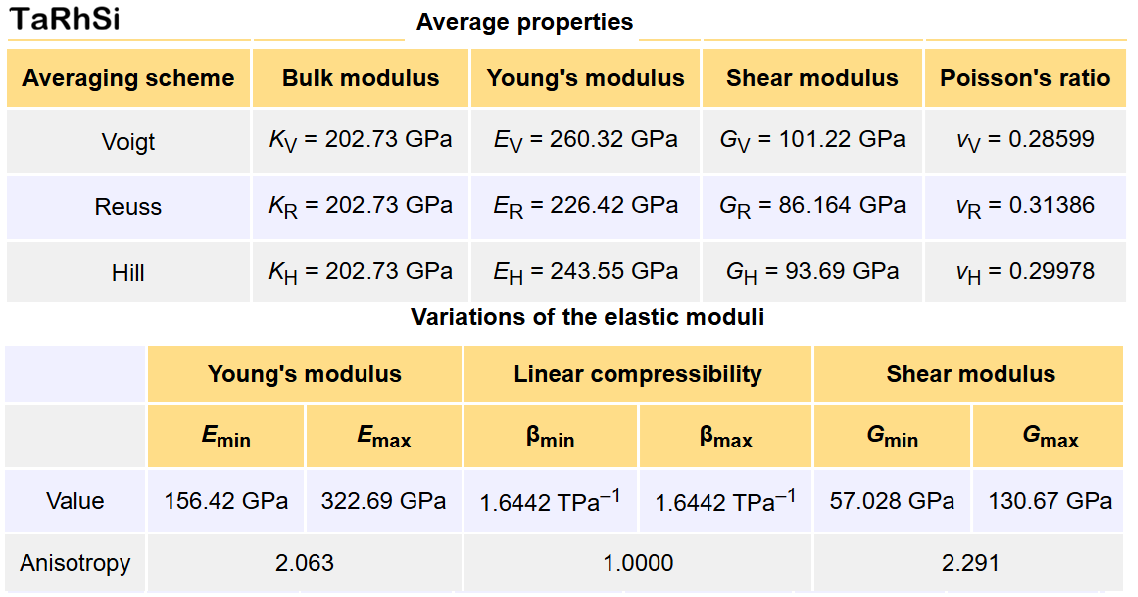}
\caption{Visualization of anisotropic elastic properties of the TaRhSi crystal, showing directional dependence of Young's modulus, shear modulus, and linear compressibility in 2D and 3D, along with Voigt, Reuss, and Hill averaged mechanical parameters and their anisotropy ranges.}
\label{fig:S1}
\end{figure}

\begin{figure}[!htbp]
\centering
\includegraphics[width=0.77\linewidth]{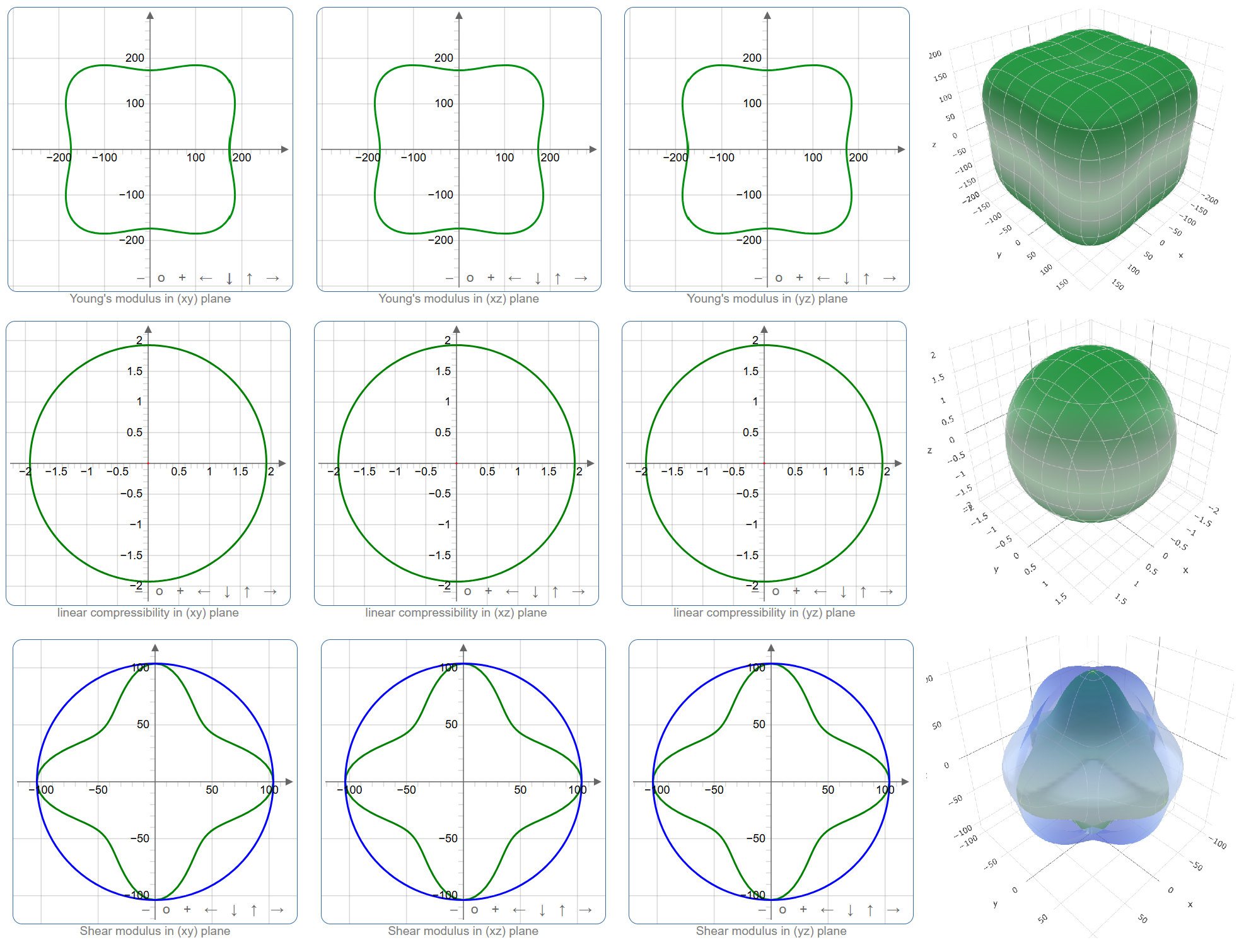}
\includegraphics[width=0.77\linewidth]{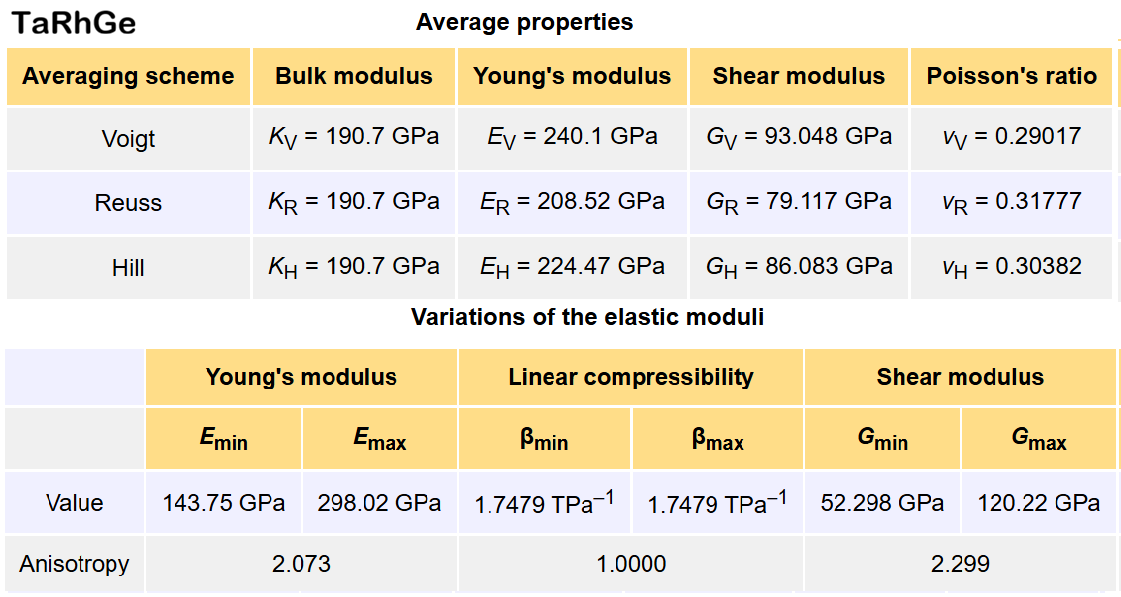}
\caption{Visualization of anisotropic elastic properties of the TaRhGe crystal, showing directional dependence of Young's modulus, shear modulus, and linear compressibility in 2D and 3D, along with Voigt, Reuss, and Hill averaged mechanical parameters and their anisotropy ranges.}
\label{fig:S2}
\end{figure}

\begin{figure}[!htbp]
\centering
\includegraphics[width=0.77\linewidth]{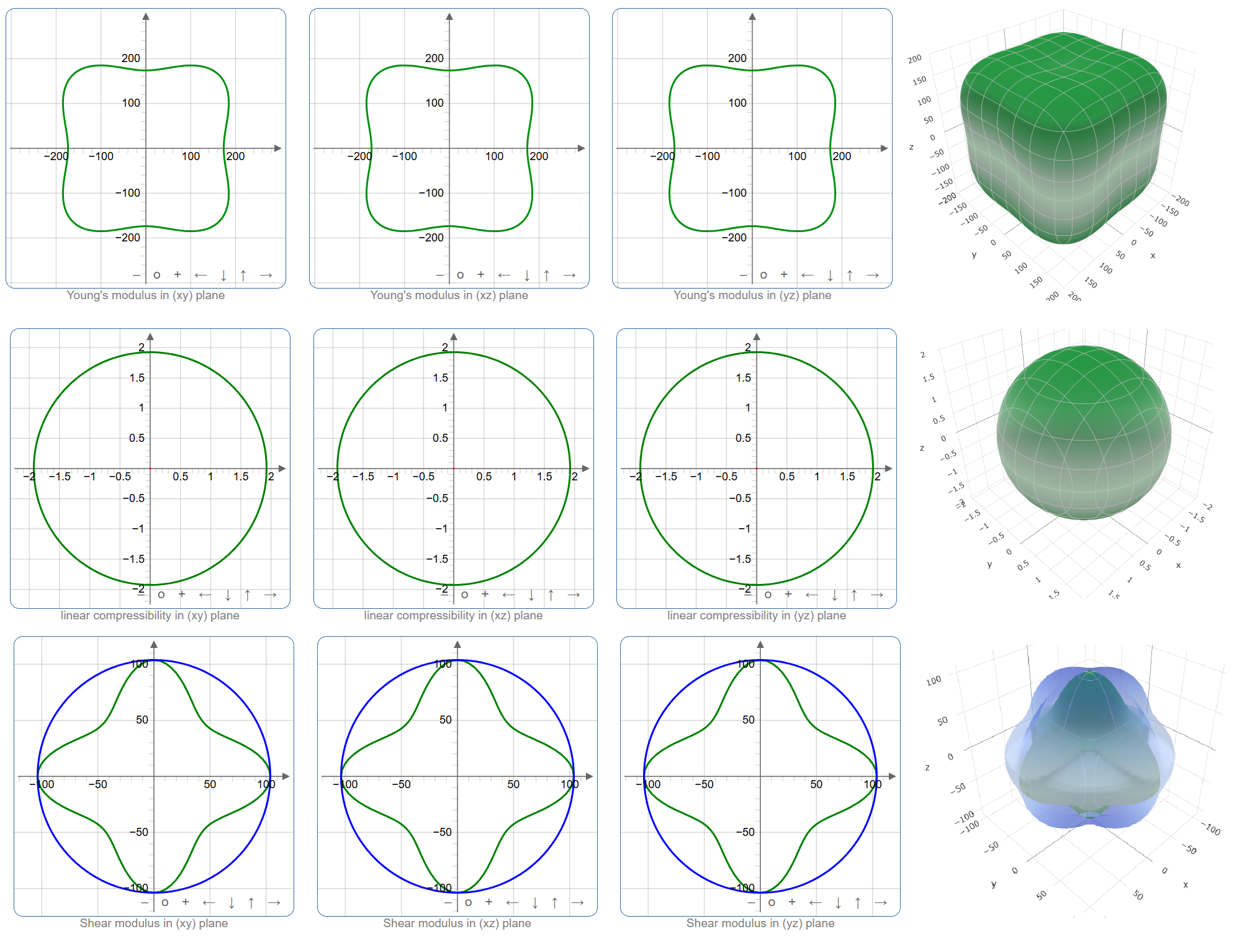}
\includegraphics[width=0.77\linewidth]{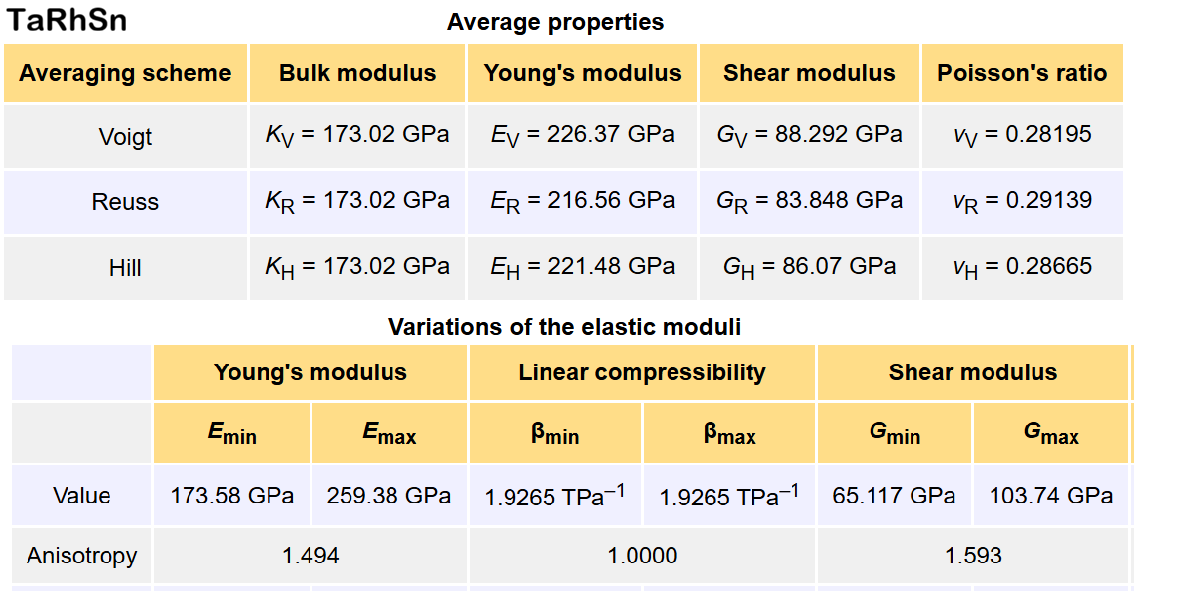}
\caption{Visualization of anisotropic elastic properties of the TaRhSn crystal, showing directional dependence of Young's modulus, shear modulus, and linear compressibility in 2D and 3D, along with Voigt, Reuss, and Hill averaged mechanical parameters and their anisotropy ranges.}
\label{fig:S3}
\end{figure}

\begin{figure}[!htbp]
\centering
\includegraphics[width=0.5\linewidth]{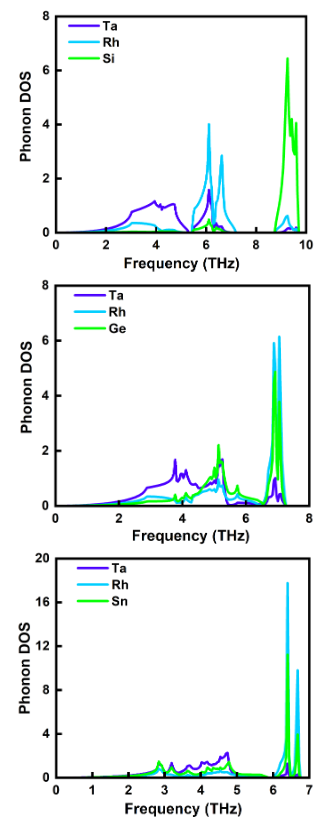}
\caption{Element-resolved phonon density of states (DOS) for Ta-based compounds. The contributions of Ta, Rh, and X (X = Si, Ge, Sn) atoms are shown as a function of frequency, highlighting the distribution of vibrational modes and the role of atomic masses.}
\label{fig:S4}
\end{figure}

Figures~\ref{fig:S1}--\ref{fig:S3} show the mechanical properties of the three compounds. Figure~\ref{fig:S4} resolves the phonon density of states by element.

\clearpage

\clearpage

\clearpage

\clearpage

\par\medskip\noindent\textbf{Non-analytical correction and zone-center optical modes}\par\smallskip

\leavevmode In the limit $\mathbf q\rightarrow0$, the macroscopic field due to polar longitudinal displacements adds the following term to the mass-weighted dynamical matrix (Gaussian electrostatic units).~\cite{gonze1997dynamical}
\begin{equation}
 D_{\kappa\kappa'}^{\mathrm{NA},\alpha\beta}(\mathbf q)=
 \frac{4\pi e^2}{V_{\rm p}\sqrt{M_\kappa M_{\kappa'}}}
 \frac{(\mathbf q\cdot Z_\kappa^*)_\alpha
       (\mathbf q\cdot Z_{\kappa'}^*)_\beta}
      {\mathbf q\cdot\boldsymbol\varepsilon^\infty\cdot\mathbf q}.
\end{equation}
\leavevmode Here $V_{\rm p}$ is the primitive-cell volume, $M_\kappa$ are the ionic masses, $Z_\kappa^*$ are Born effective charge tensors expressed in units of $e$, and $\boldsymbol\varepsilon^\infty$ is the high-frequency relative dielectric tensor. The direction-dependent extra restoring force shifts polar longitudinal frequencies above their transverse counterparts. Tables~\ref{tab:born} and \ref{tab:loto} report the tensors and the optical frequency pairs. The effective frequency used in the carrier POP model is given separately in Table~\ref{tab:pop_dielectric}.

\begin{table}[!htbp]\centering
\caption{Born effective charge tensors $Z^*_\kappa=z_\kappa\mathbf I$, with $z_\kappa$ in units of $e$. Cubic symmetry makes each tensor diagonal with three equal elements.}
\label{tab:born}
\begin{tabular}{lrrr}\hline
Compound & Ta & Rh & $X$ \\\hline
TaRhSi & $+4.28050$ & $-5.60772$ & $+1.32722$ \\
TaRhGe & $+4.24738$ & $-5.54338$ & $+1.29601$ \\
TaRhSn & $+4.15972$ & $-5.65097$ & $+1.49125$ \\\hline
\end{tabular}
\end{table}

\begin{table}[!htbp]\centering
\caption{$\Gamma$-point optical frequencies and splittings (THz).}
\label{tab:loto}
\begin{tabular}{lrrr rrr}\hline
 & \multicolumn{3}{c}{Lower optical pair} & \multicolumn{3}{c}{Upper optical pair} \\
Compound & TO & LO & LO$-$TO & TO & LO & LO$-$TO \\\hline
TaRhSi & 6.3 & 6.9 & 0.6 & 8.8 & 9.5 & 0.7 \\
TaRhGe & 5.2 & 5.4 & 0.1 & 6.9 & 8.0 & 1.1 \\
TaRhSn & 4.7 & 4.8 & 0.2 & 6.4 & 7.4 & 1.0 \\\hline
\end{tabular}
\end{table}

\clearpage

\par\medskip\noindent\textbf{Thermal stability at 900~K}\par\smallskip

\clearpage

\section{FCC Brillouin zone and valence-band edge multiplicities}\label{sec:bz}
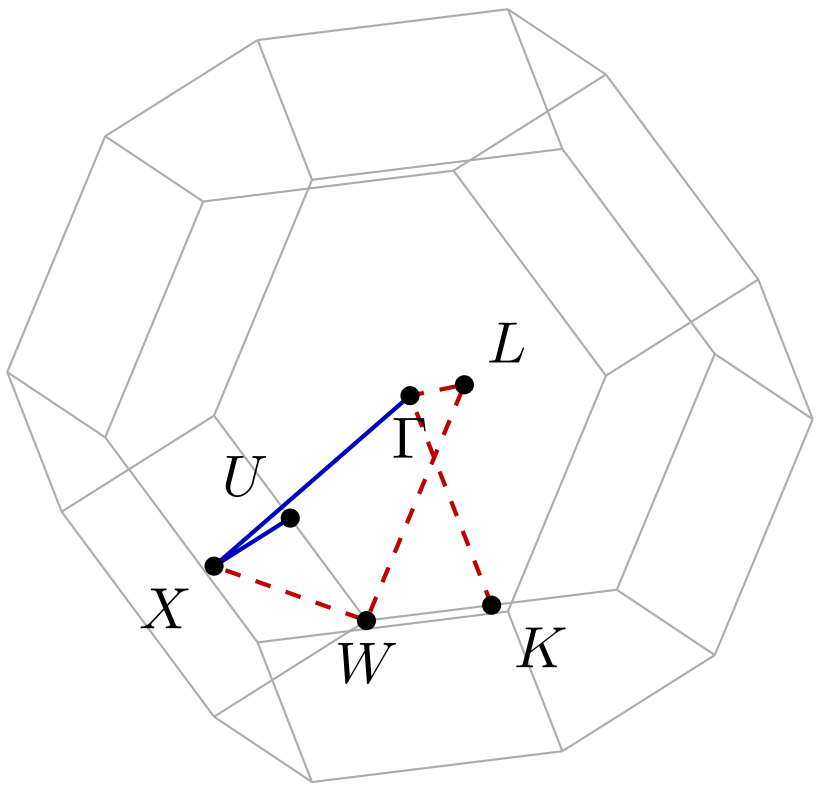
\begin{figure}[!htbp]\centering
\begin{tikzpicture}[every node/.style={font=\small}]
\draw[gray!65] (-1.368,1.284) -- (-2.016,-0.276);
\draw[gray!65] (-1.368,1.284) -- (-2.016,1.716);
\draw[gray!65] (-1.368,1.284) -- (0.288,1.488);
\draw[gray!65] (-2.664,0.156) -- (-2.016,-0.276);
\draw[gray!65] (-2.664,0.156) -- (-2.016,1.716);
\draw[gray!65] (-2.664,0.156) -- (-2.304,-0.768);
\draw[gray!65] (2.664,-0.156) -- (2.016,-1.716);
\draw[gray!65] (2.664,-0.156) -- (2.016,0.276);
\draw[gray!65] (2.664,-0.156) -- (2.304,0.768);
\draw[gray!65] (1.368,-1.284) -- (2.016,-1.716);
\draw[gray!65] (1.368,-1.284) -- (2.016,0.276);
\draw[gray!65] (1.368,-1.284) -- (-0.288,-1.488);
\draw[gray!65] (-2.016,-0.276) -- (-1.008,-1.632);
\draw[gray!65] (-2.016,1.716) -- (-1.008,2.352);
\draw[gray!65] (2.016,-1.716) -- (1.008,-2.352);
\draw[gray!65] (2.016,0.276) -- (1.008,1.632);
\draw[gray!65] (0.288,1.488) -- (1.296,0.132);
\draw[gray!65] (0.288,1.488) -- (1.296,2.124);
\draw[gray!65] (2.304,0.768) -- (1.296,0.132);
\draw[gray!65] (2.304,0.768) -- (1.296,2.124);
\draw[gray!65] (-2.304,-0.768) -- (-1.296,-2.124);
\draw[gray!65] (-2.304,-0.768) -- (-1.296,-0.132);
\draw[gray!65] (-0.288,-1.488) -- (-1.296,-2.124);
\draw[gray!65] (-0.288,-1.488) -- (-1.296,-0.132);
\draw[gray!65] (1.296,0.132) -- (0.648,-1.428);
\draw[gray!65] (1.296,2.124) -- (0.648,2.556);
\draw[gray!65] (-1.296,-2.124) -- (-0.648,-2.556);
\draw[gray!65] (-1.296,-0.132) -- (-0.648,1.428);
\draw[gray!65] (-1.008,-1.632) -- (0.648,-1.428);
\draw[gray!65] (-1.008,-1.632) -- (-0.648,-2.556);
\draw[gray!65] (1.008,-2.352) -- (0.648,-1.428);
\draw[gray!65] (1.008,-2.352) -- (-0.648,-2.556);
\draw[gray!65] (-1.008,2.352) -- (0.648,2.556);
\draw[gray!65] (-1.008,2.352) -- (-0.648,1.428);
\draw[gray!65] (1.008,1.632) -- (0.648,2.556);
\draw[gray!65] (1.008,1.632) -- (-0.648,1.428);
\draw[blue!75!black,thick] (0.000,0.000) -- (-1.296,-1.128) -- (-0.792,-0.810);
\draw[red!75!black,thick,dashed] (0.540,-1.386) -- (0.000,0.000) -- (0.360,0.072) -- (-0.288,-1.488) -- (-1.296,-1.128);
\fill (0.000,0.000) circle (1.8pt) node[below] {$\Gamma$};
\fill (-1.296,-1.128) circle (1.8pt) node[below left] {$X$};
\fill (-0.792,-0.810) circle (1.8pt) node[above left] {$U$};
\fill (0.540,-1.386) circle (1.8pt) node[below right] {$K$};
\fill (0.360,0.072) circle (1.8pt) node[above right] {$L$};
\fill (-0.288,-1.488) circle (1.8pt) node[below] {$W$};
\end{tikzpicture}
\caption{FCC first Brillouin zone with the band-structure segments $\Gamma$--X--U (solid) and K--$\Gamma$--L--W--X (dashed).}
\label{fig:bz}
\end{figure}

\leavevmode Figure~\ref{fig:bz} shows the FCC Brillouin zone and the path used in the band-structure plot. The stars of $\Gamma$, L, and W contain 1, 4, and 6 distinct wave vectors, respectively, when reciprocal-lattice-equivalent boundary points are identified and spin is excluded. These geometric multiplicities are common to the cubic series. They describe the symmetry-related locations, independent of orbital degeneracy, thermal occupation, and whether each point forms an isolated pocket. The band-edge energies measured downward from the PBE maximum are listed in Table~\ref{tab:edges}. Carrier-specific occupation or an effective multivalley DOS mass at finite doping requires the dispersion and chemical potential. The fixed DP fit parameters are in Table~\ref{tab:S1}.

\begin{table}[!htbp]\centering
\caption{PBE valence-edge depths relative to the maximum, in meV, without explicit SOC.}
\label{tab:edges}
\begin{tabular}{lrrr}\hline
Compound & $\Gamma$ & W & L \\\hline
TaRhSi & 190 & 0 & 70 \\
TaRhGe & 45 & 0 & 20 \\
TaRhSn & 0 & 30 & 37 \\\hline
\end{tabular}
\end{table}
\clearpage

\clearpage

\clearpage

\section{Charge redistribution and Bader analysis}\label{sec:cdd}
\begin{figure}[!htbp]
\centering
\includegraphics[width=\linewidth,height=.55\textheight,keepaspectratio]{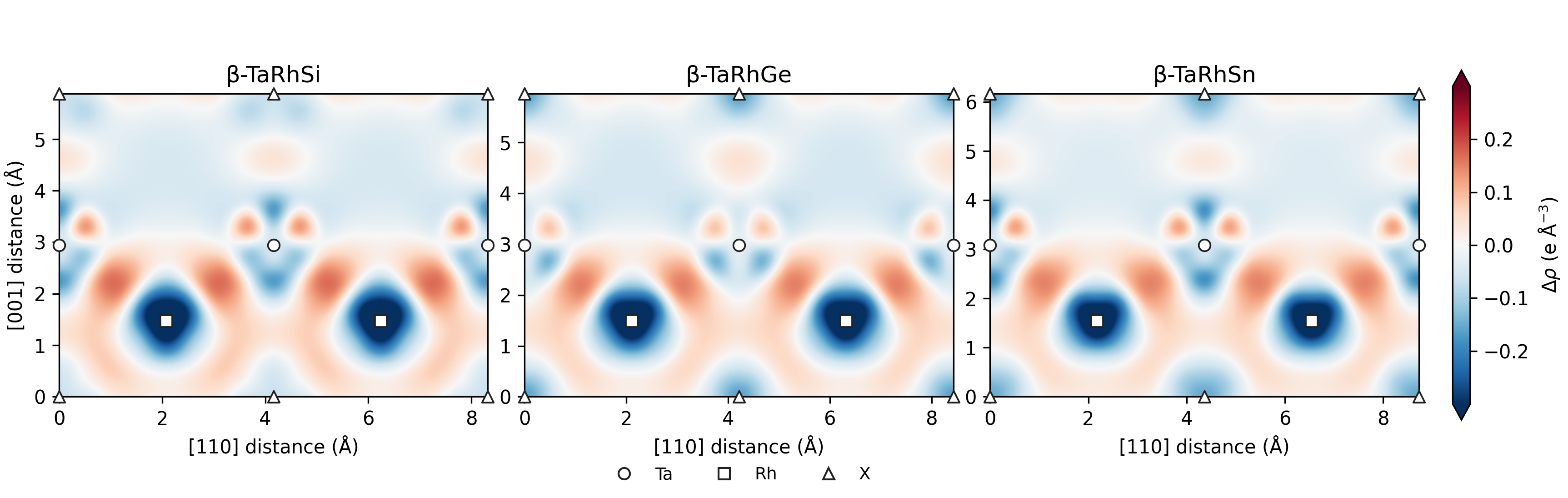}
\caption{Valence charge-density difference in the $(\bar{1}10)$ plane. Red and blue denote accumulation and depletion. Circles, squares, and triangles denote Ta, Rh, and $X$. All panels use the same $-0.30$ to $+0.30~e$\,\AA$^{-3}$ scale.}
\label{fig:cdd}
\end{figure}

The valence charge-density difference is
\begin{equation}
\Delta\rho(\mathbf r)=\rho_{\rm TaRhX}(\mathbf r)
-\rho_{\rm Ta}(\mathbf r)-\rho_{\rm Rh}(\mathbf r)-\rho_X(\mathbf r).
\end{equation}
\leavevmode The self-consistent neutral-atom reference densities were calculated at their crystallographic sites in the same cell and on the same FFT grid as the compound. The residual integral was below $6.1\times10^{-8}$ electrons per primitive cell. Figure~\ref{fig:cdd} shows accumulation between Rh and its nearest neighbors. The accumulation at Rh--Ta midpoints spans 0.149--0.168~$e$\,\AA$^{-3}$, compared with 0.051--0.065~$e$\,\AA$^{-3}$ at Rh--$X$ midpoints. Small differences across the series depend on the isolated-atom reference because the Ta reference converged to different spin moments in the three cells.

Bader basins were defined using the reconstructed all-electron density. The PAW valence density was integrated within those basins on a $168^3$ grid. Table~\ref{tab:bader} gives the neutral PAW valence count minus the integrated electron count. The procedure recovered 18 valence electrons per primitive cell. Refinement from $112^3$ to $168^3$ changed individual charges by at most $0.056\,e$, so the small Si charge is consistent with neutrality at the tested grid resolution. The Rh basin gains electrons overall while the charge-density difference exhibits local depletion near the Rh site.

\begin{table}[!htbp]\centering
\caption{Net Bader charges in units of $e$. Positive values denote electron loss.}
\label{tab:bader}
\begin{tabular}{lrrr}\hline
Compound & Ta & Rh & $X$ \\\hline
TaRhSi & $+1.365$ & $-1.355$ & $-0.011$ \\
TaRhGe & $+1.320$ & $-1.200$ & $-0.120$ \\
TaRhSn & $+1.163$ & $-1.337$ & $+0.174$ \\\hline
\end{tabular}
\end{table}
\clearpage

\section{Elastic sound velocities and Debye temperature}\label{sec:debye}
\leavevmode We obtained $\rho$ from the formula masses and optimized conventional volumes. The cubic bulk modulus is $B=(C_{11}+2C_{12})/3$. The shear modulus $G$ is the mean of the Voigt and Reuss bounds. The isotropic sound velocities are $v_{\rm T}=(G/\rho)^{1/2}$, $v_{\rm L}=[(B+4G/3)/\rho]^{1/2}$, and $v_{\rm D}=[(2/v_{\rm T}^{3}+1/v_{\rm L}^{3})/3]^{-1/3}$. We estimate $\Theta_{\rm D}=(\hbar/k_{\rm B})(6\pi^2 n_{\rm a})^{1/3}v_{\rm D}$ using the atomic number density $n_{\rm a}$. These values describe elastic sound propagation. The mode-resolved group velocities, Gr\"uneisen parameters and lifetimes are shown in the main paper.

\begin{table}[!htbp]\centering
\caption{Calculated densities, elastic sound velocities, and elastic Debye temperatures.}
\label{tab:debye}
\begin{tabular}{lrrrrr}\hline
Compound & $\rho$ (g\,cm$^{-3}$) & $v_{\rm T}$ & $v_{\rm L}$ & $v_{\rm D}$ & $\Theta_{\rm D}$ (K)\\
 & & \multicolumn{3}{c}{(km\,s$^{-1}$)} & \\\hline
TaRhSi & 10.20 & 3.03 & 5.67 & 3.38 & 392 \\
TaRhGe & 11.19 & 2.78 & 5.22 & 3.10 & 354 \\
TaRhSn & 11.38 & 2.75 & 5.03 & 3.06 & 338 \\
\hline
\end{tabular}
\end{table}
\clearpage

\section{Energy-resolved scattering rates near the optimum hole concentration}\label{sec:rates}
\begin{figure}[!htbp]
\centering
\begin{minipage}{.48\linewidth}\centering
\textbf{(a) TaRhSi}\par
\includegraphics[width=\linewidth]{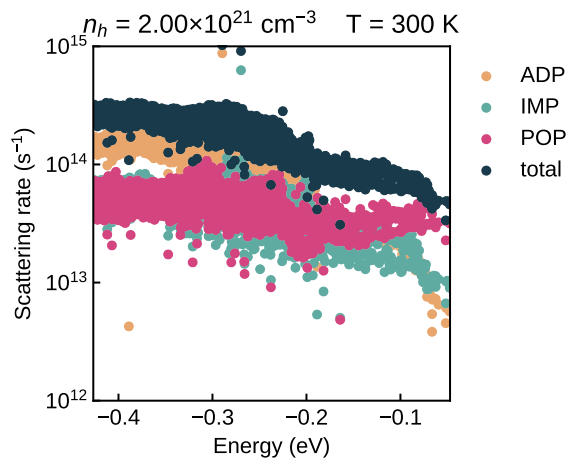}
\end{minipage}\hfill
\begin{minipage}{.48\linewidth}\centering
\textbf{(b) TaRhGe}\par
\includegraphics[width=\linewidth]{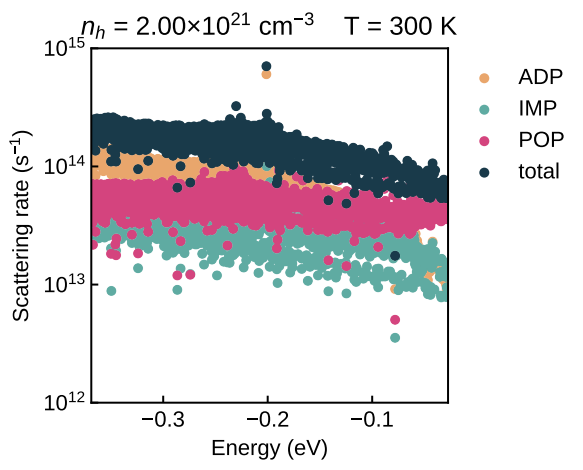}
\end{minipage}\par\medskip
\begin{minipage}{.48\linewidth}\centering
\textbf{(c) TaRhSn}\par
\includegraphics[width=\linewidth]{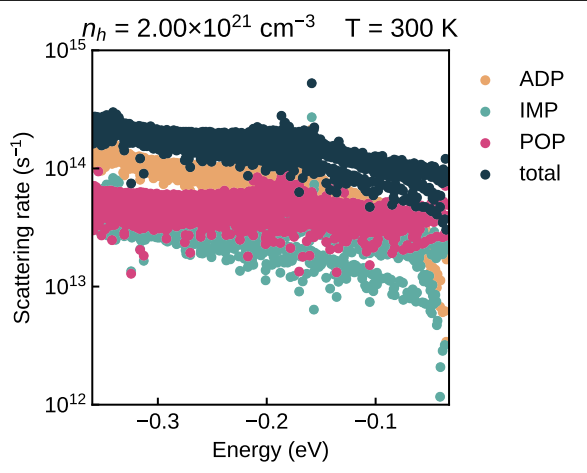}
\end{minipage}
\caption{Energy-resolved hole scattering rates for (a) TaRhSi, (b) TaRhGe, and (c) TaRhSn at 300~K and $n_h=2.00\times10^{21}$~cm$^{-3}$. The logarithmic vertical axis shows the individual ADP, IMP, and POP rates and their sum in s$^{-1}$.}
\label{fig:rates}
\end{figure}

\leavevmode Figure~\ref{fig:rates} compares the scattering mechanisms at 300~K and $n_h=2.00\times10^{21}$~cm$^{-3}$, close to the hole concentration of $2.2\times10^{21}$~cm$^{-3}$ used for the 1200~K comparison in Section~\ref{sec:pfa}. In all three compounds, acoustic deformation potential (ADP) scattering generally exceeds polar optical phonon (POP) scattering deeper in the valence bands. The ADP rate decreases toward the band edge, where POP scattering becomes comparable. Ionized impurity (IMP) rates are generally smaller over much of the plotted range. The total rate is the sum of the three contributions for each electronic state, as described in Section~\ref{sec:S5}.

\clearpage

\section{Transport coefficients from mBJ calculations}\label{sec:mbj}

\clearpage

\clearpage

\clearpage

\section{Comparison near the predicted TaRhSn optimum}\label{sec:pfa}
\leavevmode Table~\ref{tab:pfa} gives approximate values from the $p$-type 1200~K coefficient plots near $2\times10^{21}$~cm$^{-3}$. The power factor was estimated from the plotted $S$ and $\sigma$ and is rounded to reflect the resolution of those plots. Lattice thermal conductivity values are read from the SMRT curves at 1200~K. The comparison uses the same nominal concentration and temperature for the three compounds. The smaller $\kappa_l$ of TaRhSn is the largest relative change in the tabulated terms. 

\begin{table}[!htbp]\centering
\caption{Approximate 1200~K transport quantities near $2\times10^{21}$~cm$^{-3}$ holes.}
\label{tab:pfa}
\begin{tabular}{lrrr}\hline
Compound & $S^2\sigma$ ($\times 10^9)$ mW\,m$^{-1}$\,K$^{-2}$) & $\kappa_e$ (W\,m$^{-1}$\,K$^{-1}$) & $\kappa_l$ (W\,m$^{-1}$\,K$^{-1}$) \\\hline
TaRhSi & 4.30 & 1.97 & 9 \\
TaRhGe & 5.18 & 1.71 & 7 \\
TaRhSn & 5.32 & 1.48 & 4 \\\hline
\end{tabular}
\end{table}
\clearpage

\section{Comparison of relaxation-time models}\label{sec:models}

\clearpage

\clearpage

\clearpage

\clearpage

\clearpage

\clearpage